\documentclass[10pt,a4paper]{article}
\PassOptionsToPackage{sort&compress,numbers,square}{natbib}
\usepackage[T1]{fontenc}
\usepackage[utf8]{inputenc}
\usepackage[english]{babel}
\usepackage[bitstream-charter]{mathdesign}
\usepackage{amsmath,amsthm}
\usepackage[a4paper,margin=2.5cm]{geometry}
\usepackage{ragged2e}
\usepackage{setspace}
\usepackage{microtype}
\usepackage{graphicx}
\graphicspath{{figures/}}
\usepackage{tikz}
\usetikzlibrary{positioning,arrows.meta,calc}
\usepackage{booktabs,threeparttable,longtable,array,multirow,pdflscape}
\newcolumntype{L}[1]{>{\RaggedRight\arraybackslash}p{#1}}
\usepackage{float}
\usepackage{caption,subcaption}
\usepackage{enumitem}
\setlist{itemsep=2pt,topsep=4pt}
\usepackage{natbib}
\bibpunct{(}{)}{;}{a}{,}{,}
\usepackage[hyphens]{url}
\usepackage[hidelinks]{hyperref}
\newcommand{\doi}[1]{\href{https://doi.org/#1}{\nolinkurl{doi:#1}}}
\usepackage[capitalise,noabbrev,nameinlink]{cleveref}
\usepackage[bottom]{footmisc}

\newtheorem{theorem}{Theorem}
\newtheorem{proposition}{Proposition}
\newtheorem{lemma}{Lemma}

\theoremstyle{definition}
\newtheorem{definition}{Definition}

\theoremstyle{remark}
\newtheorem{remark}{Remark}
\crefname{assumption}{Assumption}{Assumptions}

\newcommand{\E}{\mathbb{E}}
\newcommand{\Var}{\operatorname{Var}}
\newcommand{\1}{\mathbf{1}}
\newcommand{\none}{\varnothing}

\newcommand{\upS}{{\scriptsize$\blacktriangle$}}
\newcommand{\upN}{{\scriptsize$\vartriangle$}}
\newcommand{\dnS}{{\scriptsize$\blacktriangledown$}}
\newcommand{\dnN}{{\scriptsize$\triangledown$}}
\newcommand{\unid}{{\scriptsize$\lozenge$}} 
\newcommand{\effkey}{\upS/\dnS{} positive/negative with $p<0.05$, \upN/\dnN{} not significant at 5 percent. }
\newcommand{\effkeyplain}{\effkey}

\newcommand{\tagdot}{.}
\newcommand{\provtag}[1]{#1\tagdot}
\newcommand{\tEst}{\provtag{Estimated}}
\newcommand{\tDes}{\provtag{Descriptive}}

\newcommand{\tDoc}{\provtag{Documentation}}
\newcommand{\src}[1]{\textit{Source:} #1}

\newcommand{\tababbrfor}[1]{}

\newcommand{\fignote}[1]{\par\vspace{0.4em}\begin{minipage}{\textwidth}\footnotesize\textit{Notes:} #1\end{minipage}}

\usepackage{caladea}
\usepackage{xcolor,etoolbox,fancyhdr,titlesec}
\AtBeginDocument{\setstretch{1.15}}
\makeatletter
\let\irisfootnotesize\footnotesize \let\irisscriptsize\scriptsize
\AtBeginDocument{\let\footnotesize\normalsize \let\scriptsize\small \captionsetup{font=normalsize,labelfont=bf}}
\AtBeginEnvironment{tikzpicture}{\let\footnotesize\irisfootnotesize\let\scriptsize\irisscriptsize}
\renewcommand{\upS}{{\irisscriptsize$\blacktriangle$}}
\renewcommand{\upN}{{\irisscriptsize$\vartriangle$}}
\renewcommand{\dnS}{{\irisscriptsize$\blacktriangledown$}}
\renewcommand{\dnN}{{\irisscriptsize$\triangledown$}}
\renewcommand{\unid}{{\irisscriptsize$\lozenge$}}

\newcommand{\runninghead}{Reputation and Trust Seals in Price Comparison}
\titleformat{\section}{\fontsize{12}{15}\selectfont\bfseries}{\thesection.}{.5em}{}
\titleformat{\subsection}{\normalsize\bfseries}{\thesubsection.}{.5em}{}
\titleformat{\subsubsection}{\normalsize\bfseries\itshape}{\thesubsubsection.}{.5em}{}
\titlespacing*{\section}{0pt}{12pt plus 2pt}{4pt}
\titlespacing*{\subsection}{0pt}{10pt plus 2pt}{3pt}
\titlespacing*{\subsubsection}{0pt}{8pt plus 2pt}{2pt}
 \let\irissubsection\subsection \let\irissubsubsection\subsubsection
\newcommand{\demote}{\let\section\irissubsection \let\subsection\irissubsubsection \let\subsubsection\paragraph}

\setcitestyle{numbers,square,comma,sort&compress}
\newcommand{\setabbr}[2]{\csgdef{abbr@#1}{#2}}
\setabbr{tab:decomposition}{HV: Handelsverband, Austrian retail association; FE: fixed effects; OLS: ordinary least squares.}
\setabbr{tab:descriptives}{LCTS: last-click-throughs.}
\setabbr{tab:eventtime-seal}{HV: Handelsverband, Austrian retail association; eCom: \"Osterreichisches E-Commerce-G\"utezeichen, Austrian E-Commerce seal; EHI: EHI Gepr\"ufter Online-Shop, seal of the EHI Retail Institute; OLS: ordinary least squares.}
\setabbr{tab:former}{OLS: ordinary least squares.}
\setabbr{tab:matching}{HV: Handelsverband, Austrian retail association; eCom: \"Osterreichisches E-Commerce-G\"utezeichen, Austrian E-Commerce seal; EHI: EHI Gepr\"ufter Online-Shop, seal of the EHI Retail Institute.}
\setabbr{tab:rankcheck}{HV: Handelsverband, Austrian retail association; eCom: \"Osterreichisches E-Commerce-G\"utezeichen, Austrian E-Commerce seal; EHI: EHI Gepr\"ufter Online-Shop, seal of the EHI Retail Institute; OLS: ordinary least squares.}
\setabbr{tab:reputation}{HV: Handelsverband, Austrian retail association; eCom: \"Osterreichisches E-Commerce-G\"utezeichen, Austrian E-Commerce seal; EHI: EHI Gepr\"ufter Online-Shop, seal of the EHI Retail Institute; FE: fixed effects; OLS: ordinary least squares; $R^2$: coefficient of determination.}
\setabbr{tab:reputation-robust}{HV: Handelsverband, Austrian retail association; eCom: \"Osterreichisches E-Commerce-G\"utezeichen, Austrian E-Commerce seal; EHI: EHI Gepr\"ufter Online-Shop, seal of the EHI Retail Institute; LCTS: last-click-throughs; FE: fixed effects; OLS: ordinary least squares.}
\setabbr{tab:retailer}{FE: fixed effects; OLS: ordinary least squares; $N$: number of observations.}
\setabbr{tab:seal-within}{HV: Handelsverband, Austrian retail association; eCom: \"Osterreichisches E-Commerce-G\"utezeichen, Austrian E-Commerce seal; EHI: EHI Gepr\"ufter Online-Shop, seal of the EHI Retail Institute; FE: fixed effects; OLS: ordinary least squares; $R^2$: coefficient of determination.}
\setabbr{tab:seals}{HV: Handelsverband, Austrian retail association; eCom: \"Osterreichisches E-Commerce-G\"utezeichen, Austrian E-Commerce seal; EHI: EHI Gepr\"ufter Online-Shop, seal of the EHI Retail Institute; LCTS: last-click-throughs.}
\setabbr{tab:stacked}{HV: Handelsverband, Austrian retail association; eCom: \"Osterreichisches E-Commerce-G\"utezeichen, Austrian E-Commerce seal; EHI: EHI Gepr\"ufter Online-Shop, seal of the EHI Retail Institute.}
\setabbr{tab:weekly}{HV: Handelsverband, Austrian retail association; eCom: \"Osterreichisches E-Commerce-G\"utezeichen, Austrian E-Commerce seal; EHI: EHI Gepr\"ufter Online-Shop, seal of the EHI Retail Institute; LCTS: last-click-throughs.}
\setabbr{tab:win5}{OLS: ordinary least squares; SE: standard error; HC1: heteroskedasticity-consistent covariance estimator, type 1; $N$: number of observations.}
\setabbr{tab:win7}{OLS: ordinary least squares; SE: standard error; HC1: heteroskedasticity-consistent covariance estimator, type 1; $N$: number of observations.}
\setabbr{tab:win1}{OLS: ordinary least squares; SE: standard error; HC1: heteroskedasticity-consistent covariance estimator, type 1; $N$: number of observations.}
\setabbr{tab:win6}{OLS: ordinary least squares; SE: standard error; HC1: heteroskedasticity-consistent covariance estimator, type 1; $N$: number of observations.}
\setabbr{tab:ttests}{CI: confidence interval; $N$: number of observations.}
\setabbr{tab:periods}{HV: Handelsverband, Austrian retail association; eCom: \"Osterreichisches E-Commerce-G\"utezeichen, Austrian E-Commerce seal; EHI: EHI Gepr\"ufter Online-Shop, seal of the EHI Retail Institute; OLS: ordinary least squares; $R^2$: coefficient of determination.}
\setabbr{tab:hvbins}{HV: Handelsverband, Austrian retail association; LCTS: last-click-throughs; OLS: ordinary least squares; $R^2$: coefficient of determination.}
\setabbr{tab:binned}{HV: Handelsverband, Austrian retail association; eCom: \"Osterreichisches E-Commerce-G\"utezeichen, Austrian E-Commerce seal; EHI: EHI Gepr\"ufter Online-Shop, seal of the EHI Retail Institute; LCTS: last-click-throughs; OLS: ordinary least squares.}
\setabbr{tab:joint}{HV: Handelsverband, Austrian retail association; eCom: \"Osterreichisches E-Commerce-G\"utezeichen, Austrian E-Commerce seal; EHI: EHI Gepr\"ufter Online-Shop, seal of the EHI Retail Institute; LCTS: last-click-throughs.}
\setabbr{tab:breaks}{LCTS: last-click-throughs.}
\setabbr{tab:didbins}{HV: Handelsverband, Austrian retail association; eCom: \"Osterreichisches E-Commerce-G\"utezeichen, Austrian E-Commerce seal; EHI: EHI Gepr\"ufter Online-Shop, seal of the EHI Retail Institute; LCTS: last-click-throughs; OLS: ordinary least squares; $R^2$: coefficient of determination.}
\setabbr{tab:hvforms}{HV: Handelsverband, Austrian retail association; LCTS: last-click-throughs; OLS: ordinary least squares; $R^2$: coefficient of determination.}
\setabbr{tab:policy}{LCTS: last-click-throughs.}
\setabbr{tab:predictions}{HV: Handelsverband, Austrian retail association; eCom: \"Osterreichisches E-Commerce-G\"utezeichen, Austrian E-Commerce seal; EHI: EHI Gepr\"ufter Online-Shop, seal of the EHI Retail Institute; LCTS: last-click-throughs.}

\newcommand{\curtab}{}
\newcommand{\abbrtext}[1]{\ifcsdef{abbr@#1}{\textbf{Table Abbreviations:} \csuse{abbr@#1}}{}}
\renewcommand{\tababbrfor}[1]{\ifcsdef{abbr@#1}{\par\noindent\abbrtext{#1}\par\medskip}{}}
\AtBeginEnvironment{table}{\let\irislabel\label\renewcommand{\label}[1]{\irislabel{#1}\gdef\curtab{#1}}}
\AtEndEnvironment{tablenotes}{\ifcsdef{abbr@\curtab}{\item \abbrtext{\curtab}}{}}
\makeatother

\hypersetup{colorlinks=true,linkcolor=black,citecolor=black,urlcolor=blue,pdftitle={Luckily Reputation Still Matters and at Most One Seal Does},pdfauthor={Felix Reichel}}

\begin{document}
\noindent\textbf{Research Article}
\vspace{1.2em}
\begin{center}
{\fontsize{15}{19}\selectfont\bfseries Luckily Reputation Still Matters and at Most One Seal Does -- Certification on a Price Comparison Platform\par}
\vspace{1em}
Felix Reichel\textsuperscript{1}*
\end{center}

\noindent\textsuperscript{{1}Department of Economics, Johannes Kepler University Linz, Austria}

\medskip
\noindent\textbf{*Corresponding author}\\
Felix Reichel, Ing. MSc BSc\\
E-mail: \href{mailto:kontakt@felixreichel.com}{kontakt@felixreichel.com}\\
ORCID: \href{https://orcid.org/0009-0007-0197-5773}{0009-0007-0197-5773}

\section*{Abstract}
\begingroup\let\singlespacing\relax\singlespacing
Do quality seals raise demand when buyers see a seller's rating record next to its price? In this paper we study 94 seal awards (changes in certification status) by three common certifiers to 88 e-tailers on the Austrian price comparison platform Geizhals.at in a compact 1.06 million product--retailer--week observations cube. Two results follow immediately. First, a visible rating record is associated with overall more demand: 0.083 additional last-click-throughs (LCTS) per product-week between e-tailers that list the same product in the same week, at a sample mean of 0.063 and 0.010 within retailers. The grade (rating) in the record has no measurable association with demand (although this is of course possible). Second we observe that at most one of the three seals raises demand. The seal of the Austrian retail association (\textit{Handelsverband)} has a positive and significant coefficient within sealed retailers, but the estimate rests on five retailers and is not significant in a stacked difference-in-differences design. An oligopoly model tries then to explain the bound. Buyers read seals only at an attention cost, and retailers may already hold a former certification. In every strict equilibrium, at most one new seal raises demand within a class of retailers. A new seal that is collinear with a former certification adds no information. It raises demand only through buyers who do not know the former seal.
\par\endgroup

\section*{Keywords}
Certification; Trust seals; Reputation; Price comparison; Search costs; Limited attention; Oligopoly

\noindent JEL codes: D43, D82, D83, L15, L81, L86

\section*{Abbreviations}
CI: Confidence Interval; eCom: \textit{\"Osterreichisches E-Commerce-G\"utezeichen} (Austrian E-Commerce Seal); EHI: \textit{EHI Gepr\"ufter Online-Shop} (Seal of the EHI Retail Institute); FE: Fixed Effects; HC1: Heteroskedasticity-Consistent Covariance Estimator, Type 1; HV: \textit{Handelsverband} (Austrian Retail Association); LCT: Last-Click-Through; LCTS: Last-Click-Throughs; OLS: Ordinary Least Squares; SE: Standard Error

\section{Introduction}
\label{sec:intro}

Do quality seals raise demand when buyers already see a seller's reputation? We answer this question for Geizhals, the leading Austrian price comparison platform, where each offer shows a price, a customer rating record and, one step further away, possibly a seal. Reputation matters: an e-tailer with a visible rating record (either a 3- or 12-monthly averaged lagged value of stars or school grades dependent on convention) receives more demand than an unrated e-tailer that lists the same product in the same week. Of three seals, at most one matters. An oligopoly model with costly attention shows why at most one new seal is effective, and why a seal that is collinear with a former certification adds nothing for buyers who know the former one.

The data cover 94 awards of three seals to 88 e-tailers between 2006 and 2022, and the clicks and last-click-throughs of these e-tailers and of their competitors for the same products. The seals are those of the Austrian retail association (\textit{Handelsverband}, HV), the Austrian E-Commerce seal (\textit{\"Osterreichisches E-Commerce-G\"utezeichen}, eCom), and the German \textit{EHI Gepr\"ufter Online-Shop} (EHI). We compare offers for the same product in the same week, an e-tailer with itself over time, and each sealed e-tailer with its competitors before and after the award.

\Cref{fig:effectmap} summarises the estimates. A visible record is associated with 0.083 additional last-click-throughs per product-week, 1.3 times the sample mean of 0.063. The difference is 0.010 (15 percent of the mean) within e-tailers and 0.004 (6 percent) within e-tailer--product pairs. All three estimates are significant at the five percent level. Given a record, a better grade has a coefficient close to zero. Among sealed e-tailers, the HV seal has a positive and significant coefficient, the eCom seal a negative one, and the EHI seal a negative and imprecise one. The HV estimate rests on five e-tailers, and a permutation test does not reject that the label is irrelevant ($p=0.71$). In a stacked difference-in-differences design with all 94 awards, no seal has a significantly positive coefficient in any window. Six awards go to e-tailers that already hold another seal in our data, and their estimates are not larger than those of first awards in seven of eight comparisons. The evidence supports an upper bound: at most one seal raises demand on this platform, and HV is the candidate.

\paragraph{Mechanism.} E-tailers compete in prices for a product that is homogeneous except for the reliability of the seller. Every buyer sees the record. A seal has to be opened, recognised and understood, which costs attention. Certifiers pass every reliable e-tailer and some unreliable ones, and charge a fee. \Cref{thm:one} establishes that at most one new seal raises demand in any strict equilibrium within a class of e-tailers with the same record and the same former certification. Reliable e-tailers in a class face the same choice, so they choose the same label. Any other label is held only by e-tailers that lack the first one. Readers of that label learn bad news, and all other buyers learn nothing. A second label therefore does not raise demand, and no e-tailer pays for it. An e-tailer may already hold a certification when it applies for a new one. If every holder of the former seal passes the new test, the two are collinear, and the new seal tells a buyer nothing that the former one has not told already. \Cref{prop:former} shows that such a seal has no effect on demand, except among buyers who read the new seal and do not know the former one. \Cref{prop:viability} characterises the label that survives: its readership is large relative to its fee and its laxity. \Cref{prop:reputation} shows that the record moves demand whether or not any seal is read.

\paragraph{Contribution.} This paper contributes to three strands of literature. First, it extends the evidence on seals and ratings on price comparison platforms. \citet{Kuegler2010} estimates the association of two other seals with demand on the same platform, and \citet{HacklWinterEbmer2020} estimate the response of clicks to the rating grade. We study three seals in one design with award dates and competitors for the same product, and we separate the existence of a record from the grade in it. The existence carries the association.

Second, it adds to the comparison of certificates and reputation. \citet{Elfenbein2015} show that a certificate on eBay is worth more to sellers with short track records. There, one platform issues one certificate. We consider competing private certifiers and show that their number does not translate into a number of effective labels. \citet{Edelman2011} documents that sites with one American web seal were less trustworthy than sites without it, while a stricter seal identified safer ones. \Cref{thm:one,prop:badnews} provide a common explanation for both patterns.

Third, it contributes to the theory of competing labels. In \citet{Harbaugh2011}, additional labels make each label less informative because buyers are uncertain about standards. In our model buyers know the standard of every label they can read. The bound on effective labels follows from coordination among e-tailers and from the cost of learning a label, and it holds under price competition with a visible reputation. We also allow labels to accumulate over time and show that what counts is the number of independent signals and not the number of seals.

\paragraph{Limits.} Awards are not randomly assigned. Former certifications are observed only if they fall into the sample, so an award may add to a seal we do not see. Only 16 of the 94 awards concern the HV seal, and the week in which a seal became visible on the platform is not known exactly. The stacked design detects effects with 80 percent power only if they exceed about 40 percent of mean demand. We use the model to explain a suggestive pattern and do not interpret the pattern as a test of the model.

\begingroup\demote
\section{Setting and Related Literature}
\label{sec:setting}

\subsection{A menu of bundles: the platform}

Geizhals (\texttt{geizhals.at}) covers most of the Austrian online retail market \citep{Kuegler2010}. A product page lists all offers for one precisely defined product. Purchases take place on the e-tailer's own site, so the platform observes clicks but not sales. Following \citet{Dulleck2011} and \citet{HacklWinterEbmer2020}, we use the last-click-through (LCT), the final click of a search spell, as the click with the highest purchase probability.

Two features of the platform matter for the argument. First, search costs for prices are close to zero. Demand is then highly price sensitive, and e-tailers respond with strategies that make comparison harder \citep{EllisonEllison2009}. Models of price dispersion explain why prices differ nevertheless: some buyers do not compare \citep{Varian1980}, comparison is costly \citep{Stigler1961,Rothschild1974,BurdettJudd1983}, and an intermediary that charges for access profits from dispersion \citep{BayeMorgan2001}. Costly search alone need not produce dispersion: it can lead all sellers to the monopoly price \citep{Diamond1971}. The fees of price comparison sites can also raise prices for all buyers \citep{Ronayne2021}. Transparency can be excessive from the consumers' point of view \citep{Martin2024}, and web-scraped price data have been used to study competition policy questions \citep{Amthauer2023}. Second, buyers search in two stages. They first form a set of candidate offers mainly on price and then trade off price against the reliability of the seller \citep{Dulleck2011}. Whatever is visible in the list can influence both stages. Whatever has to be opened can influence only the second. Position and display shape demand in online search more generally \citep{ArmstrongVickersZhou2009,Dinerstein2018}.

Customers rate e-tailers on a school-grade scale from 1 (best) to 5 (worst), as documented by \citet{Kuegler2010} and \citet{HacklWinterEbmer2020}. This orientation is the opposite of a star rating.

\subsection{Three certifiers}

\Cref{tab:seals} summarises the three seals. HV and eCom are Austrian institutions; EHI is a German one, and the e-tailers holding it are mostly German. The available evidence on how well buyers know the seals is a 2023 survey of 1{,}026 Austrian consumers published by the retail association itself: 52 percent knew Trustmark Austria or the affiliated Ecommerce Europe Trustmark, 34 percent knew the Austrian E-Commerce seal, and EHI was not mentioned \citep{Handelsverband2023}. The survey postdates our sample and its publisher issues one of the seals, so we use it only as an indication of rank.

\begin{table}[htbp]
\centering
\begin{threeparttable}
\caption{The three certifiers}
\label{tab:seals}
\footnotesize
\begin{tabular}{L{3.4cm}L{3.6cm}L{3.5cm}L{3.5cm}}
\toprule
 & HV & eCom & EHI \\
\midrule
Issuer & Austrian retail association (\textit{Handelsverband}) & \textit{\"Osterreichisches E-Commerce-G\"utezeichen} & EHI Retail Institute, Cologne \\
\addlinespace
Institutional basis & Industry association; label introduced in 1995 & Since 2000; backed by Economic Chamber, Chamber of Labour and ministry & Research institute of the retail trade; certifies online shops since 1999 \\
\addlinespace
Home market & Austria & Austria & Germany \\
\addlinespace
Known to Austrian consumers, 2023 & 52\% (with Ecommerce Europe Trustmark) & 34\% & not reported \\
\midrule
Award events in sample & 16 & 39 & 39 \\
Weeks rated before award (mean share) & 0.08 & 0.23 & 0.12 \\
Mean LCTS before award & 0.085 & 0.152 & 0.072 \\
Mean clicks before award & 0.073 & 0.133 & 0.058 \\
\bottomrule
\end{tabular}
\begin{tablenotes}[flushleft]\footnotesize
\item \textit{Notes:} {\renewcommand{\tagdot}{}\tDoc{} (upper panel) and \tDes{} (lower panel).} Institutional information from \citet{WKO2023}, \citet{Weekend2025} and \citet{StiWa2019}; the founding year of the EHI seal from \citet{EHIbevh2015}. Awareness from \citet{Handelsverband2023}, a survey of 1{,}026 Austrian consumers published by the issuer of the HV seal. The lower panel is computed from the micro data as the average over award events of retailer-level means in the weeks before the award. Six retailers received two different seals at different dates.
\end{tablenotes}
\end{threeparttable}
\end{table}

\subsection{Related literature}

\paragraph{Hidden quality, signals and certifiers.} When buyers cannot observe quality, prices reflect average quality and good sellers may leave \citep{Akerlof1970}. For experience goods, inspection before purchase does not help \citep{Nelson1970}. Sellers can respond with signals whose cost differs by type \citep{Spence1973}, with prices \citep{Wolinsky1983}, advertising \citep{KihlstromRiordan1984,MilgromRoberts1986}, brand names that serve as bonds \citep{Wernerfelt1988}, or reputations sustained by future rents \citep{KleinLeffler1981,Shapiro1983}. Certification is an alternative that relies on a third party. \citet{Viscusi1978} shows that a market with a certifier unravels from the top: the best sellers certify first. A monopoly certifier may reveal very little of what it knows \citep{Lizzeri1999}. Its presence strengthens incentives for quality, but quality stays below the level under full information \citep{AlbanoLizzeri2001}, and transparency depends on who pays for the certificate \citep{StahlStrausz2017}. \citet{DranoveJin2010} survey this literature.

\begin{figure}
    \centering
    \includegraphics[width=\linewidth]{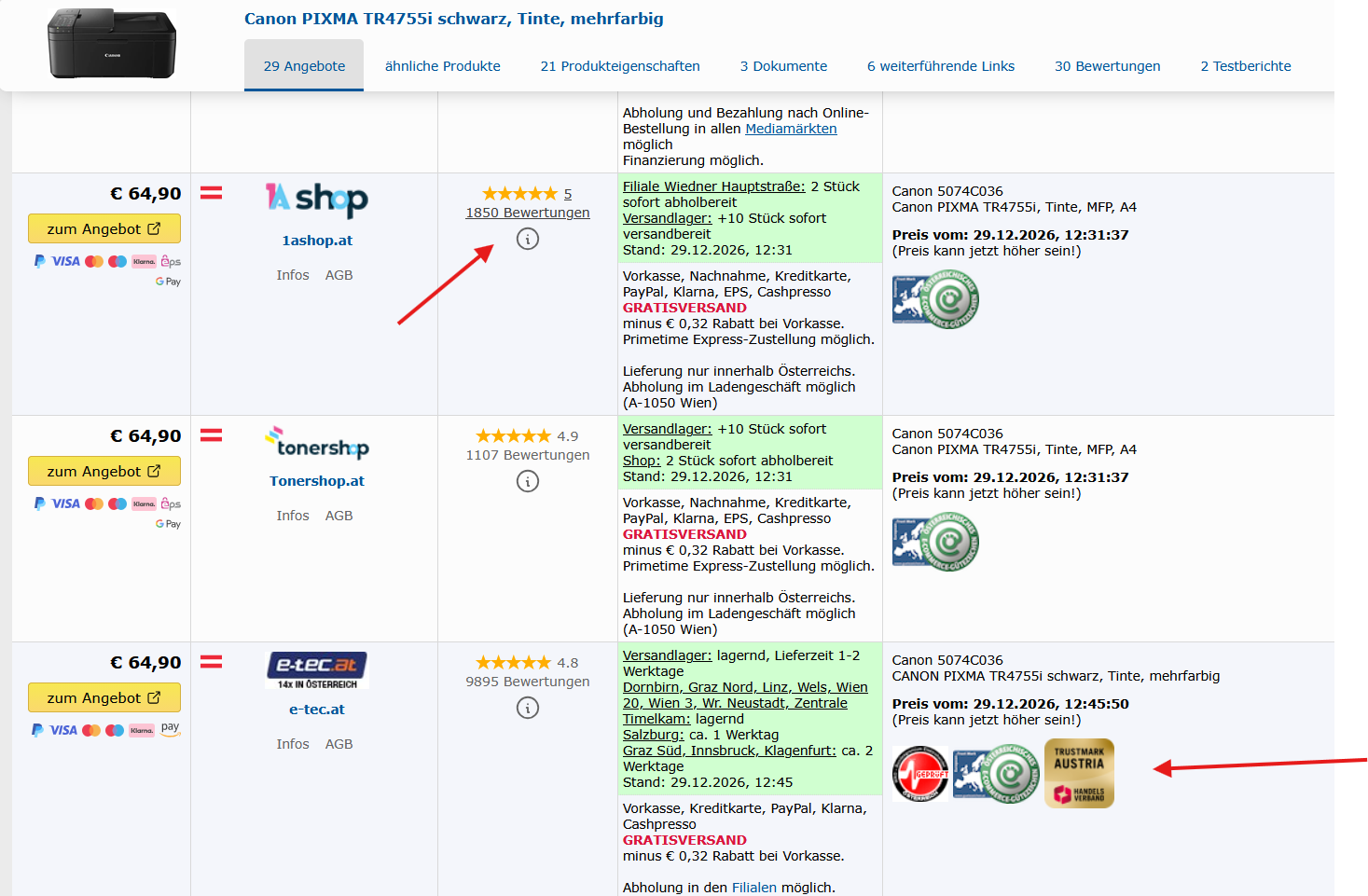}
    \caption{One product (a printer) offered at the same price by three e-tailers. The third shows three seals, among them the two Austrian seals studied here (HV and eCom) but not the EHI seal, and has the lowest rating of the three, 4.8 stars. The data record ratings as school grades, which run in the opposite direction. Source: \texttt{geizhals.at}, screenshot of 29 December 2026; arrows added.}
    \label{fig:offers}
\end{figure}

\paragraph{Several labels.} \citet{Harbaugh2011} study buyers who are unsure about the standard behind a label. Such buyers think less of the standard when a product with a bad reputation carries the label, which the authors call the Groucho effect, and labels become less informative as their number grows. \citet{FischerLyon2014} study competition between a label sponsored by industry and one sponsored by a non-governmental organisation. We share the idea that labels interact through beliefs. We differ in letting buyers choose which label to learn, as in models of limited attention \citep{Gabaix2014}, and in embedding the labels in price competition with a freely visible reputation.

\paragraph{Reputation online.} Feedback systems create trust between strangers \citep{ResnickZeckhauser2002,BaPavlou2002,Dellarocas2003}. Better records raise prices or sales on eBay \citep{MelnikAlm2002,HouserWooders2006,Resnick2006,CabralHortacsu2010}, and text comments matter beyond the numerical score \citep{PavlouDimoka2006}. Scores, however, are compressed at the top and lose information over time \citep{NoskoTadelis2015,FilippasHortonGolden2022}, and part of the reviews is manipulated \citep{HuLiuSambamurthy2011,Kokkodis2022}. The share of reviews from verified purchases predicts later sales better than the mean rating does \citep{He2020}. \citet{Tadelis2016} reviews the evidence. \citet{JinKato2006} find that reputation identifies sellers who act in good faith but does not predict the quality of the goods. Our estimates show a similar separation between the existence of a record and the grade in it.

\paragraph{Do seals work?} The evidence is mixed. In online experiments, seals raise trust in the website \citep{RifonLaRoseChoi2005} or the willingness to provide personal information \citep{WangBeattyFoxx2004}, and survey respondents transfer trust from certifiers to sellers \citep{JiangJonesJavie2008}. Others find weak or no effects \citep{KimeryMcCord2002,KimFerrinRao2008}, and users often do not notice or misread seals \citep{Kirlappos2012}. In a randomised field experiment by a large seal provider, the seal raised purchase conversion \citep{Ozpolat2013}. \citet{Adam2024} reconcile some of the findings: certification helps only below a threshold of baseline trustworthiness. In an online experiment with 210 participants, \citet{Fromberger2026} finds no significant main effect of seals in an unknown shop, and \citet{Loebbers2022} document that sellers and buyers disagree about what seals achieve. Institution-based trust \citep{McKnight2002} and third-party assurance as a remedy for product uncertainty \citep{Dimoka2012} provide the conceptual background. In a conjoint survey, consumers pay more for high star ratings, many reviews and a trustworthy platform \citep{Sung2023}. On eBay, a certificate is worth more where it is rare, where competition is strong and where sellers have short track records \citep{Elfenbein2015}, and raising its threshold changes the distribution of quality and the behaviour of incumbents \citep{Hui2023}.

\paragraph{One out of several.} Two studies report a pattern of this kind. On Geizhals itself, \citet{Kuegler2010} examines the seal of the Austrian Economic Chamber and the Euro Label for digital cameras. The Euro Label is associated with 0.53 additional last-click-throughs at a mean of about one, and with 0.18 when e-tailer fixed effects are added. The Chamber's seal has a negative coefficient that disappears with e-tailer fixed effects. The working paper based on this thesis concludes that seals from a credible, independent institution increase demand more than feedback does \citep{HacklKueglerWinterEbmer2011}. We obtain a different ranking of reputation and seals, with other seals and a longer period. \citet{Edelman2011} compares two American web seals. Sites certified by TRUSTe were more than twice as likely to be untrustworthy as uncertified sites, whereas BBBOnLine, with stricter requirements, certified safer ones. In both cases one of several certifiers carries information that buyers can use.

\endgroup

\section{Materials and Methods}
\begingroup\demote
\section{A Theoretical Model of Reputation, Seals, Learning and  Limited Attention}
\label{sec:model}

The model combines differentiated price competition \citep{ShubikLevitan1980,SinghVives1984}, offers that are bundles of attributes \citep{Lancaster1966,AdamsYellen1976}, certification as a noisy test, and costly attention to labels. Retailers may already hold a former certification when they apply for a new one. \Cref{fig:structure} shows the structure.

\begin{figure}[htbp]
\centering
\caption{Structure of the model}
\label{fig:structure}
\resizebox{\textwidth}{!}{
\colorlet{flatink}{black}\colorlet{flatmute}{black!55}\colorlet{flatrule}{black!28}\colorlet{flatfloor}{black!4}\colorlet{certhv}{black!85}\colorlet{certecom}{black!60}\colorlet{certehi}{black!60}
\begin{tikzpicture}[x={(1.08cm,-.31cm)},y={(.80cm,.42cm)},z={(0cm,1cm)},line join=round]
\newcommand{\cube}[7]{\colorlet{cubec}{#7}
 \fill[cubec] (#1,#2,#3)--({#1+#4},#2,#3)--({#1+#4},#2,{#3+#6})--(#1,#2,{#3+#6})--cycle;
 \fill[cubec!78!flatink] ({#1+#4},#2,#3)--({#1+#4},{#2+#5},#3)--({#1+#4},{#2+#5},{#3+#6})--({#1+#4},#2,{#3+#6})--cycle;
 \fill[cubec!60] (#1,#2,{#3+#6})--({#1+#4},#2,{#3+#6})--({#1+#4},{#2+#5},{#3+#6})--(#1,{#2+#5},{#3+#6})--cycle;}
\newcommand{\former}[6]{
 \fill[white,draw=black,line width=.3pt] (#1,#2,#3)--({#1+#4},#2,#3)--({#1+#4},#2,{#3+#6})--(#1,#2,{#3+#6})--cycle;
 \fill[white,draw=black,line width=.3pt] ({#1+#4},#2,#3)--({#1+#4},{#2+#5},#3)--({#1+#4},{#2+#5},{#3+#6})--({#1+#4},#2,{#3+#6})--cycle;
 \fill[white,draw=black,line width=.3pt] (#1,#2,{#3+#6})--({#1+#4},#2,{#3+#6})--({#1+#4},{#2+#5},{#3+#6})--(#1,{#2+#5},{#3+#6})--cycle;}
\newcommand{\plate}[1]{\fill[flatink!12] (0,0,{#1-.10})--(6.6,0,{#1-.10})--(6.6,0,#1)--(0,0,#1)--cycle;\fill[flatink!20] (6.6,0,{#1-.10})--(6.6,3,{#1-.10})--(6.6,3,#1)--(6.6,0,#1)--cycle;\fill[flatfloor,draw=flatrule,line width=.4pt] (0,0,#1)--(6.6,0,#1)--(6.6,3,#1)--(0,3,#1)--cycle;}
\plate{0}
\cube{.6}{1.0}{0}{1.15}{1.0}{.40}{certhv}\cube{2.7}{1.0}{0}{1.15}{1.0}{.40}{certecom}\cube{4.8}{1.0}{0}{1.15}{1.0}{.40}{certehi}
\foreach \x/\t in {1.175/HV,3.275/eCom,5.375/EHI} \node[text=white,font=\scriptsize\bfseries,rotate=-16] at (\x,1.0,.20) {\t};
\foreach \x/\c in {3.275/certecom,5.375/certehi} \draw[\c,line width=.8pt,densely dotted] (\x,1.5,.42)--(\x,1.5,1.35);
\draw[certhv,line width=1pt] (1.175,1.5,.42)--(1.175,1.5,2.4);
\plate{2.45}
\cube{.75}{1.1}{2.45}{.85}{.85}{.85}{flatmute}\cube{2.85}{1.1}{2.45}{.85}{.85}{.85}{flatmute}\cube{4.95}{1.1}{2.45}{.85}{.85}{.30}{flatmute}
\former{.87}{1.22}{3.30}{.61}{.61}{.13}
\cube{.95}{1.3}{3.43}{.45}{.45}{.18}{certhv}
\former{2.97}{1.22}{3.30}{.61}{.61}{.13}
\draw[certhv,line width=1pt] (1.175,1.5,3.63)--(1.175,1.5,4.85);
\foreach \x/\z in {3.275/3.45,5.375/2.77} \draw[flatmute,line width=.6pt] (\x,1.5,\z)--(\x,1.5,4.85);
\plate{4.9}
\foreach \x in {.45,2.55,4.65} {\fill[white,draw=flatrule,line width=.4pt] (\x,.30,4.9)--({\x+1.5},.30,4.9)--({\x+1.5},2.70,4.9)--(\x,2.70,4.9)--cycle;\cube{\x+.15}{1.98}{4.9}{1.2}{.5}{.14}{flatrule}}
\cube{.60}{1.25}{4.9}{1.2}{.5}{.14}{flatmute}\cube{2.70}{1.25}{4.9}{1.2}{.5}{.14}{flatmute}
\draw[flatmute,densely dashed,line width=.5pt] (4.8,1.25,4.9)--(6.0,1.25,4.9)--(6.0,1.75,4.9)--(4.8,1.75,4.9)--cycle;
\former{.60}{.44}{4.9}{.56}{.62}{.14}\cube{1.24}{.44}{4.9}{.56}{.62}{.14}{certhv}\former{2.70}{.44}{4.9}{.56}{.62}{.14}
\begin{scope}[every node/.style={align=left,anchor=west,text width=5.2cm,font=\scriptsize}]
\node at (6.95,3,5.0) {\textbf{Menu.} An offer is a bundle of price (light grey), record (dark grey), former seal (white) and new seal (black). Only the share $\rho_k$ of buyers reads the new seal.};
\node at (6.95,3,2.6) {\textbf{Retailers.} Reliable or not, with a public record $r_j$ (height). They may hold a former seal (white), add at most one new seal, and set prices.};
\node at (6.95,3,.2) {\textbf{Certifiers.} Test with laxity $\beta_k$ for a fee $f_k$. In a strict equilibrium at most one label is in use.};
\end{scope}
\end{tikzpicture}}
\fignote{Solid vertical lines show the label in use on its way to the menu; dotted lines show labels that no reliable e-tailer uses. The white layer is a former certification. The assignment of HV to the label in use is an illustrative example.}
\end{figure}
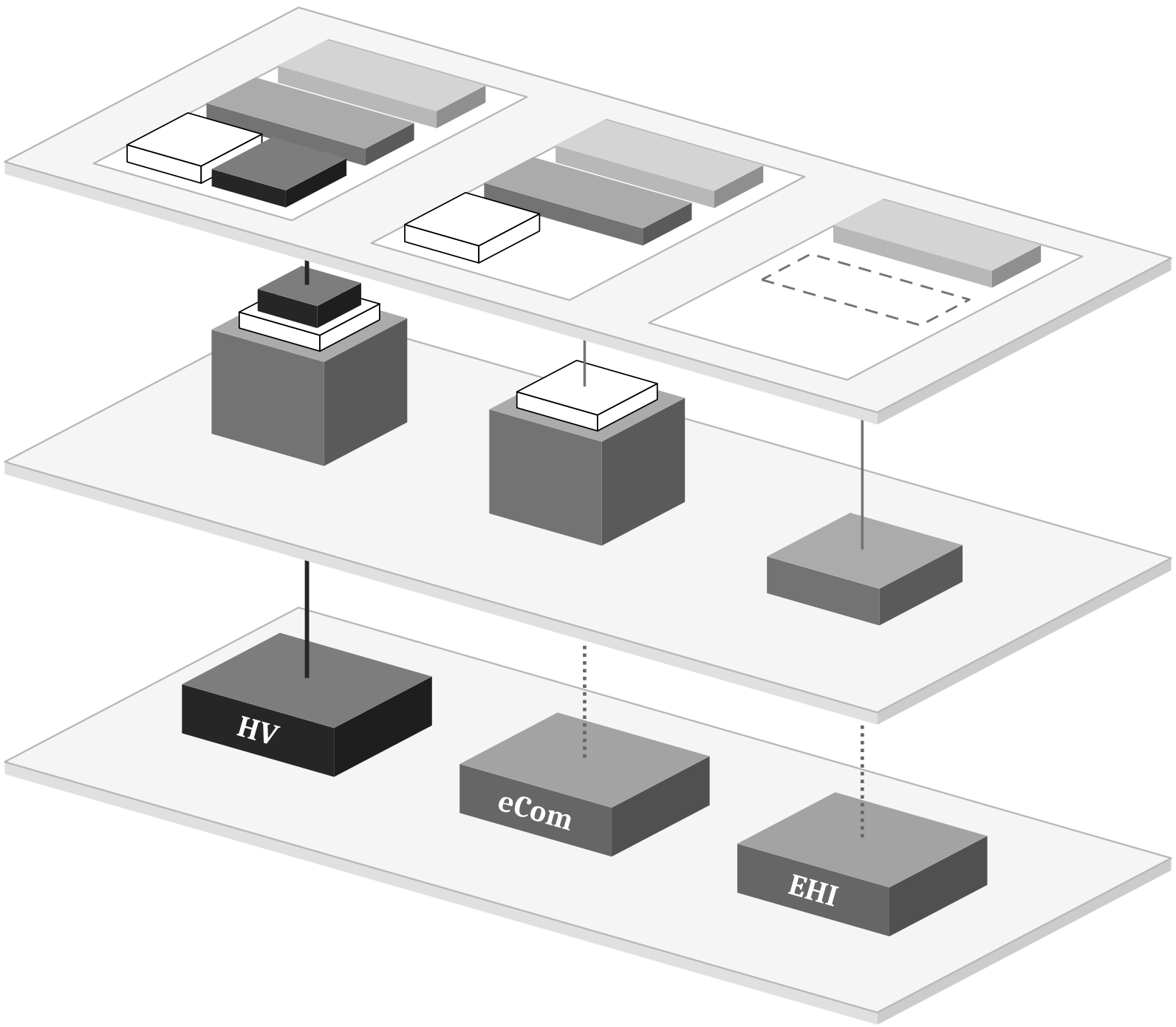

\subsection{Environment}

\paragraph{Retailers and types.} A number $N\ge 2$ of retailers list the same product. E-tailer $j$ is reliable ($\theta_j=H$) or unreliable ($\theta_j=L$). Types are private information and independent. Buying from an unreliable e-tailer causes an expected loss $\ell>0$. E-tailer $j$ has a publicly known unit cost $w_j$, which includes the referral fee of the platform.

\paragraph{Reputation and former certification.} Each e-tailer has a public rating record $r_j$. It may also hold a \emph{former certification}, a seal from an earlier round, indicated by $s^{\circ}_j\in\{0,1\}$. The fee of the former seal is sunk, and the seal stays on display. Together, the two induce the belief
\begin{equation}
\mu_j=\Pr(\theta_j=H\mid r_j,s^{\circ}_j)\in(0,1),
\end{equation}
which we call reputation. The rating record is printed in the menu. A former seal has been on display before, so we treat it as known to all buyers in the baseline and relax this in \cref{prop:former}. A former certification thereby works through reputation: it changes the belief that buyers hold before they look for a new seal.

\paragraph{Seals.} There are $K$ certifiers, indexed by $k=1,\dots,K$. Certifier $k$ offers a new seal, passes every reliable e-tailer, and passes an unreliable one with probability $\beta_k(s^{\circ}_j)$, its \emph{laxity}. Laxity may depend on the former certification, because tests overlap: an unreliable e-tailer that passed one test is more likely to pass a similar one. We assume $0<\beta_k(0)<1$ and $\beta_k(0)\le\beta_k(1)\le1$. An e-tailer that passes may display the new seal for a fee $f_k>0$. An opportunity to apply arises with probability $\eta\in(0,1)$, independently of the type. Retailers without an opportunity remain without a seal. An e-tailer displays at most one new seal, in addition to a former one; \cref{rem:bundles} extends the argument to bundles of new seals.

\begin{definition}[Collinear certification]
\label{def:collinear}
A new label $k$ is \emph{collinear} with the former certification if $\beta_k(1)=1$.
\end{definition}

In this case every holder of the former seal passes the new test. Among retailers with an opportunity, eligibility for the new seal follows from the former one, as with a renewal, a second seal from the same certifier, or mutual recognition. If $\beta_k(1)=\beta_k(0)$, the tests are independent for unreliable retailers. Whenever the former certification is held fixed, we write $\beta_k$ for $\beta_k(s^{\circ}_j)$.

\paragraph{The menu.} An offer is a bundle $(p_j,r_j,s^{\circ}_j,s_j)$ of price, rating record, former certification and new seal $s_j\in\{\none,1,\dots,K\}$, where $\none$ stands for no new seal. Buyers see $p_j$, $r_j$ and $s^{\circ}_j$ for free. The new seal is visible only to buyers who can \emph{read} label $k$: they open the offer, recognise the seal and know its standard. A share $\rho^0_k\in[0,1)$ of buyers can read label $k$ from experience. The others can learn it at a cost $c$ drawn from a continuous distribution $G_k$ on $[0,\infty)$. We write $\rho_k$ for the resulting \emph{readership} of label $k$. Buyers who cannot read a label do not observe it. Buyers take prices at face value and do not infer types from them.

\paragraph{Demand.} Each buyer group behaves like a representative consumer with quasi-linear quadratic utility. If a group assigns posterior $\hat\mu_j$ to e-tailer $j$, its perceived quality is $v-\ell(1-\hat\mu_j)$, where $v$ is the value of the product from a reliable seller. All groups share the same slope parameters, so demands aggregate exactly. With average perceived quality
\begin{equation}
A_j=v-\ell\,(1-\bar\mu_j),\qquad \bar\mu_j=\text{average of }\hat\mu_j\text{ over buyers},
\label{eq:quality}
\end{equation}
net quality $z_j=A_j-p_j$ and its mean $\bar z=\frac1N\sum_i z_i$, demand for e-tailer $j$ is
\begin{equation}
q_j=\frac1N\bigl[(1+\gamma)\,z_j-\gamma\,\bar z\,\bigr],\qquad \gamma\ge 0.
\label{eq:demand}
\end{equation}
The parameter $\gamma$ measures how easily buyers switch between retailers.

\paragraph{Timing.} (1) Nature draws types and opportunities; retailers with an opportunity decide which seal, if any, to display. (2) Buyers decide which labels to learn. (3) Seal statuses become known among retailers, who set prices simultaneously. (4) Buyers observe the menu, read the seals they can read, and buy.

Reading costs are sunk before the menu is seen, so buyers decide on the basis of equilibrium expectations. We assume that parameters are such that all retailers sell positive quantities to all groups and earn positive margins.

\subsection{Pricing}

Let $b=1+\gamma\frac{N-1}{N}$ and define
\begin{equation}
\lambda=\frac{(1+\gamma)-\dfrac{\gamma\, b}{(1+b)N}}{1+b+\gamma}\in(0,1),\qquad \Phi=\frac{b\lambda}{N}>0 .
\label{eq:lambda}
\end{equation}

\begin{lemma}[Price equilibrium]
\label{lem:price}
For given perceived qualities the pricing stage has a unique Nash equilibrium. With $e_j=A_j-w_j$ and $\bar e=\frac1N\sum_i e_i$, the margin $m_j=p_j-w_j$ of e-tailer $j$ is
\begin{equation}
m_j=\frac{(1+\gamma)\,e_j-\frac{\gamma b}{1+b}\,\bar e}{1+b+\gamma},
\end{equation}
demand is $q_j=\frac{b}{N}m_j$, and profit is $\pi_j=\frac{b}{N}m_j^2$. Moreover, $\partial q_j/\partial A_j=\Phi>0$, $\partial q_i/\partial A_j<0$ for $i\ne j$, and $\Phi$ is increasing in $\gamma$.
\end{lemma}

Perceived quality moves demand by the factor $\Phi$ after all prices have adjusted, and by more when buyers switch more easily. Records and seals both work through this channel.

\subsection{What a seal says}

Consider retailers with the same reputation $\mu$ and the same former certification, and suppose that those with an opportunity to certify display label $k$ whenever they pass its test. The pass rate is $P_k=\mu+(1-\mu)\beta_k$. By Bayes' rule, a reader of label $k$ holds the posteriors
\begin{equation}
\mu^k=\frac{\mu}{P_k},\qquad \mu^{\none}_k=\frac{\mu(1-\eta)}{1-\eta P_k}
\end{equation}
for retailers with and without the new seal. Define the \emph{belief gain} $D_k=\mu^k-\mu^{\none}_k$.

\begin{lemma}[Belief gain]
\label{lem:belief}
\begin{equation}
D_k(\mu)=\frac{\mu(1-\mu)(1-\beta_k)}{P_k\,(1-\eta P_k)}\ \ge\ 0 ,
\label{eq:D}
\end{equation}
with equality if and only if $\beta_k=1$. The belief gain $D_k$ is decreasing in $\beta_k$ and tends to zero as $\mu\to0$ and as $\mu\to1$. For $\eta\to0$ it has a unique maximum at $\mu^*=\sqrt{\beta_k}/(1+\sqrt{\beta_k})$.
\end{lemma}

A seal adds most when reputation is neither excellent nor hopeless, and nothing when it is collinear with the former certification. Panel (a) of \cref{fig:beliefs} shows the beliefs of the two buyer groups, and panel (b) the belief gain as a function of reputation and laxity.

\begin{figure}[htbp]
\centering
\caption{Beliefs of buyers and the belief gain of a seal}
\label{fig:beliefs}
\includegraphics[width=\textwidth]{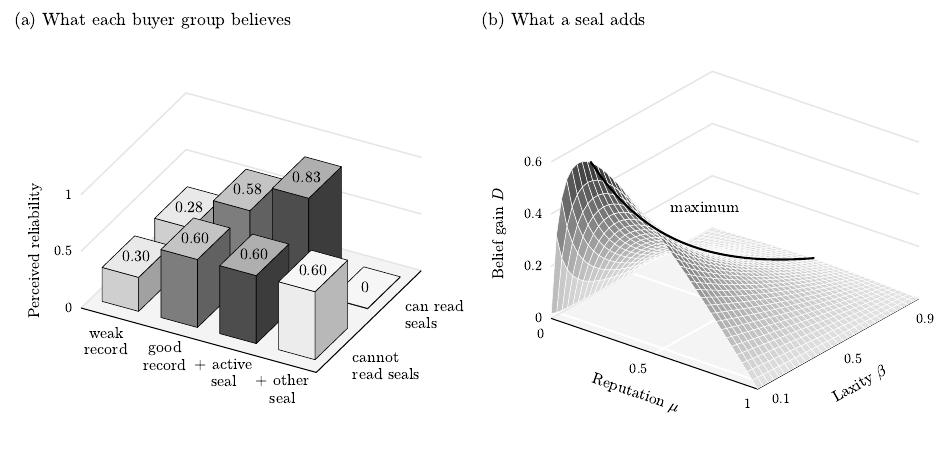}
\fignote{Numerical illustration only, not an estimate. Panel (a): perceived reliability of four offers for buyers who cannot and who can read seals, with reputation 0.3 (weak record) and 0.6 (good record), $\beta=0.3$ and $\eta=0.1$. ``Active'' is the label that reliable retailers use. Panel (b): $D(\mu)$ from \cref{eq:D} for $\eta=0.1$; the line marks the reputation at which the gain is largest. \Cref{fig:sections} in the appendix shows sections through this surface.}
\end{figure}

\begin{lemma}[Value of reading a label]
\label{lem:value}
Let all $N$ retailers have reputation $\mu$. In the situation described above, a buyer's expected gain from being able to read label $k$ is
\begin{equation}
W_k=\frac{b\,\ell^2}{2}\;\eta P_k(1-\eta P_k)\,D_k^2,
\label{eq:W}
\end{equation}
independently of prices. If no e-tailer displays label $k$, or if $\beta_k=1$, then $W_k=0$.
\end{lemma}

Buyers learn label $k$ if their cost is below $W_k$, so readership is $\rho_k=\rho^0_k+(1-\rho^0_k)\,G_k(W_k)$. Readership is self-reinforcing: buyers learn a label only if retailers display it, and retailers display it only if buyers can read it.

\subsection{Reputation matters}

\begin{proposition}[Reputation]
\label{prop:reputation}
(i) For every e-tailer, with or without a new seal and for every readership, an increase in its own reputation raises its demand and lowers the demand of its competitors.
(ii) In an equilibrium in which label $k$ is displayed, the demand effect of the new seal is $\Phi\,\ell\,\rho_kD_k$. The demand effect of raising the reputation of an unsealed e-tailer from $\mu$ to $\mu'$ is at least $\Phi\,\ell\,(1-\rho_k)(\mu'-\mu)$. Hence the seal effect vanishes as readership falls to zero, while the reputation effect does not, and reputation has the larger effect whenever it is true that $(1-\rho_k)(\mu'-\mu)>\rho_kD_k$.
\end{proposition}

The result rests on display and not on content. The record reaches every buyer, and the seal reaches only its readers. Panel (a) of \cref{fig:one} shows which of the two effects is larger.

\subsection{At most one new seal}

Let us now turn to the choice between certifiers. An e-tailer's \emph{public class} is $x=(\mu_j,w_j,s^{\circ}_j)$. Retailers with and without a former certification belong to different classes. We look at perfect Bayesian equilibria that are \emph{strict} in the certification stage: every e-tailer with an opportunity has a unique best choice. We call a new label \emph{active} if some e-tailer displays it in equilibrium and \emph{effective} if, in addition, displaying it raises demand relative to displaying no new seal.

\begin{theorem}[At most one effective new seal]
\label{thm:one}
In every strict equilibrium, at most one new label is active, and therefore at most one is effective, within each public class. A new label that is collinear with the former certification of the class is not active.
\end{theorem}

\begin{proof}[Assisted sketch of proof]
Reliable retailers of the same class pass every test, face the same demand and pay the same fees, so their problems are identical. Strictness implies that they all make the same choice. Suppose they choose label $k$. If another label were displayed, only unreliable retailers would display it, so its readers would assign it a posterior of zero. Displaying it would then lower demand and cost a fee, which no e-tailer would accept. The same argument rules out any label if the reliable retailers choose none. A collinear label does not change beliefs and costs a fee, so no e-tailer chooses it. \Cref{app:proofs} contains the full proof.
\end{proof}

The next result concerns the labels that are not active. An e-tailer that switches to one of them does not benefit if buyers' beliefs about unexpected behaviour satisfy criterion D1 \citep{ChoKreps1987,BanksSobel1987}. The criterion attributes a deviation to the type that gains from it for the largest set of beliefs.

\begin{proposition}[Other labels are either silent or bad news]
\label{prop:badnews}
Consider a strict equilibrium in which label $k$ is active, and another label $k'$. Buyers have no reason to learn label $k'$, so $\rho_{k'}=\rho^0_{k'}$. Under D1, its readers interpret it as proof of unreliability. Displaying $k'$ instead of nothing changes demand by a weakly negative amount, and by exactly zero if $\rho^0_{k'}=0$.
\end{proposition}

A reliable e-tailer already has the better label. The only retailers that can gain from label $k'$ are those that failed test $k$. Panel (b) of \cref{fig:one} illustrates \cref{thm:one,prop:badnews} for three labels: only the entries on the diagonal, where an e-tailer displays the label in use, are positive.

\begin{figure}[htbp]
\centering
\caption{Record against seal, and one label against the others}
\label{fig:one}
\includegraphics[width=\textwidth]{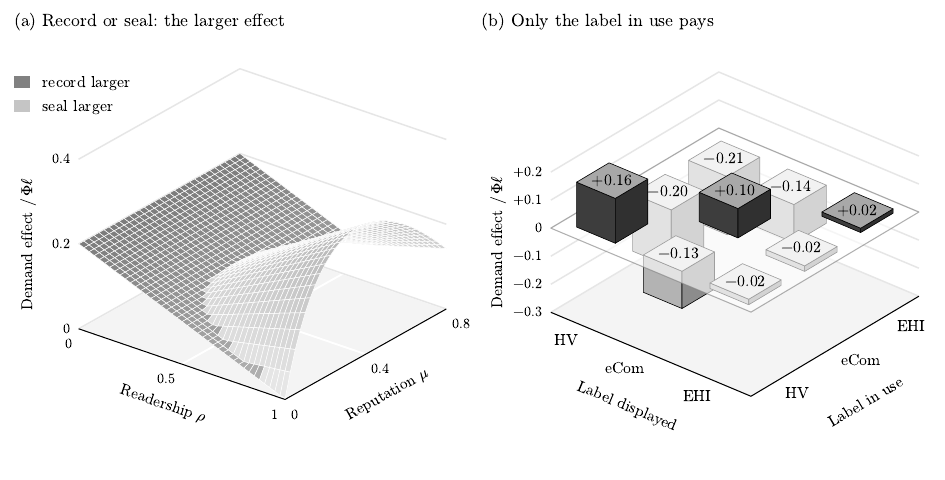}
\fignote{Demand effects are divided by $\Phi\ell$, so that they measure changes in average perceived reliability. Panel (a): height is the larger of the seal effect $\rho D(\mu)$ and the lower bound $(1-\rho)(\mu'-\mu)$ for the effect of raising reputation by $\mu'-\mu=0.2$ (\cref{prop:reputation}). Panel (b): effect of displaying a label relative to no seal, for each label that reliable retailers may use; $\mu=0.4$, readership 0.52 (HV), 0.34 (eCom) and 0.05 (EHI), and random overlap of the groups of readers. Bars below the white plane are negative. Both panels use $\beta=0.3$ and $\eta=0.1$. The first two readership values are the awareness figures in \cref{tab:seals}; the third is an assumption.}
\end{figure}

\subsection{Former collinear certification}
\label{sec:former}

\Cref{thm:one} bounds the number of new labels in each class. The next result states what a new label adds to a former one.

\begin{proposition}[Former certification]
\label{prop:former}
Let e-tailer $j$ hold a former certification, $s^{\circ}_j=1$.
(i) At given reputation and readership $\rho_k>0$, the demand effect of a new label $k$ is strictly decreasing in $\beta_k(1)$. It is smaller than for an e-tailer without a former certification whenever $\beta_k(1)>\beta_k(0)$.
(ii) If label $k$ is collinear with the former certification, then $D_k=W_k=0$ for every reputation and every readership. The new label has no demand effect, and buyers have no reason to learn it. If all $K$ labels are collinear with the former certification, no new label is active in the class, and the former certification is the only seal that affects demand.
(iii) Suppose instead that a share $\rho^{-}_k\in(0,\rho_k]$ of buyers reads label $k$ but does not observe $s^{\circ}_j$, and that all retailers with the same rating record display label $k$ if they have an opportunity and pass its test. If some unreliable retailers among them have no former certification, a collinear label raises the demand of e-tailer $j$ by $\Phi\,\ell\,\rho^{-}_k\bar D_k$, where $\bar D_k>0$ is the belief gain in \cref{eq:D} at the belief of these buyers and at the average laxity of test $k$.
\end{proposition}

A collinear seal contains no information for a buyer who knows the former one. It adds reach at best: it pays only through buyers who read the new label and do not know the old one. \Cref{fig:former} shows both margins. In panel (a), the former seal raises the belief of a reader from 0.50 to 0.77. An independent new seal raises it further to 0.92, and a collinear one leaves it unchanged. In panel (b), the belief gain falls to zero along the edge $\beta(1)=1$ for every reputation.

\begin{figure}[htbp]
\centering
\caption{A new seal on top of a former certification}
\label{fig:former}
\includegraphics[width=\textwidth]{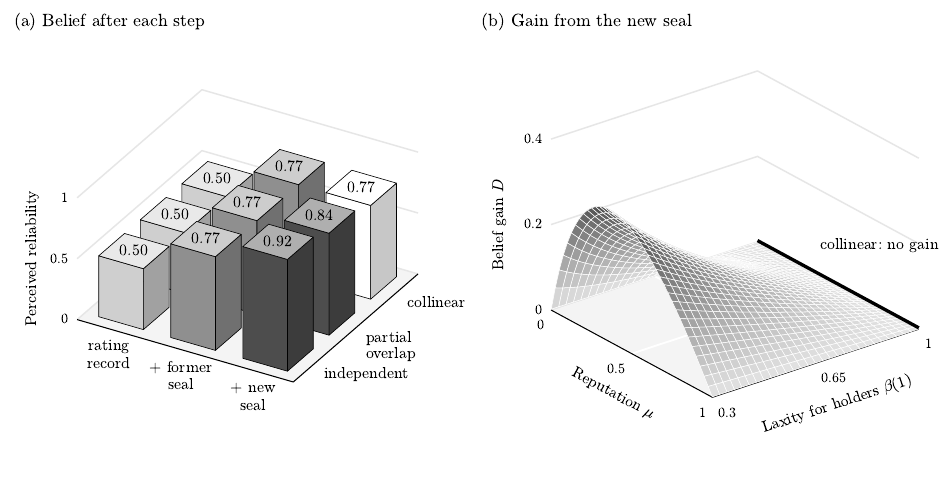}
\fignote{Panel (a): perceived reliability of an e-tailer after its rating record, its former seal and its new seal, for a buyer who reads both. The rating record alone gives 0.5, and the laxity of the former test is 0.3. The laxity of the new test for holders of the former seal, $\beta(1)$, is 0.3 (independent), 0.65 (partial overlap) and 1 (collinear). Panel (b): belief gain $D$ of the new seal from \cref{eq:D} by $\beta(1)$ and reputation $\mu$, which includes the former certification; $\eta=0.1$. The line marks collinear certification.}
\end{figure}

\subsection{A model of seal survival}

Let all retailers have the same class. The gain from displaying label $k$, before the fee, is
\begin{equation}
\Psi_k=\frac bN\Bigl[\bigl(\bar m+\lambda\ell\rho_k(\mu^k-\mu)\bigr)^2-\bigl(\bar m-\lambda\ell\rho_k(\mu-\mu^{\none}_k)\bigr)^2\Bigr],\qquad
\bar m=\frac{v-\ell(1-\mu)-w}{1+b}.
\label{eq:Psi}
\end{equation}

\begin{proposition}[Viability]
\label{prop:viability}
(i) A strict equilibrium that satisfies D1 and in which label $k$ is active exists if and only if $\Psi_k>f_k$. An equilibrium without any new seal always exists.
(ii) $\Psi_k$ is increasing in familiarity $\rho^0_k$, increasing when learning costs $G_k$ fall in the sense of first-order stochastic dominance, and decreasing in laxity $\beta_k$. It is zero for a collinear label.
(iii) Let the fees be equal, $f_k=f$, and order the labels so that $\Psi_1>\Psi_2\ge\dots\ge\Psi_K$. If $f\ge\Psi_1$, no new seal is effective. If $\Psi_2\le f<\Psi_1$, only label 1 can be effective. If $f<\Psi_2$, several labels are viable, but at most one is effective in any strict equilibrium.
\end{proposition}

The middle case is the ``one out of $K$'' outcome. It occurs for an interval of fees whenever one label dominates in familiarity or strictness. \Cref{fig:viability} shows an example with three labels that differ only in familiarity.

\begin{proposition}[Seals complement a middling reputation only]
\label{prop:middle}
For every fee $f_k>0$ there are reputations $0<\mu_{\min}\le\mu_{\max}<1$ such that label $k$ is not viable for $\mu<\mu_{\min}$ or $\mu>\mu_{\max}$.
\end{proposition}

A seal adds too little to cover its fee when the record is excellent or when it is bad. The result is consistent with the trust threshold of \citet{Adam2024} and with the finding of \citet{Elfenbein2015} that certificates are worth more to sellers with short track records.

\begin{figure}[htbp]
\centering
\caption{Viability of a seal by reputation and readership}
\label{fig:viability}
\includegraphics[width=0.88\textwidth]{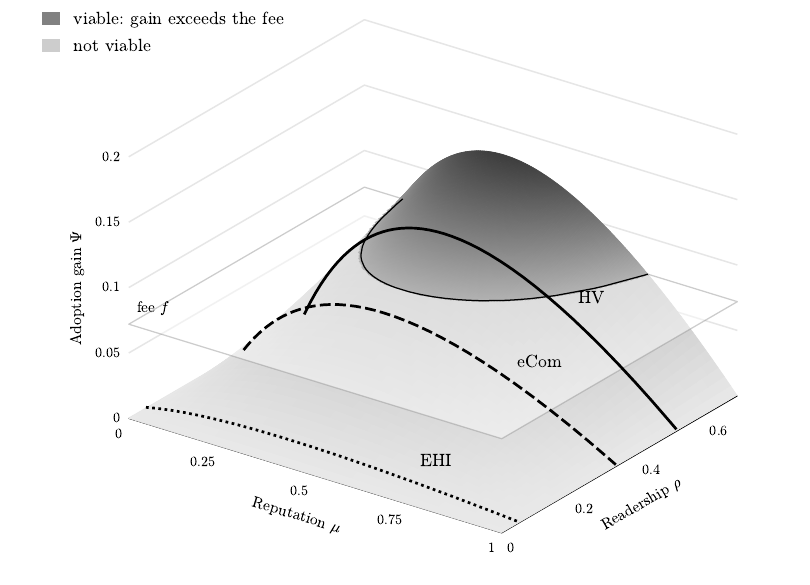}
\fignote{Numerical illustration only, not an estimate. The surface is the adoption gain $\Psi$ from \cref{eq:Psi}. A label is viable where the surface rises above the plane at the fee $f=0.072$. Lines show three labels with equal laxity $\beta=0.3$ and the readership values of \cref{fig:one}. Other parameters: $\eta=0.1$, $N=12$, $\gamma=5$, $\ell=1$ and $v-w=9$. Only the label with the largest readership is viable, for $\mu$ between 0.16 and 0.65.}
\end{figure}

\subsection{Scope of the result}

\begin{remark}[Former seals and bundles]
\label{rem:bundles}
An e-tailer can display two seals in the model, a former and a new one. Both affect demand if their tests are not collinear: the former through $\mu_j$, the latter through $D_k$. The bound of one applies to the two together only if they are collinear. The number of effective seals is thus bounded by the number of independent signals and not by the number of logos. Now suppose that retailers may display any set of new seals they have passed. The proof of \cref{thm:one} applies with ``label'' replaced by ``bundle of labels'': at most one bundle is active. The bundle is a single seal if the fee exceeds the additional gain from a second one, for which a sufficient condition is $\pi(A+\rho_{k'}\ell(1-\mu))-\pi(A)<f_{k'}$ for every second label $k'$, where $\pi(\cdot)$ is expected profit as a function of perceived quality and $A$ is the perceived quality reached with the first seal. In our data, six retailers receive a second seal from another certifier, between 4 and 336 weeks after the first (\cref{sec:res-former}).
\end{remark}

\begin{remark}[What breaks the result]
\label{rem:breaks}
Four assumptions carry the theorem. First, reliable retailers in a class are identical. If they had idiosyncratic preferences over certifiers, for example because one of them also serves a foreign market, two labels could coexist. Second, equilibria are strict. If reliable retailers were exactly indifferent between two labels, they could split. Third, there is no off-platform demand for seals. Retailers in fact also buy seals for their own website, for search engines or for other countries. Such holders make a second label visible in the data without making it effective on the platform: its effect is $\Phi\ell\rho_{k'}$ times the difference between the posterior it induces and the posterior without a seal. This is zero if the label is not read, and negative if its holders are adversely selected. Fourth, buyers know the former certification. If they do not, retailers with different former certifications look alike to them, and a collinear label can be active because of its reach (\cref{prop:former}); the theorem then bounds the number of labels that reliable retailers of a class use.
\end{remark}

\begin{remark}[Record versus grade]
\label{rem:record}
Reputation $\mu(r)$ may depend mainly on whether a record exists. Suppose that reliable retailers accumulate a visible record with probability $\chi_H$ and unreliable ones with probability $\chi_L<\chi_H$, because the latter exit or change their name. Then the existence of a record is good news. If grades are concentrated at the top for both types, the grade itself has a likelihood ratio close to one and moves $\mu$ very little.
\end{remark}

\subsection{Model-implied Predictions}
\label{sec:predictions}

The model yields five predictions.
\begin{enumerate}[label=\textbf{P\arabic*.},leftmargin=2.6em]
\item A visible record raises demand, whether or not seals are present (\cref{prop:reputation}).
\item At most one of the three seals has a positive demand effect as a new seal (\cref{thm:one}). An effect of zero for all three is also consistent with the model.
\item If one seal is effective, it is the one that most buyers can read (\cref{prop:viability}).
\item The effects of the other seals are zero or negative (\cref{prop:badnews}).
\item A new seal has a smaller effect for an e-tailer that holds a former certification, and none if the two are collinear and buyers know the former one (\cref{prop:former}).
\end{enumerate}

\section{Construction of the Data Set}
\label{sec:data}

The analysis file was built in four projects from raw platform files on offers, clicks and ratings since 2006. This section describes each step, because the selection rules determine what the estimates can and cannot show. \Cref{fig:pipeline} gives an overview, and \cref{app:data} documents inputs, software and tests.

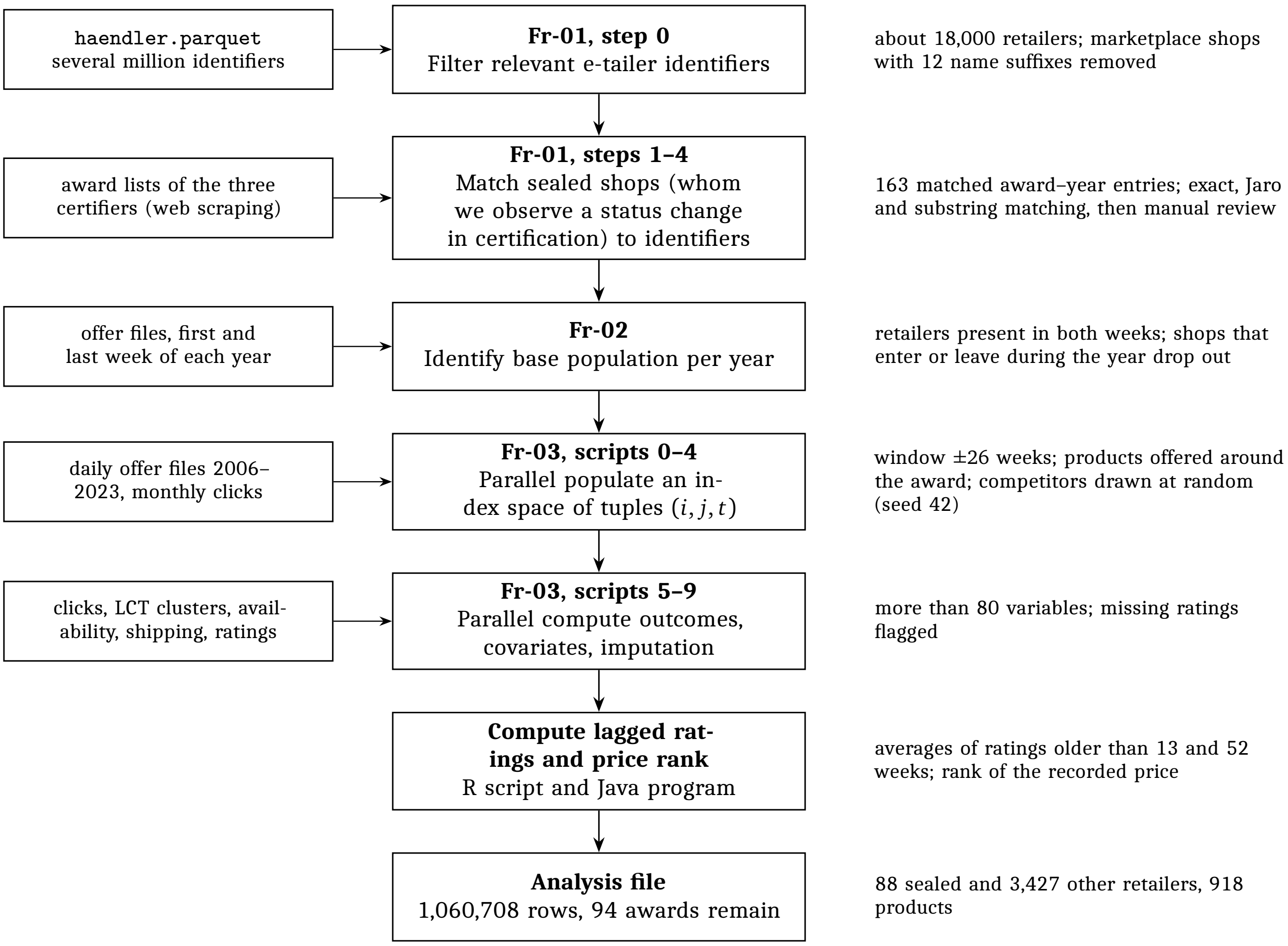
\begin{figure}[htbp]
\centering
\caption{Production of the analysis file}
\label{fig:pipeline}
\resizebox{\textwidth}{!}{\begin{tikzpicture}[
  box/.style={draw,line width=.5pt,align=center,text width=4.7cm,minimum height=1.05cm,font=\footnotesize},
  inp/.style={draw,line width=.5pt,align=center,text width=3.7cm,font=\scriptsize,minimum height=.95cm},
  outp/.style={align=left,text width=4.9cm,font=\scriptsize},
  a/.style={-{Stealth[length=1.8mm]},line width=.5pt},b/.style={-{Stealth[length=1.5mm]}},node distance=.5cm and .7cm]
\node[box] (s0) {\textbf{Fr-01, step 0}\\Filter relevant e-tailer identifiers};
\node[box,below=of s0] (s1) {\textbf{Fr-01, steps 1--4}\\Match sealed shops (whom we observe a status change in certification) to identifiers};
\node[box,below=of s1] (s2) {\textbf{Fr-02}\\Identify base population per year};
\node[box,below=of s2] (s3) {\textbf{Fr-03, scripts 0--4}\\Parallel populate an index space of tuples $(i,j,t)$};
\node[box,below=of s3] (s4) {\textbf{Fr-03, scripts 5--9}\\Parallel compute outcomes, covariates, imputation};
\node[box,below=of s4] (s5) {\textbf{Compute lagged ratings and price rank}\\R script and Java program};
\node[box,below=of s5] (s6) {\textbf{Analysis file}\\1{,}060{,}708 rows, 94 awards remain};
\foreach \x/\y in {s0/s1,s1/s2,s2/s3,s3/s4,s4/s5,s5/s6} \draw[a] (\x) -- (\y);
\node[inp,left=of s0] (i0) {\texttt{haendler.parquet}\\several million identifiers};
\node[inp,left=of s1] (i1) {award lists of the three certifiers (web scraping)};
\node[inp,left=of s2] (i2) {offer files, first and last week of each year};
\node[inp,left=of s3] (i3) {daily offer files 2006--2023, monthly clicks};
\node[inp,left=of s4] (i4) {clicks, LCT clusters, availability, shipping, ratings};
\foreach \k in {0,1,2,3,4} \draw[b] (i\k) -- (s\k);
\node[outp,right=of s0] {about 18{,}000 retailers; marketplace shops with 12 name suffixes removed};
\node[outp,right=of s1] {163 matched award--year entries; exact, Jaro and substring matching, then manual review};
\node[outp,right=of s2] {retailers present in both weeks; shops that enter or leave during the year drop out};
\node[outp,right=of s3] {window $\pm26$ weeks; products offered around the award; competitors drawn at random (seed 42)};
\node[outp,right=of s4] {more than 80 variables; missing ratings flagged};
\node[outp,right=of s5] {averages of ratings older than 13 and 52 weeks; rank of the recorded price};
\node[outp,right=of s6] {88 sealed and 3{,}427 other retailers, 918 products};
\end{tikzpicture}}
\fignote{Centre: processing steps. Right: result or rule of each step. \src{documentation of the projects Fr-01 to Fr-04; last box computed from the file.} The number of raw identifiers is given as more than 2 million, 3 million and 3.5 million in different documents.}
\end{figure}

\subsection{Step 1: sealed retailers}

\paragraph{Filtering.} The platform's e-tailer file contains several million identifiers. Most of them are small shops that sell through marketplaces (such as Amazon or eBay) and are listed under a combined name. Twelve suffixes identify them, for example \texttt{-am-de} for sellers on the German site of a large marketplace. Let $\mathcal J$ be the set of identifiers and $\mathcal X$ the set of suffixes. The admissible cleaned set is
\begin{equation}
\mathcal J^{*}=\mathcal J\setminus\{j\in\mathcal J:\ \text{the name of } j \text{ contains an element of } \mathcal X\}.
\end{equation}
Only about 18{,}000 relevant e-tailers remain.

\paragraph{Matching.} The certifiers publish their members under company or shop names, not under platform identifiers. Award dates were collected by web scraping. The names were matched to $\mathcal J^{*}$ in four rounds: exact matches, the most similar names according to the similarity index of \citet{Jaro1989}, common beginnings or endings of the two strings, and a manual review of all remaining match candidates. \Cref{tab:matching} shows the result by certifier and period. The EHI list yields the most matches, almost all of them German shops. The HV list yields the fewest. A sealed shop that could not be matched is treated as an unsealed e-tailer if it appears among the competitors, which biases the estimates for seals towards zero.

\begin{table}[htbp]
\centering
\begin{threeparttable}
\caption{Sealed retailers: matched entries and awards in the analysis file}
\label{tab:matching}
\footnotesize
\begin{tabular}{lcccccc}
\toprule
Year of award & 2000--05 & 2006--10 & 2011--15 & 2016--20 & 2021--22 & Total \\
\midrule
\multicolumn{7}{l}{\textit{Panel A. Matched to a platform retailer}} \\
HV & 5 & 1 & 6 & 5 & 2 & 19 \\
eCom & 6 & 8 & 12 & 12 & 3 & 41 \\
EHI & 12 & 25 & 33 & 24 & 9 & 103 \\
All & 23 & 34 & 51 & 41 & 14 & 163 \\
\addlinespace
\multicolumn{7}{l}{\textit{Panel B. In the analysis file}} \\
HV & -- & 1 & 6 & 4 & 5 & 16 \\
eCom & -- & 10 & 17 & 9 & 3 & 39 \\
EHI & -- & 8 & 12 & 12 & 7 & 39 \\
All & -- & 19 & 35 & 25 & 15 & 94 \\
\bottomrule
\end{tabular}
\begin{tablenotes}[flushleft]\footnotesize
\item \textit{Notes:} The two panels are not nested. Panel A displays raw, uncorrected initial e-tailer matches from May 2024; the later project works with a matrix of 296 final award identifiers. Some cells in Panel B exceed those in Panel A, so the later matrix contains awards that are missing in the earlier table. The usable platform analysis data start only in 2006 -- therefore 94 awards remain.
\end{tablenotes}
\end{threeparttable}
\end{table}

\subsection{Step 2: base population}

For each year, the project counts the retailers of $\mathcal J^{*}$ that appear in the offer files of both the first and the last week. Shops that enter or leave during the year are not counted. This population serves as a benchmark for how representative the matched retailers are. It does not restrict the analysis file.

\subsection{Step 3: the index space}
\label{sec:indexspace}

An observation is a tuple $(i,j,t)$ of product, e-tailer and week. With Unix time $u$ in seconds and the origin $u_0$ at 14 May 2007, the week is simply given as
\begin{equation}
t(u)=\Bigl\lfloor \frac{u-u_0}{604{,}800}\Bigr\rfloor .
\label{eq:week}
\end{equation}
For every award $g$ of an e-tailer $j_g$ in week $t_g$, tuples are selected in three steps.

\emph{Products.} Let $o_{ijt}=1$ if e-tailer $j$ offers product $i$ in week $t$, and $o_{ijt}=0$ otherwise. Only products that the sealed e-tailer offers around the award are eligible:
\begin{equation}
\mathcal I_g=\Bigl\{i:\ \textstyle\sum_{t=t_g-\omega}^{t_g+\omega}o_{ij_gt}\ \ge\ 2\omega-1\Bigr\},\qquad \omega=4 .
\label{eq:offered}
\end{equation}
From $\mathcal I_g$, the project first took the products with the most clicks in the 26 weeks around the award. This rule was later replaced by a random draw, for reasons explained in \cref{sec:selection}. The analysis file contains up to ten randomly drawn products per award.

\emph{Competitors.} For each selected product, all other retailers that offer it at the time of the award are candidates,
\begin{equation}
\mathcal J_g(i)=\{j\in\mathcal J^{*}:\ j\ne j_g,\ o_{ijt_g}=1\}.
\end{equation}
If there are more candidates than allowed, a random subset is drawn. The random number generator uses a fixed seed, so the draw can be repeated.

\emph{Weeks.} Each e-tailer--product pair is followed for up to 26 weeks before and after the award. Weeks in which the offer does not exist are absent, so the panel is unbalanced.

\Cref{fig:sample} describes the resulting file. The median product has 17 competitors, and 8 percent of the products are at or close to the limit of 100. The median pair is observed for 45 of 53 possible weeks. The same tuple can enter the comparison group of more than one award; this concerns 2{,}891 rows.

\begin{figure}[htbp]
\centering
\caption{The analysis file}
\label{fig:sample}
\includegraphics[width=\textwidth]{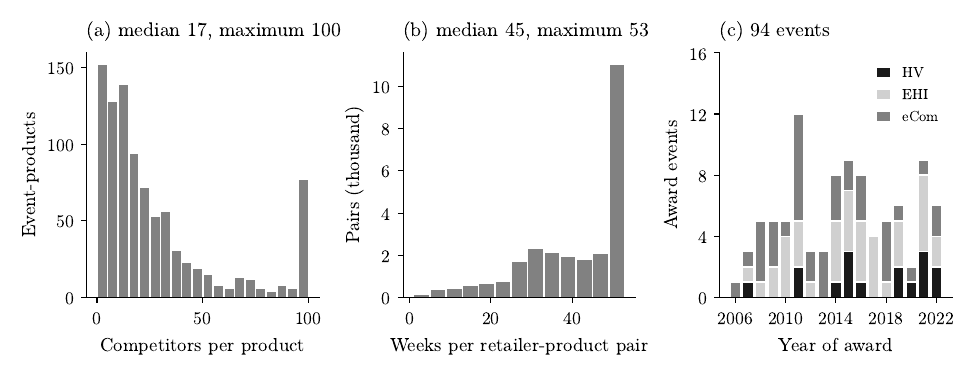}
\fignote{\tDes{} Counts: (a) distribution of the number of competitors per award and product, (b) distribution of the number of weeks per e-tailer--product pair in thousand pairs, (c) awards by year and certifier.}
\end{figure}

\subsection{Step 4: outcomes and covariates}

Clicks are aggregated from monthly click files. Last-click-throughs come from separate files in which clicks had been grouped into search spells beforehand. Offers, availability, shipping cost and ratings are joined by e-tailer, product and week. Missing ratings are filled in steps, and flags record where this happened. In the analysis file, every flagged rating has the value zero.

Two variables were added at the end, by an R script and, in parallel, by a Java program that processes one e-tailer at a time. The first is a pair of lagged ratings. For e-tailer $j$ and a lag of $\Delta\in\{13,52\}$ weeks, it is
\begin{equation}
\text{MA}^{\Delta}_{jt}=\frac{1}{|\mathcal S_{jt}|}\sum_{(i,t')\in\mathcal S_{jt}}\text{grade}_{jt'},\qquad \mathcal S_{jt}=\{(i,t'):\ t'<t-\Delta\},
\label{eq:lagged}
\end{equation}
where $\text{grade}_{jt'}$ is the trailing one-year grade in week $t'$ and $\mathcal S_{jt}$ contains the observed product-weeks of the e-tailer. Despite its name, this is not a moving average over 13 or 52 weeks. It is the mean over the entire history that is older than $\Delta$ weeks, weighted by the number of products observed in each week, and it includes the zeros of unrated weeks. The second variable is the rank of the price among the sampled offers for a product and week. Offers without a recorded price have the value zero in the data and therefore receive the best rank. Of all cells with rank one, 99.7 percent have no recorded price. We correct for this below.

\subsection{Versions, checks and reproducibility}
\label{sec:rules}

Three versions of the index space were computed. The first draws up to 200 frequently clicked products per award and 10 competitors (3.5 million observations). The second draws up to 400 random products and 20 competitors (7.7 million). The third, which we use, draws 10 random products and up to 100 competitors. \Cref{tab:rules} compares the documented rules with the delivered file. Most rules hold exactly. Three deviations remain. Only 94 of 296 awards remain in the final analysis; the documentation does not explain this large difference. Likely reasons are that no product satisfied \cref{eq:offered} (no ratings on the platform yet) or that the award lies outside the period of the platform data. The limit on competitors is higher than documented. And 11 percent of the sealed offers even fall short of the minimum seven weeks around the award.

\begin{table}[htbp]
\centering
\begin{threeparttable}
\caption{Documented rules and the delivered analysis file}
\label{tab:rules}
\footnotesize
\begin{tabular}{L{3.5cm}L{5.2cm}L{5.6cm}}
\toprule
Rule & Documentation & Analysis file \\
\midrule
Week index & origin 14 May 2007, 604{,}800 seconds per week & formula reproduces the index in all rows \\
Range of the index & $-26$ to 832 & $-55$ to 814 (April 2006 to December 2022) \\
Event window & 26 weeks before and after & $-26$ to $+26$ \\
Award events & 296 identifiers & 94 \\
Products per award & 200 most clicked, or a random draw & at most 10, random; exactly 10 in 91 of 94 events \\
Competitors per product & at most 10 (20 in one version) & at most 100; median 17 \\
Offered around the award & at least $2\omega-1=7$ of 9 weeks for $\omega=4$ & met by 89 percent of the sealed offers \\
Maximum size & $296\times52\times200\times11=33.9$ million & 1{,}060{,}708 rows \\
Tuples in several events & allowed & 2{,}891 repeated $(i,j,t)$, none within an event \\
Missing raw data & flagged & 16.7 percent of rows, mostly 2009 to 2011 \\
\bottomrule
\end{tabular}
\begin{tablenotes}[flushleft]\footnotesize
\item \textit{Notes:} \tDoc{} \src{documentation of projects Fr-03 and Fr-04; right column computed from \texttt{transformed\_results\_202504051342.csv}.} The documentation describes one missing week as admissible, while the inequality admits two.
\end{tablenotes}
\end{threeparttable}
\end{table}

According to the project documentation, the index space can be reproduced completely with a fixed seed. The computation of all covariates and an auxiliary data set with four instrumental variables were planned but are not marked as completed. We therefore do not report instrumental variable or machine learning estimates.

\subsection{Selection built into the data}
\label{sec:selection}

The production rules create six kinds of selection.
\begin{enumerate}[label=(\roman*)]
\item \emph{Products chosen by clicks.} In the first version, mean clicks in the nine weeks from the award (0.424) exceed those in the eight weeks before (0.415; $t$ statistic 3.09, $p=0.002$). In the random version they fall from 0.084 to 0.082 ($t$ statistic $-2.56$, $p=0.011$). Choosing products by their clicks near the event builds a peak around the event into the data, for treated and comparison retailers alike (\cref{fig:topn}). The sign of a before--after comparison depends on the selection rule, so we use random selection.
\item \emph{Products alive at the award.} \Cref{eq:offered} requires offers around the award. Products enter the sample before and leave it after the event, which produces a hump in activity that has nothing to do with the seal.
\item \emph{New offers only.} The loading routine considers offer spells that begin between 52 weeks before and 26 weeks after the award. Long-running offers with unchanged prices are left out.
\item \emph{Matched retailers.} Shops with common or ambiguous names are harder to match and may be missing among the sealed retailers.
\item \emph{Competitors at the award.} Competitors are drawn from those active in the award week. Later entrants are not in the comparison group.
\item \emph{Former certifications.} A seal obtained before the platform data begin, or one that was not matched, is not in the file. Such an e-tailer counts as unsealed before the award.
\end{enumerate}
Event $\times$ product $\times$ week effects absorb (i) and (ii) as long as they affect all sellers of a product equally. The next three limit external validity. The last one changes the interpretation of the estimates (\cref{sec:strategy}).

\subsection{Variables used in the analysis}

\paragraph{Demand.} The outcomes are weekly clicks and last-click-throughs (LCTS) of product $i$ at e-tailer $j$. Most cells are zero: 4.9 percent have a click and 3.7 percent a last-click-through. The LCTS variable takes larger values than clicks in 17 percent of the cells in which it is positive, and values such as 4, 6, 9 and 12 occur often. It therefore cannot be a simple weekly subset of clicks, and we treat both variables as demand indices, not as counts of sales. \Cref{tab:reputation-robust} shows that the main result also holds for a binary indicator of any last-click-through.

\paragraph{Reputation.} The data contain the trailing one-year average of e-tailer grades. We separate it into two variables. \emph{Rated} equals one if at least one valid rating exists in the trailing year, which holds for 22 percent of observations. \emph{Grade goodness} is five minus the grade, so that higher values are better. The separation is necessary because the raw variable codes unrated retailers as zero, which on a scale from 1 (best) to 5 (worst) lies beyond the best grade. The median grade among rated observations is 1.4, so records are concentrated near the top.

\paragraph{Seals.} Three dummies switch from zero to one in the week after the award. Each event concerns exactly one new seal. Within an event window, the sum of the three dummies is therefore identical to an indicator for sealed retailers after the award, a fact we return to in \cref{sec:strategy}. The dummies record only the seal of the event and not a former certification. Six of the 88 retailers received two seals from different certifiers, 4, 10, 11, 57, 77 and 336 weeks apart. Five of the six pairs combine the HV and the eCom seal. The former seal is coded as zero in the window of the second award. We correct this in \cref{sec:res-former}.

\begin{table}[htbp]
\centering
\begin{threeparttable}
\caption{Descriptive statistics}
\label{tab:descriptives}
\footnotesize
\begin{tabular}{lcccccc}
\toprule
 & \multicolumn{2}{c}{All} & \multicolumn{2}{c}{Sealed retailers} & \multicolumn{2}{c}{Comparison retailers} \\
\cmidrule(lr){2-3}\cmidrule(lr){4-5}\cmidrule(lr){6-7}
 & Mean & SD & Mean & SD & Mean & SD \\
\midrule
Last-click-throughs (LCTS) & 0.063 & 0.505 & 0.087 & 0.547 & 0.062 & 0.504 \\
Clicks & 0.049 & 0.216 & 0.083 & 0.276 & 0.048 & 0.214 \\
Any last-click-through & 0.037 & & 0.059 & & 0.036 & \\
Any click & 0.049 & & 0.082 & & 0.048 & \\
Rated in trailing year & 0.217 & 0.412 & 0.165 & 0.371 & 0.219 & 0.414 \\
Grade if rated (1 = best) & 1.96 & 1.13 & 1.66 & 1.07 & 1.97 & 1.13 \\
Offer price recorded & 0.397 & & 0.240 & & 0.403 & \\
Price rank if recorded & 35.1 & 23.4 & 19.1 & 18.8 & 35.4 & 23.4 \\
Availability if recorded & 0.70 & 1.14 & 0.69 & 1.06 & 0.70 & 1.15 \\
\midrule
Observations & \multicolumn{2}{c}{1{,}060{,}708} & \multicolumn{2}{c}{36{,}257} & \multicolumn{2}{c}{1{,}024{,}451} \\
Retailers & \multicolumn{2}{c}{3{,}515} & \multicolumn{2}{c}{88} & \multicolumn{2}{c}{3{,}427} \\
Products & \multicolumn{2}{c}{918} & \multicolumn{2}{c}{918} & \multicolumn{2}{c}{890} \\
\bottomrule
\end{tabular}
\begin{tablenotes}[flushleft]\footnotesize
\item \textit{Notes:} \tDes{} Means, standard deviations and counts. \src{computed from the analysis file.} Product--retailer--week observations within 26 weeks of a seal award. The availability index ranges from $-1$ to 2 (2 = in stock); one miscoded value of $-84$ is set to $-1$. The price rank is the rank of an offer among the sampled offers for the same product and week, for offers with a recorded price.
\end{tablenotes}
\end{threeparttable}
\end{table}

\Cref{tab:descriptives} reports descriptive statistics. Sealed retailers receive more clicks per product than comparison retailers and are rated less often. The offer price is recorded in only 40 percent of the cells, and 60 percent of the cells with clicks have no recorded price. We therefore use three offer controls: an indicator for a recorded price, and the price rank and the availability index for offers that have one. This replaces the price rank of the source, in which missing prices count as the best price. The coefficients of interest change little (\cref{tab:rankcheck} in the appendix).

\begin{figure}[htbp]
\centering
\caption{Mean clicks of sealed retailers and competitors around the award}
\label{fig:rawmeans}
\includegraphics[width=\textwidth]{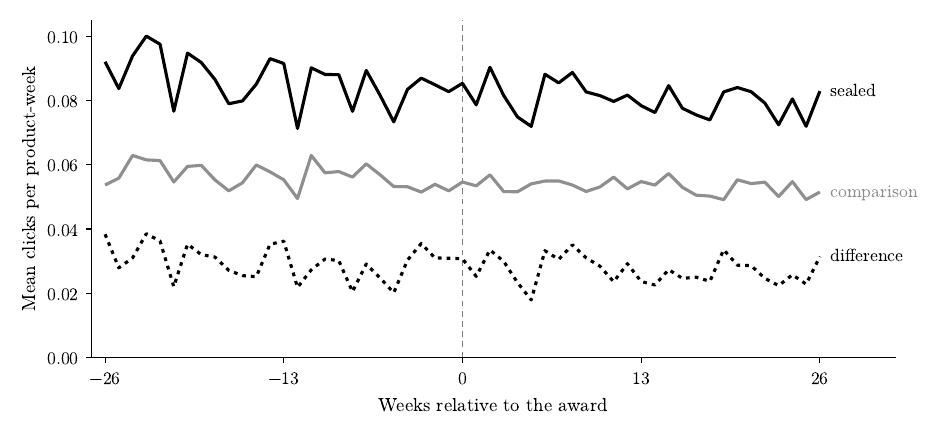}
\fignote{\tDes{} Weekly means of \texttt{clicks\_ijt}; no model is estimated. ``Difference'' is the mean of sealed minus the mean of comparison retailers. The mean for sealed retailers is 0.082 in the eight weeks before and 0.083 in the nine weeks from the award. The corresponding means in \cref{tab:ttests} are 0.084 and 0.082, so figure and table come from different draws of the same rule. Second version of the data: up to 400 random products per e-tailer, 20 competitors per product. The vertical line marks the award week.}
\end{figure}

\Cref{fig:rawmeans} plots mean clicks around the award. Sealed retailers are clicked more often than their competitors throughout. Both series decline slowly. The difference shows no visible break at the award.

\section{Empirical Strategy}
\label{sec:strategy}

We use the word \emph{effect} for the model and for difference-in-differences estimates under the parallel trends assumption stated below. All other coefficients describe associations.

\subsection{Reputation}

For the record we compare retailers that list the same product in the same week. The estimating equation is
\begin{equation}
y_{ijt}=\alpha_1\,\text{Rated}_{jt}+\alpha_2\,\text{Goodness}_{jt}+\textstyle\sum_k\delta_k\,\text{Seal}^k_{jt}+X_{ijt}'\kappa+\phi_{git}+\psi+\varepsilon_{ijt},
\label{eq:reputation}
\end{equation}
where $y_{ijt}$ is the demand index of product $i$ at e-tailer $j$ in week $t$, $k$ indexes the three seals, and $g$ indexes award events. The vector $X_{ijt}$ contains the three offer controls, and $\varepsilon_{ijt}$ is the error term. The event $\times$ product $\times$ week effects $\phi_{git}$ absorb product life cycles, seasonality and the number of competing offers. The term $\psi$ is either zero, an e-tailer effect $\psi_j$, or an event $\times$ product $\times$ e-tailer effect $\psi_{gij}$. The three versions move from a comparison between retailers to a comparison of an e-tailer, or of a single offer, with itself over time. Standard errors are clustered by e-tailer, the level at which reputation varies.

The comparison between retailers is confounded by size: popular shops collect more ratings. E-tailer effects remove permanent differences, but not the feedback from sales to reviews. As a partial remedy we also use the record 13 weeks earlier. None of these comparisons identifies a causal effect of the record.

\subsection{Seals: three designs}

\paragraph{Within sealed retailers.} The source analysis regresses outcomes on one seal dummy at a time with product and e-tailer fixed effects. The sample consists of product-weeks in which only sealed retailers list the product. We reproduce these estimates and add permutation inference, because only five retailers with an HV seal are in this sample. Conventional clustered standard errors are unreliable with so few treated units \citep{ConleyTaber2011}. We reassign the seal labels at random across award events and compare the estimate with the resulting distribution.

\paragraph{Event study within sealed retailers.} The second design replaces the single dummy by bins of event time. It reads
\begin{equation}
y_{ijt}=\sum_{h\neq-1}\zeta_h\,\1\{t\in h\}+\sum_k\delta_k\,\text{Seal}^k_{jt}+X_{ijt}'\kappa+\xi_i+\xi_j+\varepsilon_{ijt},
\label{eq:eventstudy}
\end{equation}
where $h$ indexes the bins, the four weeks before the award ($h=-1$) are the reference, and $\xi_i$ and $\xi_j$ are product and e-tailer effects. In the sample of sealed retailers, each event has exactly one seal, which is switched on in every week after the award week. The identity $\sum_k\text{Seal}^k_{jt}=\sum_{h>0}\1\{t\in h\}$ therefore holds exactly. Adding a constant to all three $\delta_k$ and subtracting it from all post-award $\zeta_h$ leaves the fit unchanged. The \emph{level} of the seal coefficients and of the post-award coefficients is not identified. Two objects are: the sum $\zeta_h+\delta_k$ and the \emph{differences} between seals. We report only these.

\paragraph{Stacked difference-in-differences.} The third design uses the competitors. Each award event forms a stack of the sealed e-tailer and all sampled competitors for the same products \citep{Cengiz2019}. We estimate
\begin{equation}
y_{gijt}=\sum_{k}\tau_k\,\1\{j\text{ sealed with }k\text{ in }g\}\times\1\{t>0\}+\psi_{gij}+\phi_{git}+\varepsilon_{gijt}
\label{eq:stacked}
\end{equation}
for windows of 4, 8, 16 and 26 weeks, where $t$ is measured relative to the award. Comparison units in a stack never receive a seal in that stack. This avoids the comparisons between early and late adopters that bias two-way fixed effects estimators under staggered adoption \citep{GoodmanBacon2021,CallawaySantAnna2021,SunAbraham2021}. The coefficient $\tau_k$ is the average effect of award $k$ if, without the award, the sealed e-tailer's demand for a product had moved in parallel with that of its competitors:
\begin{equation}
\E[y_{t}(0)-y_{t'}(0)\mid\text{sealed}]=\E[y_{t}(0)-y_{t'}(0)\mid\text{not sealed}],\qquad t>0>t',
\end{equation}
where $y_t(0)$ denotes demand in week $t$ without the award.

\subsection{Former certifications and collinearity}
\label{sec:formerid}

A former certification enters the estimates in two ways. First, a former seal is constant within the event window, except in the three cases in which two awards are less than 12 weeks apart. It is collinear with the e-tailer effects in \cref{eq:eventstudy} and with the offer effects $\psi_{gij}$ in \cref{eq:stacked}, and its level is not identified. The coefficient $\tau_k$ therefore measures what the new seal adds to the certifications that an e-tailer already holds. Second, the size of this increment depends on the overlap of the tests. \Cref{prop:former} implies that it is zero if the new seal is collinear with a former one that buyers know. The estimate for all awards is an average over retailers with and without a former certification. If half of them held a collinear one, it would be half the effect of a first seal.

For the awards in our data we separate the two groups and estimate
\begin{equation}
y_{gijt}=\tau^{\text{first}}\,\mathit{First}_{gj}\,\1\{t>0\}+\tau^{\text{add}}\,\mathit{Add}_{gj}\,\1\{t>0\}+\psi_{gij}+\phi_{git}+\varepsilon_{gijt},
\label{eq:former}
\end{equation}
where $\mathit{First}_{gj}=1$ if award $g$ is the first seal of e-tailer $j$ in the data, and $\mathit{Add}_{gj}=1$ if the e-tailer received another seal before. Both are zero for competitors. The model predicts $\tau^{\text{add}}\le\tau^{\text{first}}$ at equal reputation and readership, with $\tau^{\text{add}}=0$ under collinearity. The first group may contain retailers with an unobserved former certification, which moves $\tau^{\text{first}}$ towards $\tau^{\text{add}}$.

\subsection{Threats to identification}
\label{sec:threats}

Retailers choose when to apply for a seal. The estimates are biased upwards if retailers apply when they expand or relaunch their shop, and downwards if they apply when demand falls. The date at which the seal became visible on the platform is unknown and may lag the award, which biases short-window estimates towards zero. Sealed shops that could not be matched to a platform identifier may be among the competitors, with the same consequence. Competitors may lose demand to a sealed e-tailer, which inflates the difference-in-differences estimate; \cref{lem:price} predicts such spillovers. The sample contains products offered in the award week, so products enter and leave it in a pattern centred on the award (\cref{sec:selection}).

\endgroup

\section{Results and Discussion}
\begingroup\demote
\section{Results}
\label{sec:results}

\subsection{Overview}
\label{sec:res-overview}

\Cref{fig:effectmap} draws each main estimate as an arrow from zero. All arrows for the visible record point up and are significant, and they shorten as the comparison becomes stricter. The arrows for the three seals in the stacked design are short, differ in direction for clicks, and have wide intervals. Within sealed retailers, only the HV arrow points up.

\begin{figure}[htbp]
\centering
\caption{Direction and size of the main estimates}
\label{fig:effectmap}
\includegraphics[width=\textwidth]{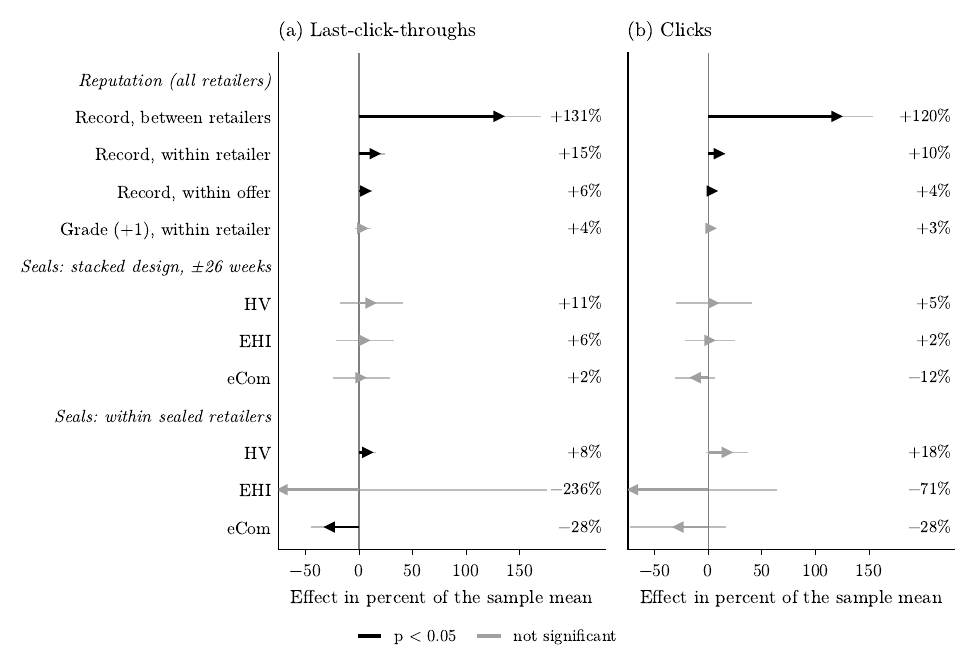}
\fignote{\tEst{} Arrows run from zero to the OLS coefficient, in percent of the mean of the outcome in the estimation sample. Black arrows have $p<0.05$, grey arrows are not significant. Thin lines are 95 percent confidence intervals based on clustered standard errors, cut at the frame. The EHI arrows in the last block extend beyond the frame. The significance of HV within sealed retailers does not survive the permutation test in \cref{tab:seal-within}.}
\end{figure}

\subsection{Reputation}
\label{sec:res-reputation}

\Cref{tab:reputation} reports the estimates of \cref{eq:reputation}. Column (1) compares retailers that offer the same product in the same week. A visible record is associated with 0.083 additional last-click-throughs, 1.3 times the sample mean. Column (2) adds e-tailer fixed effects, and the coefficient falls to 0.010, or 15 percent of the mean. Most of the raw gap therefore reflects permanent differences between retailers that collect ratings and retailers that do not. Column (3) compares the same product at the same e-tailer in rated and unrated weeks. The coefficient is 0.004, or 6 percent of the mean. It is significant at the five percent level, and the coefficient in column (2) at the one percent level. For clicks, the coefficient with e-tailer fixed effects is 10 percent of the mean.

Among rated retailers, a better grade has a coefficient close to zero in all six columns. With e-tailer fixed effects, the 95 percent confidence interval for an improvement by one grade ranges from $-0.002$ to $0.007$ last-click-throughs, or from $-4$ to 11 percent of the mean.

\begin{table}[htbp]
\centering
\begin{threeparttable}
\caption{Visible record, grade and demand}
\label{tab:reputation}
\scriptsize
\setlength{\tabcolsep}{3pt}
\begin{tabular}{lcccccc}
\toprule
 & \multicolumn{3}{c}{Last-click-throughs} & \multicolumn{3}{c}{Clicks} \\
\cmidrule(lr){2-4}\cmidrule(lr){5-7}
 & (1) & (2) & (3) & (4) & (5) & (6) \\
\midrule
Rated (visible record) & $0.0826^{***}$\,\upS & $0.0096^{***}$\,\upS & $0.0040^{**}$\,\upS & $0.0588^{***}$\,\upS & $0.0051^{***}$\,\upS & $0.0019^{**}$\,\upS \\
 & $(0.0124)$ & $(0.0029)$ & $(0.0020)$ & $(0.0083)$ & $(0.0014)$ & $(0.0009)$ \\
Grade goodness $(5-\text{grade})$ & $0.0010$\,\upN & $0.0022$\,\upN & $0.0017$\,\upN & $0.0005$\,\upN & $0.0012$\,\upN & $0.0005$\,\upN \\
 & $(0.0036)$ & $(0.0024)$ & $(0.0013)$ & $(0.0029)$ & $(0.0012)$ & $(0.0005)$ \\
HV seal & $0.0077$\,\upN & $-0.0089$\,\dnN & $0.0082$\,\upN & $0.0177^{**}$\,\upS & $-0.0087$\,\dnN & $0.0024$\,\upN \\
 & $(0.0162)$ & $(0.0098)$ & $(0.0096)$ & $(0.0080)$ & $(0.0116)$ & $(0.0080)$ \\
EHI seal & $0.0030$\,\upN & $-0.0050$\,\dnN & $0.0045$\,\upN & $0.0118$\,\upN & $0.0069$\,\upN & $0.0003$\,\upN \\
 & $(0.0140)$ & $(0.0139)$ & $(0.0087)$ & $(0.0098)$ & $(0.0063)$ & $(0.0057)$ \\
eCom seal & $0.0421^{***}$\,\upS & $-0.0039$\,\dnN & $0.0014$\,\upN & $0.0378^{***}$\,\upS & $-0.0098^{*}$\,\dnN & $-0.0063$\,\dnN \\
 & $(0.0146)$ & $(0.0084)$ & $(0.0076)$ & $(0.0122)$ & $(0.0057)$ & $(0.0044)$ \\
\addlinespace
Offer price recorded & $0.0330^{***}$\,\upS & $0.0541^{***}$\,\upS & $0.0209^{***}$\,\upS & $0.0224^{***}$\,\upS & $0.0374^{***}$\,\upS & $0.0181^{***}$\,\upS \\
 & $(0.0078)$ & $(0.0057)$ & $(0.0031)$ & $(0.0041)$ & $(0.0026)$ & $(0.0014)$ \\
Price rank$/100$ (if recorded) & $-0.1020^{***}$\,\dnS & $-0.0995^{***}$\,\dnS & $-0.0393^{***}$\,\dnS & $-0.0767^{***}$\,\dnS & $-0.0708^{***}$\,\dnS & $-0.0345^{***}$\,\dnS \\
 & $(0.0138)$ & $(0.0122)$ & $(0.0058)$ & $(0.0080)$ & $(0.0063)$ & $(0.0028)$ \\
Availability (if recorded) & $0.0176^{***}$\,\upS & $0.0060^{***}$\,\upS & $0.0007$\,\upN & $0.0134^{***}$\,\upS & $0.0048^{***}$\,\upS & $0.0008$\,\upN \\
 & $(0.0034)$ & $(0.0021)$ & $(0.0012)$ & $(0.0023)$ & $(0.0011)$ & $(0.0005)$ \\
\midrule
Event $\times$ product $\times$ week FE & Yes & Yes & Yes & Yes & Yes & Yes \\
Retailer FE & No & Yes & -- & No & Yes & -- \\
Event $\times$ product $\times$ retailer FE & No & No & Yes & No & No & Yes \\
Observations & 1{,}060{,}708 & 1{,}060{,}708 & 1{,}060{,}708 & 1{,}060{,}708 & 1{,}060{,}708 & 1{,}060{,}708 \\
Retailer clusters & 3{,}515 & 3{,}515 & 3{,}515 & 3{,}515 & 3{,}515 & 3{,}515 \\
$R^2$ & 0.181 & 0.222 & 0.379 & 0.226 & 0.297 & 0.454 \\
\bottomrule
\end{tabular}
\begin{tablenotes}[flushleft]\footnotesize
\item \textit{Notes:} OLS coefficients of \cref{eq:reputation}, in units of the outcome per product-week. \effkey The unit is product $i$ at retailer $j$ in week $t$. \emph{Rated} equals one if the retailer has at least one valid rating in the trailing year. \emph{Grade goodness} is $5-\text{grade}$, demeaned among rated retailers and set to zero for unrated ones, so that higher values are better. The sample means of the outcomes are 0.063 (last-click-throughs) and 0.049 (clicks). Standard errors clustered by retailer in parentheses. $^{***}p<0.01$, $^{**}p<0.05$, $^{*}p<0.10$.
\end{tablenotes}
\end{threeparttable}
\end{table}

Both results are consistent with prediction P1 in the form of \cref{rem:record}: demand varies with the existence of a record. Grades are concentrated near the best value, so they discriminate little between rated retailers. \citet{JinKato2006} obtain a similar separation, in which reputation identifies good-faith sellers without ranking them, and scores are compressed in other markets as well \citep{NoskoTadelis2015,FilippasHortonGolden2022}. \citet{HacklWinterEbmer2020} estimate that a deterioration by one grade reduces clicks on Geizhals by about ten percent. One possible reason for the difference is that only one observation in five is rated in our sample, so that the existence of a record carries most of the information.

The result holds for a binary outcome and for the record 13 weeks earlier (\cref{tab:reputation-robust}). With the lagged record, the coefficient with e-tailer fixed effects is 0.007 for last-click-throughs and 0.003 for clicks. Both are significant at the five percent level. Feedback from current sales to current reviews does not account for the whole association.

\paragraph{The original rating coefficient.} The source analysis reports that a one-unit increase in the rating is associated with 0.107 additional last-click-throughs in the HV subsample, about three times the coefficient of the HV seal, and interprets this as the effect of a better rating. Column (1) of \cref{tab:decomposition} reproduces the estimate. The rating variable averages school grades, where higher is worse, with zeros for weeks without any rating. Additionally, it is noteworthy that this rating convention changed over time and is inversely displayed as stars, where higher is better on the platform. A higher value can mean a longer record or a worse grade. Columns (3) and (4) separate the two. The record accounts for the entire coefficient (0.112), and the sign of grade goodness differs across outcomes. Rated retailers receive more demand; better-rated ones do not.

\begin{table}[htbp]
\centering
\begin{threeparttable}
\caption{Unpacking the rating coefficient in the HV subsample}
\label{tab:decomposition}
\footnotesize
\setlength{\tabcolsep}{4pt}
\begin{tabular}{lccccc}
\toprule
 & \multicolumn{4}{c}{Last-click-throughs} & Clicks \\
\cmidrule(lr){2-5}\cmidrule(lr){6-6}
 & (1) & (2) & (3) & (4) & (5) \\
 & Source & Source & Recoded & Recoded & Recoded \\
\midrule
52-week lagged rating (0 = unrated) & $0.1074^{***}$\,\upS & $0.1074^{***}$\,\upS &  &  &  \\
 & $(0.0302)$ & $(0.0246)$ &  &  &  \\
Rating missing (flag) & $-0.0329^{***}$\,\dnS & $-0.0329^{**}$\,\dnS &  &  &  \\
 & $(0.0116)$ & $(0.0141)$ &  &  &  \\
Rated (visible record) &  &  & $0.1121^{***}$\,\upS & $0.1121^{***}$\,\upS & $0.0758^{***}$\,\upS \\
 &  &  & $(0.0215)$ & $(0.0230)$ & $(0.0151)$ \\
Grade goodness $(5-\text{grade})$ &  &  & $-0.0219$\,\dnN & $-0.0219^{**}$\,\dnS & $-0.0038$\,\dnN \\
 &  &  & $(0.0156)$ & $(0.0110)$ & $(0.0071)$ \\
HV seal & $0.0328^{**}$\,\upS & $0.0328^{**}$\,\upS & $0.0103$\,\upN & $0.0103$\,\upN & $0.0166^{**}$\,\upS \\
 & $(0.0142)$ & $(0.0153)$ & $(0.0108)$ & $(0.0129)$ & $(0.0076)$ \\
Price rank$/100$ & $-0.1027^{*}$\,\dnN & $-0.1027^{***}$\,\dnS & $-0.1047^{**}$\,\dnS & $-0.1047^{***}$\,\dnS & $-0.0373^{**}$\,\dnS \\
 & $(0.0524)$ & $(0.0315)$ & $(0.0481)$ & $(0.0324)$ & $(0.0162)$ \\
\midrule
Product FE & Yes & Yes & Yes & Yes & Yes \\
Clustering & Product & Retailer & Product & Retailer & Retailer \\
Clusters & 159 & 943 & 159 & 943 & 943 \\
Observations & 129{,}449 & 129{,}449 & 129{,}449 & 129{,}449 & 129{,}449 \\
\bottomrule
\end{tabular}
\begin{tablenotes}[flushleft]\footnotesize
\item \textit{Notes:} OLS coefficients per product-week. \effkey Sample: product--retailer pairs observed in at least 16 weeks within the 16 HV award events. Column (1) reproduces the source specification exactly. Its rating variable averages school grades (1 = best, 5 = worst) together with zeros for weeks without a rating. Columns (3)--(5) replace it by the two components it mixes. All columns control for missing-data weeks and keep the price rank of the source. Standard errors in parentheses. $^{***}p<0.01$, $^{**}p<0.05$, $^{*}p<0.10$.
\end{tablenotes}
\end{threeparttable}
\end{table}

The recoding also changes the seal coefficient. For last-click-throughs, the HV coefficient falls from 0.033 to 0.010 and is no longer significant. For clicks it is 0.017 and significant. Neither regression contains e-tailer fixed effects, so both compare HV retailers with others.

\subsection{One out of three? Estimates within sealed retailers}
\label{sec:res-within}

\Cref{tab:seal-within} collects the estimates behind the ``one out of three'' pattern. Within sealed retailers, the HV seal is associated with 0.015 additional last-click-throughs and 0.028 additional clicks. Controls for price, availability and missing data change little. The eCom seal has a significantly negative coefficient for last-click-throughs, and the EHI seal a negative and imprecise one. The signs agree with the case of the model in which HV is the label that buyers read (P2 to P4).

\begin{table}[htbp]
\centering
\begin{threeparttable}
\caption{Seal coefficients within sealed retailers}
\label{tab:seal-within}
\footnotesize
\setlength{\tabcolsep}{4pt}
\begin{tabular}{lcccccc}
\toprule
 & \multicolumn{3}{c}{Last-click-throughs} & \multicolumn{3}{c}{Clicks} \\
\cmidrule(lr){2-4}\cmidrule(lr){5-7}
 & EHI & eCom & HV & EHI & eCom & HV \\
\midrule
\multicolumn{7}{l}{\textit{Panel A. Seal dummy only}} \\
Seal effect & $-0.421$\,\dnN & $-0.050^{***}$\,\dnS & $0.015^{**}$\,\upS & $-0.106$\,\dnN & $-0.044$\,\dnN & $0.028^{*}$\,\upN \\
 & $(0.423)$ & $(0.016)$ & $(0.007)$ & $(0.103)$ & $(0.036)$ & $(0.016)$ \\
$R^2$ & 0.41 & 0.38 & 0.38 & 0.61 & 0.60 & 0.60 \\
\addlinespace
\multicolumn{7}{l}{\textit{Panel B. With price, availability and data controls}} \\
Seal effect & $-0.297$\,\dnN &  & $0.014^{**}$\,\upS & $-0.031$\,\dnN &  & $0.027^{**}$\,\upS \\
 & $(0.262)$ & & $(0.006)$ & $(0.029)$ & & $(0.013)$ \\
$R^2$ & 0.457 & & 0.446 & 0.679 & & 0.679 \\
\midrule
Permutation $p$-value (Panel A) & 0.07 & 0.43 & 0.71 & 0.14 & 0.51 & 0.66 \\
Sealed retailers & 15 & 13 & 5 & 15 & 13 & 5 \\
Product and retailer FE & Yes & Yes & Yes & Yes & Yes & Yes \\
Observations & 1{,}333 & 1{,}333 & 1{,}333 & 1{,}333 & 1{,}333 & 1{,}333 \\
\bottomrule
\end{tabular}
\begin{tablenotes}[flushleft]\footnotesize
\item \textit{Notes:} OLS coefficients per product-week. \effkey Sample means: 0.181 and 0.156. Panels A and B collect the within-treated estimates of the source analysis, each from a separate regression; Panel B was not estimated for the eCom seal. The sample contains product-weeks in which only sealed retailers list the product. Standard errors, two-way clustered by product and retailer, in parentheses. The permutation $p$-values are new: they reassign the seal labels at random across the 35 award events in the sample (5{,}000 draws) and re-estimate the Panel A regression. $^{***}p<0.01$, $^{**}p<0.05$, $^{*}p<0.10$.
\end{tablenotes}
\end{threeparttable}
\end{table}

The significance of the pattern does not survive permutation inference. The sample contains 1{,}333 observations, and five retailers identify the HV coefficient. When we reassign the seal labels across award events, an HV coefficient at least as large in absolute value arises in 71 percent of the draws for last-click-throughs and in 66 percent for clicks. The clustered standard errors overstate the precision. We interpret the signs and not the asterisks.

\subsection{Differences between seals in event time}
\label{sec:res-joint}

\begin{figure}[htbp]
\centering
\caption{Sum of award and certifier coefficients by event-time bin}
\label{fig:joint}
\includegraphics[width=\textwidth]{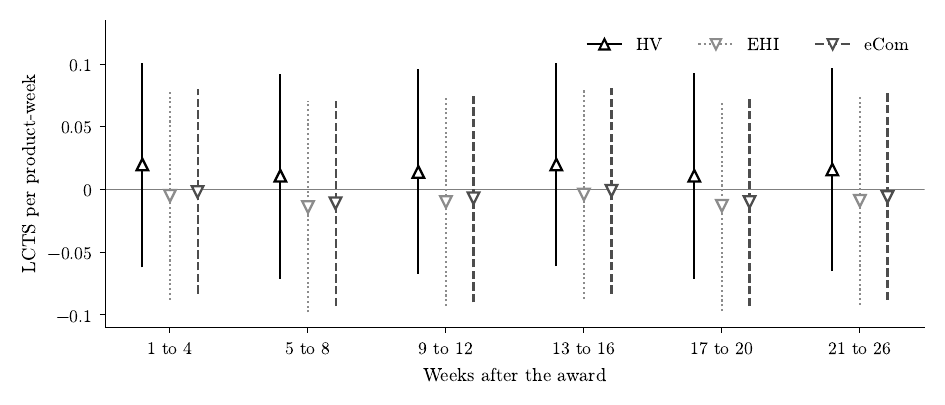}
\fignote{ Each marker is the sum of two OLS coefficients from \cref{eq:eventstudy}, a post-award bin and a seal, for \texttt{lcts\_ijt} and sealed retailers (36{,}257 observations). Directions: HV \upN{} in all six bins ($+0.011$ to $+0.020$), EHI \dnN{} ($-0.004$ to $-0.014$), eCom \dnN{} ($-0.001$ to $-0.011$). Bars are 95 percent intervals that ignore the covariance of the two coefficients and are therefore too wide. The unit is last-click-throughs per product-week.}
\end{figure}

\Cref{fig:joint} uses all sealed retailers and shows the sum of the event-time coefficient and the certifier coefficient, which is identified. HV lies above the other two in every bin. By construction the distances between the seals are the same in all bins, so this is one comparison and not six. The difference between HV and EHI is 0.023 (standard error 0.018, $p=0.19$), and the difference between HV and eCom is 0.019 (standard error 0.014, $p=0.18$). The ranking agrees with \cref{tab:seal-within}, but the differences are not distinguishable from zero.

The label with a significantly positive coefficient also varies over time. When the source analysis splits the sample by calendar period, at most one seal has a significantly positive coefficient for a given outcome and period. It is EHI in some periods and HV in others (\cref{tab:periods}). This agrees with a model that has several possible equilibria. It does not agree with a fixed quality advantage of one seal.

The separate coefficients behind \cref{fig:joint} have no interpretation. In several specifications the source finds a jump of about $+0.36$ in all post-award bins together with seal coefficients of about $-0.36$ (\cref{tab:binned,fig:binned}). The two are collinear (\cref{sec:strategy}). Only their sum is identified, and it is close to zero.

\subsection{Stacked difference-in-differences}
\label{sec:res-stacked}

\Cref{tab:stacked,fig:stacked} report the comparison with competitors for four windows. For last-click-throughs, no coefficient is significant. At 26 weeks the point estimates have the same order as before, with HV first (0.007, or 11 percent of the mean), EHI second and eCom third. At 8 and 16 weeks the order changes. For clicks, HV has the largest coefficient in three of four windows. The only significant coefficient in the table is negative and belongs to the eCom seal in the shortest window. The differences between HV and the other seals are not significant at the five percent level in any window.

\begin{figure}[htbp]
\centering
\caption{Stacked difference-in-differences: estimates for each seal by window}
\label{fig:stacked}
\includegraphics[width=\textwidth]{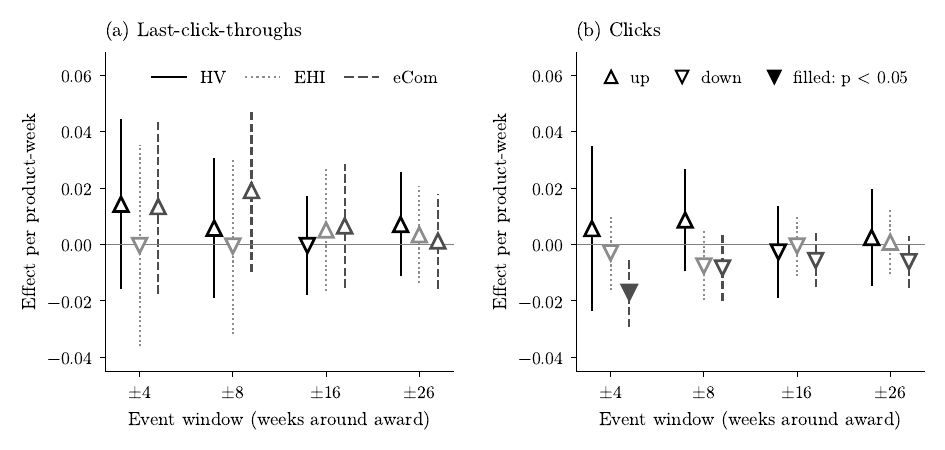}
\fignote{OLS coefficients $\tau_k$ from \cref{eq:stacked} with 95 percent confidence intervals. Triangles point up or down according to the sign; filled triangles have $p<0.05$. Line styles identify the certifier. \src{\cref{tab:stacked}}}
\end{figure}

\begin{table}[htbp]
\centering
\begin{threeparttable}
\caption{Stacked difference-in-differences by certifier}
\label{tab:stacked}
\footnotesize
\setlength{\tabcolsep}{7pt}
\begin{tabular}{lcccc}
\toprule
Window (weeks) & $\pm4$ & $\pm8$ & $\pm16$ & $\pm26$ \\
\midrule
\multicolumn{5}{l}{\textit{Panel A. Last-click-throughs}} \\
HV seal $\times$ post & $0.0143$\,\upN & $0.0058$\,\upN & $-0.0004$\,\dnN & $0.0072$\,\upN \\
 & $(0.0154)$ & $(0.0126)$ & $(0.0089)$ & $(0.0094)$ \\
EHI seal $\times$ post & $-0.0003$\,\dnN & $-0.0006$\,\dnN & $0.0051$\,\upN & $0.0035$\,\upN \\
 & $(0.0183)$ & $(0.0160)$ & $(0.0110)$ & $(0.0088)$ \\
eCom seal $\times$ post & $0.0135$\,\upN & $0.0192$\,\upN & $0.0066$\,\upN & $0.0013$\,\upN \\
 & $(0.0158)$ & $(0.0147)$ & $(0.0112)$ & $(0.0086)$ \\
\addlinespace
HV $-$ EHI & $0.0147$\,\upN & $0.0064$\,\upN & $-0.0055$\,\dnN & $0.0037$\,\upN \\
 & $(0.0240)$ & $(0.0204)$ & $(0.0140)$ & $(0.0127)$ \\
HV $-$ eCom & $0.0009$\,\upN & $-0.0133$\,\dnN & $-0.0070$\,\dnN & $0.0059$\,\upN \\
 & $(0.0226)$ & $(0.0198)$ & $(0.0140)$ & $(0.0122)$ \\
\addlinespace
\multicolumn{5}{l}{\textit{Panel B. Clicks}} \\
HV seal $\times$ post & $0.0057$\,\upN & $0.0087$\,\upN & $-0.0027$\,\dnN & $0.0025$\,\upN \\
 & $(0.0150)$ & $(0.0093)$ & $(0.0083)$ & $(0.0088)$ \\
EHI seal $\times$ post & $-0.0029$\,\dnN & $-0.0076$\,\dnN & $-0.0005$\,\dnN & $0.0009$\,\upN \\
 & $(0.0068)$ & $(0.0062)$ & $(0.0055)$ & $(0.0058)$ \\
eCom seal $\times$ post & $-0.0169^{***}$\,\dnS & $-0.0083$\,\dnN & $-0.0056$\,\dnN & $-0.0061$\,\dnN \\
 & $(0.0063)$ & $(0.0059)$ & $(0.0049)$ & $(0.0047)$ \\
\addlinespace
HV $-$ EHI & $0.0086$\,\upN & $0.0163$\,\upN & $-0.0022$\,\dnN & $0.0016$\,\upN \\
 & $(0.0165)$ & $(0.0113)$ & $(0.0100)$ & $(0.0105)$ \\
HV $-$ eCom & $0.0226$\,\upN & $0.0170^{*}$\,\upN & $0.0030$\,\upN & $0.0086$\,\upN \\
 & $(0.0159)$ & $(0.0100)$ & $(0.0093)$ & $(0.0090)$ \\
\midrule
Observations & 194{,}667 & 371{,}448 & 691{,}725 & 1{,}034{,}763 \\
\bottomrule
\end{tabular}
\begin{tablenotes}[flushleft]\footnotesize
\item \textit{Notes:} Coefficients $\tau_k$ of \cref{eq:stacked} per product-week. \effkey Each of the 94 award events forms a stack of the sealed retailer and all sampled competitors listing the same products. All columns include event $\times$ product $\times$ retailer and event $\times$ product $\times$ week fixed effects; the award week is omitted. Standard errors clustered by retailer (3{,}513--3{,}514 clusters) in parentheses. $^{***}p<0.01$, $^{**}p<0.05$, $^{*}p<0.10$.
\end{tablenotes}
\end{threeparttable}
\end{table}

Estimates at the level of the award lead to the same conclusion. We compute one difference-in-differences estimate per award and compare the 16 HV awards with the 76 others that have observations before and after the award. The mean for HV is 0.004 for last-click-throughs and 0.011 for clicks. The estimate is positive for 50 percent of the HV awards in the first case and for 63 percent in the second. Permuting the labels gives $p$-values of 0.75 and 0.26 for the difference to the other seals. \Cref{fig:eventarrows} draws one arrow per award. Upward and downward arrows are about equally frequent for every certifier, and a few large ones dominate the means.

\begin{figure}[htbp]
\centering
\caption{One arrow per award: direction and size}
\label{fig:eventarrows}
\includegraphics[width=\textwidth]{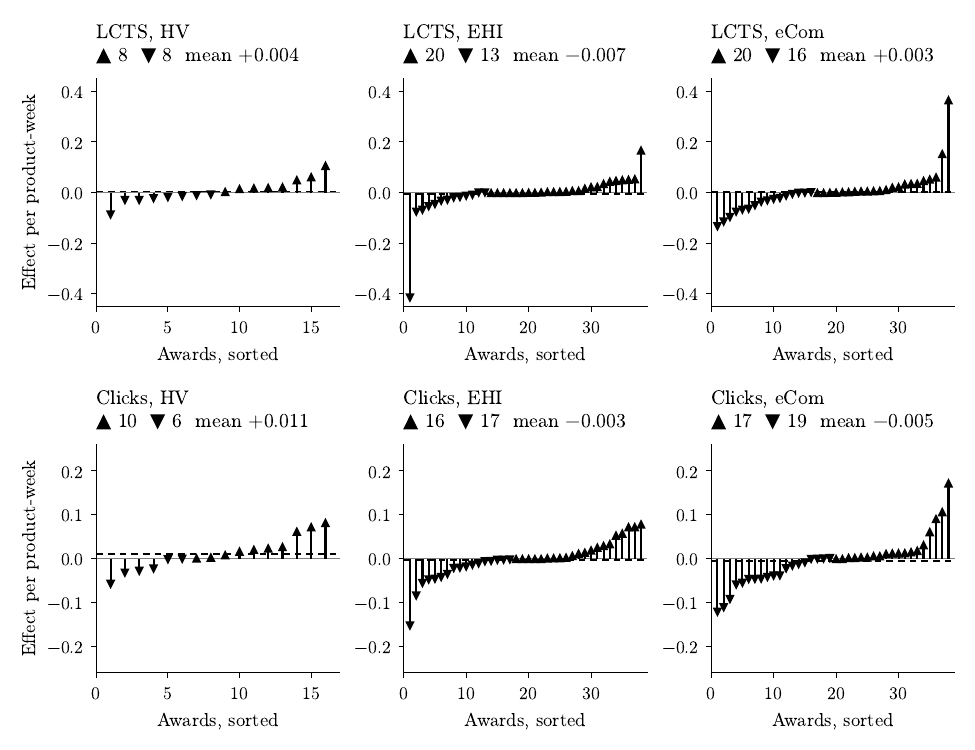}
\fignote{Each arrow is the difference-in-differences of one award: the change in mean demand of the sealed e-tailer after the award minus the change of its competitors for the same products, averaged over products. The arrows do not indicate significance. The dashed line is the mean. Awards with an estimate of exactly zero have no arrow and are not counted in the panel titles. 92 of 94 awards have observations before and after.}
\end{figure}

The absence of significance is not evidence of a zero effect. With a standard error of 0.009, the design detects an effect with 80 percent power only if it exceeds about 0.026, or 42 percent of mean demand. It would not detect a seal that raises demand by ten percent. The event-time version in \cref{tab:eventtime-seal} also shows a significant pre-award coefficient for HV in the clicks regression, which speaks against parallel trends for this seal.

\subsection{Former certifications}
\label{sec:res-former}

\Cref{tab:former} separates first awards from awards to retailers that already hold another seal. For last-click-throughs, first awards have positive and additional awards negative coefficients in every window. None is significant. The difference is significant at the five percent level only for the window of 16 weeks (0.028, $p=0.04$), one of eight comparisons. For clicks, both groups have negative coefficients, and no difference is significant. The point estimates agree with prediction P5, that a further seal adds less than a first one. Six awards are too few to test it, and the data do not show whether the tests of the certifiers overlap.

\begin{table}[htbp]
\centering
\begin{threeparttable}
\caption{First awards and awards on top of a former certification}
\label{tab:former}
\footnotesize
\setlength{\tabcolsep}{7pt}
\begin{tabular}{lcccc}
\toprule
Window (weeks) & $\pm4$ & $\pm8$ & $\pm16$ & $\pm26$ \\
\midrule
\multicolumn{5}{l}{\textit{Panel A. Last-click-throughs}} \\
First award $\times$ post & $0.0114$\,\upN & $0.0116$\,\upN & $0.0071$\,\upN & $0.0043$\,\upN \\
 & $(0.0108)$ & $(0.0098)$ & $(0.0072)$ & $(0.0058)$ \\
Additional award $\times$ post & $-0.0354$\,\dnN & $-0.0270$\,\dnN & $-0.0209$\,\dnN & $-0.0086$\,\dnN \\
 & $(0.0321)$ & $(0.0186)$ & $(0.0133)$ & $(0.0098)$ \\
First $-$ additional & $0.0469$\,\upN & $0.0386^{*}$\,\upN & $0.0279^{**}$\,\upS & $0.0129$\,\upN \\
 & $(0.0380)$ & $(0.0224)$ & $(0.0135)$ & $(0.0104)$ \\
\addlinespace
\multicolumn{5}{l}{\textit{Panel B. Clicks}} \\
First award $\times$ post & $-0.0074$\,\dnN & $-0.0047$\,\dnN & $-0.0021$\,\dnN & $-0.0007$\,\dnN \\
 & $(0.0050)$ & $(0.0040)$ & $(0.0035)$ & $(0.0036)$ \\
Additional award $\times$ post & $-0.0062$\,\dnN & $-0.0109$\,\dnN & $-0.0134$\,\dnN & $-0.0128$\,\dnN \\
 & $(0.0112)$ & $(0.0191)$ & $(0.0112)$ & $(0.0104)$ \\
First $-$ additional & $-0.0012$\,\dnN & $0.0062$\,\upN & $0.0113$\,\upN & $0.0122$\,\upN \\
 & $(0.0123)$ & $(0.0190)$ & $(0.0117)$ & $(0.0105)$ \\
\midrule
Observations & 194{,}667 & 371{,}448 & 691{,}725 & 1{,}034{,}763 \\
\bottomrule
\end{tabular}
\begin{tablenotes}[flushleft]\footnotesize
\item \textit{Notes:} OLS coefficients of \cref{eq:former} per product-week. \effkey There are 88 first and 6 additional awards. An additional award is one to a retailer that received a seal from another certifier earlier in the data. Fixed effects and sample as in \cref{tab:stacked}. Standard errors clustered by retailer in parentheses; with six additional awards they are likely to be too small. $^{***}p<0.01$, $^{**}p<0.05$, $^{*}p<0.10$.
\end{tablenotes}
\end{threeparttable}
\end{table}

The correction of the seal dummies does not change the main results. When every known seal counts from the week after its award, the coefficients on a visible record remain 0.083 and 0.010 for last-click-throughs, and the stacked coefficients at 26 weeks are 0.003 (HV), 0.003 (EHI) and $-0.001$ (eCom), none of them significant. Without the six additional awards they are 0.006, 0.005 and 0.003. The matched sample of \cref{tab:seal-within} contains first awards only.

Former certifications offer a second reading of the small estimates in \cref{tab:stacked}. The seals may be uninformative, or they may repeat what an earlier certification has already told buyers. The awards in our data start in 2006, and the matched lists contain 23 awards from earlier years (\cref{tab:matching}), so unobserved former certifications are likely. The design does not separate the two readings.

\subsection{E-tailer-level clicks}
\label{sec:res-e-tailer}

\Cref{tab:retailer} reports estimates for total weekly clicks per sealed e-tailer across all products. In narrow windows, clicks are higher after the award: by 666 per week in a one-week window and by 230 in a five-week window. The difference shrinks as the window grows; in a window of 16 weeks it is 59 and not significant. With calendar-week fixed effects it varies between $-116$ and $+3{,}219$, depending on the window.

\begin{table}[htbp]
\centering
\begin{threeparttable}
\caption{Retailer-level clicks after a seal award by window}
\label{tab:retailer}
\footnotesize
\begin{tabular}{llcccc}
\toprule
Window & $N$ & Linear trend & Gaussian weights & Trend + week FE & Week FE \\
 & & (1) & (2) & (3) & (4) \\
\midrule
$\pm1$ & 230 & $665.544^{**}$\,\upS & $667.879^{**}$\,\upS & -- & $3218.543^{****}$\,\upS \\
 & & $(298.819)$ & $(301.493)$ &  & $(849.898)$ \\
$\pm2$ & 376 & $437.484^{**}$\,\upS & $445.021^{**}$\,\upS & -- & $796.597^{***}$\,\upS \\
 & & $(217.429)$ & $(219.238)$ &  & $(293.617)$ \\
$\pm3$ & 525 & $277.633^{**}$\,\upS & $289.406^{**}$\,\upS & -- & $162.076$\,\upN \\
 & & $(134.939)$ & $(136.178)$ &  & $(242.103)$ \\
$\pm4$ & 679 & $251.602^{**}$\,\upS & $259.343^{**}$\,\upS & $-83.623$\,\dnN & $-116.479^{**}$\,\dnS \\
 & & $(109.945)$ & $(107.796)$ & $(101.408)$ & $(57.817)$ \\
$\pm5$ & 830 & $230.490^{****}$\,\upS & $237.163^{****}$\,\upS & $109.709$\,\upN & $41.417$\,\upN \\
 & & $(60.542)$ & $(63.173)$ & $(86.357)$ & $(49.218)$ \\
$\pm8$ & 1{,}284 & $117.804^{****}$\,\upS & $165.833^{***}$\,\upS & $88.933^{***}$\,\upS & $-4.075$\,\dnN \\
 & & $(33.672)$ & $(49.521)$ & $(27.452)$ & $(28.915)$ \\
$\pm10$ & 1{,}586 & $135.043^{*}$\,\upN & $159.436^{**}$\,\upS & $155.531^{***}$\,\upS & -- \\
 & & $(79.564)$ & $(70.802)$ & $(53.117)$ &  \\
$\pm12$ & 1{,}882 & $116.255$\,\upN & $153.646^{*}$\,\upN & $135.930^{**}$\,\upS & $39.291$\,\upN \\
 & & $(79.942)$ & $(86.621)$ & $(63.699)$ & $(72.160)$ \\
$\pm16$ & 2{,}484 & $59.014$\,\upN & -- & $63.759$\,\upN & $10.409$\,\upN \\
 & & $(134.934)$ &  & $(49.788)$ & $(57.771)$ \\
\bottomrule
\end{tabular}
\begin{tablenotes}[flushleft]\footnotesize
\item \textit{Notes:} OLS coefficients in clicks per retailer and week. \effkeyplain Full sample of sealed retailers. The outcome is a retailer's total weekly clicks. Each cell is the coefficient on a post-award dummy from a separate regression with retailer fixed effects. Column (1) adds a linear trend in event time, column (2) weights weeks by a Gaussian kernel ($\sigma=5$), column (3) adds calendar-week fixed effects to the trend, column (4) replaces the trend by calendar-week fixed effects. Rows are identified by $N$: the source labels the $N=830$ rows in columns (2)--(4) ``6 weeks'', but the same observations are the $\pm5$-week sample in its Table 2. Stars follow the source: $^{****}p<0.001$, $^{***}p<0.01$, $^{**}p<0.05$, $^{*}p<0.10$.
\end{tablenotes}
\end{threeparttable}
\end{table}

A temporary increase that fades is more consistent with a relaunch or a campaign that coincides with the award than with a lasting gain in trust. It also arises if an e-tailer's activity on the platform peaks around the award. Structural break tests on cumulative demand per product point in the same direction. They detect a break at the award over the full window of 26 weeks. The slope after the award, however, is \emph{lower} than before, and the break in last-click-throughs disappears in windows of 12 and 5 weeks (\cref{tab:breaks}).

\subsection{Predictions and evidence}

\Cref{tab:predictions} compares the predictions with the estimates. The association between a visible record and demand holds in every specification. The evidence on seals is consistent with the upper bound of \cref{thm:one}: no specification with e-tailer fixed effects, in the source or in our own analysis, assigns a significantly positive coefficient to two seals at once. The evidence does not establish the lower bound that one seal works.

\begin{table}[htbp]
\centering
\begin{threeparttable}
\caption{Predictions and evidence}
\label{tab:predictions}
\footnotesize
\begin{tabular}{L{4.3cm}L{7.6cm}L{2.6cm}}
\toprule
Prediction & Evidence & Assessment \\
\midrule
\textbf{P1.} A visible record raises demand with or without seals & \upS{} Positive and significant in all specifications, with e-tailer and e-tailer--product effects, a binary outcome and a lagged record (\cref{tab:reputation,tab:reputation-robust}) & Supported \\
\addlinespace
\textbf{P2.} At most one new seal has a positive effect & Within sealed retailers: HV \upS, eCom \dnS, EHI \dnN{} (\cref{tab:seal-within}). Stacked design at 26 weeks, LCTS: \upN{} for all three (\cref{tab:stacked}) & Consistent \\
\addlinespace
\textbf{P3.} If one seal is effective, it is the most widely read & HV has the highest consumer awareness and the highest combined coefficient (\cref{tab:seals,fig:joint}); differences not significant & Suggestive \\
\addlinespace
\textbf{P4.} Other seals: zero or negative & eCom \dnS{} and EHI \dnN{} within sealed retailers; both \upN{} and near zero in the stacked design at 26 weeks, LCTS & Consistent \\
\addlinespace
\textbf{P5.} A seal adds less on top of a former certification & Additional awards \dnN, first awards \upN{} for LCTS (\cref{tab:former}); six additional awards & Suggestive \\
\bottomrule
\end{tabular}
\begin{tablenotes}[flushleft]\footnotesize
\item \textit{Notes:} Own assessment based on the estimates cited. ``Consistent'' means that the evidence does not contradict the prediction. It is also compatible with no effect of any seal.
\end{tablenotes}
\end{threeparttable}
\end{table}

\section{Why Would Only One Certifier Work Here?}
\label{sec:discussion}

The estimates are compatible with one effective seal and with none. This section relates the case of one effective seal to the model and to the setting.

\paragraph{Display.} On a price comparison platform the first selection takes place in the list \citep{Dulleck2011}. The record is part of the list. A seal has to be noticed, opened and understood. In the model this difference is the readership $\rho_k$: the record moves demand without any coordination, and a seal does not (\cref{prop:reputation}). Usability studies agree. Many users overlook seals or cannot say what they certify \citep{Kirlappos2012}. The channel is also consistent with the positive result of a field experiment on an e-tailer's own website \citep{Ozpolat2013}, where the seal appears at the point of decision.

\paragraph{Familiarity.} Buyers can use a label only after learning what it stands for. They pay this cost once per label and not once per purchase. A buyer who knows one label gains little from a second one that certifies similar criteria, and nothing if few of the listed shops carry it. The 2023 survey ranks the HV label before the eCom label and does not mention EHI \citep{Handelsverband2023}. The point estimates in \cref{fig:joint} also place HV first. Large German shops carry the EHI seal \citep{StiWa2019}, but its readers are not the typical visitors of an Austrian platform. The evidence is indirect: an interested party measured awareness after our sample period.

\paragraph{Selection into labels.} Buyers judge labels by the shops that carry them. By the e-tailer names in our sample, the HV label went mostly to established chains and manufacturers' shops, while many eCom awards went to small specialised web shops. In the model, a label held by reliable retailers is good news, and a label held by those who lack the other one is bad news (\cref{prop:badnews}). \citet{Edelman2011} documents adverse selection into one American web seal, and the Groucho effect of \citet{Harbaugh2011} strengthens the mechanism when standards are uncertain. The negative coefficient of the eCom seal within sealed retailers is consistent with this reading. It is equally consistent with weaker retailers applying for this seal when demand falls. We cannot separate the two. The data do not show that the criteria of the eCom or EHI seal are laxer, and the theorem does not require it: it holds when all certifiers are equally strict, as in \cref{fig:one,fig:viability}.

\paragraph{Former certification.} An e-tailer that applies for a seal may have one already. The criteria of certifiers can overlap, and a shop that passed one test is then more likely to pass the next. In the limit the two are collinear, and the new seal repeats the former one (\cref{prop:former}). It then pays only through buyers who read the new label and do not know the old one. This is a reason why an e-tailer may hold both an HV and an eCom seal, as five retailers in our data do, even if only one of them carries information. It is also a reason why the estimated increment of an award can be close to zero even if certification as such matters to buyers.

\paragraph{Price competition.} Price competition has two opposing implications. The response of demand to perceived quality, $\Phi$, increases in $\gamma$ (\cref{lem:price}), but margins are thin and a seal costs money. For the eCom seal, the one-off test fee and the annual fee range from 550 to 1{,}900 euros depending on the number of employees \citet{WKO2025}. Shops with little demand on the platform do not recover the fee there. They may hold the seal for other reasons, such as legal advice, dispute resolution or their own website, which explains why inactive labels remain visible in the data (\cref{rem:breaks}).

\paragraph{History.} Readership and adoption reinforce each other, so several labels can be viable while only one is effective. Which one it is can change. In an earlier period, the Euro Label had a positive coefficient on the same platform, and the seal of the Economic Chamber had none once e-tailer effects were included \citep{Kuegler2010}. The identity of the label differs between the two periods, and the number of labels does not. A model with differences in certifier quality alone does not predict such a change; a model with coordination permits it.

\paragraph{Alternative explanations.} First, no seal may work, and the HV coefficient may be noise. The permutation test does not reject this, and \cref{prop:viability} includes it as the case $f\ge\Psi_1$. Second, HV retailers may differ from others: large chains whose online demand grew for reasons unrelated to the seal. E-tailer fixed effects remove level differences but not different trends, and the pre-award coefficient in \cref{tab:eventtime-seal} points to such trends. Third, seals may work outside the platform. A buyer who sees the seal on the shop's own site may be more likely to complete the purchase, and clicks do not record this.

\subsection{Implications}

If the model is the right explanation, four implications follow. An e-tailer on a price comparison platform gains from a rating record first and from a seal only if local buyers can read it. A second seal is worth its fee only if it covers criteria that the first one does not, or if it reaches other buyers. For certifiers, familiarity matters as much as strictness, and mutual recognition or a common label avoids the coordination problem that makes a second label ineffective. For platforms, showing a verified seal in the list turns an attribute that buyers have to look up into one that all buyers see; in the model this raises $\rho_k$ towards one. For policy, promoting several trust marks side by side does not raise the number of effective ones, because attention concentrates on one of them. Marks that differ in what they test add more than marks that repeat each other.

\endgroup

\begingroup\let\newpage\relax
\section{Conclusion}
\label{sec:conclusion}

Reputation still matters on a platform where prices are easy to compare. Retailers with a visible rating record receive more demand than unrated retailers that offer the same product in the same week, and more than they do themselves in unrated weeks. The existence of the record carries this association; the grade in it adds nothing we can measure.

Of three quality seals, at most one raises demand. The seal of the Austrian retail association is the only one with a positive coefficient within sealed retailers. The evidence for it rests on five retailers and is not significant in the stacked design. The model explains why the number of effective new seals does not exceed one. Reliable retailers with the same record and the same former certification converge on a single label, buyers learn only the label that reliable retailers carry, and any other label is silent or unfavourable to its holder. The record escapes this logic because every buyer sees it.

Certifications accumulate. A new seal that is collinear with a former one adds no information for buyers who know the former one, so the number of independent signals matters and not the number of seals. Estimates of award effects measure this increment and not the value of certification as such.

Four extensions would sharpen these conclusions. The full certification history of each e-tailer would separate first from repeated certification. The dates on which seals became visible on the platform would remove the main source of measurement error. Purchases on the retailers' own sites would show whether seals convert visits into sales. A randomised display of seals in the offer list would test the mechanism directly: the model predicts that a seal shown to every buyer moves demand as a record does.

\newpage
\endgroup
\section*{Acknowledgements}
This paper builds on the author's preliminary master's project (2025) under the initial supervision of Dr.\ Franz Hackl (ORCID: 0000-0003-0131-3765), to whom the author is indebted for the research idea, for supplying the three sampling strategies and for data access at Johannes Kepler University Linz. All remaining errors are the author's.

This research received no external funding.

\section*{Conflict of Interest}
No conflict of interest.

\section*{Declaration on the Use of Generative AI}
\label{sec:ai}
This manuscript was prepared with substantial assistance from Claude, a generative AI model developed by Anthropic (model version Claude Opus 5.6, used through the Claude application on 28 and 29 December 2026). The author supplied a literature chapter, two result documents, a thesis template, the full documentation of four data projects, figures, R scripts and the micro data. He asked the model to develop a common thread and a theoretical model around it, to describe the production of the data, to label all estimates, to redesign the layout and the figures, to revise the language according to a list of style rules, and to extend the model to former certifications that are collinear with new ones. In a further step, the model checked all references against Crossref, DataCite, library and publisher records, corrected bibliographic entries and rewrote those sentences on the literature that did not match the source, and set the manuscript in the journal's template.

Generative AI can produce errors that look plausible, including in proofs, code and citations. Claude is not an author and cannot take responsibility for the content. The author is responsible for the manuscript and for verifying proofs, estimates and references before submission.

\section*{Data Availability}
The micro data are confidential platform data and are subject to a third-party licensing agreement. They are not part of the submission. The names of the platform, the certifiers and their seals are used for identification only.

\bibliography{references}

\clearpage
\appendix
\numberwithin{table}{section}
\numberwithin{figure}{section}
\numberwithin{equation}{section}
\begin{center}
{\Large\bfseries Appendix}
\end{center}
\noindent \Cref{app:proofs} contains the proofs. \Cref{app:data} documents the data. \Cref{app:tables,app:figures} report additional tables and figures. 
\Cref{app:windows} contains the full set of e-tailer-level distributional estimates.
\vspace{1em}

\section{Computer Algebra-Assisted Omitted Main Proofs}
\label{app:proofs}

\subsection*{Proof of \cref{lem:price}}
E-tailer $j$ maximises $(p_j-w_j)q_j$ with $q_j$ from \cref{eq:demand}. Since $\partial q_j/\partial p_j=-\frac1N\bigl(1+\gamma-\frac{\gamma}{N}\bigr)=-\frac bN$, the objective is strictly concave in $p_j$ and the first-order condition is $q_j=\frac bN m_j$ with $m_j=p_j-w_j$. Using $z_j=e_j-m_j$, it reads
\begin{equation}
b\,m_j=(1+\gamma)(e_j-m_j)-\gamma(\bar e-\bar m).
\label{eq:foc}
\end{equation}
Averaging over $j$ gives $b\bar m=\bar e-\bar m$, hence $\bar m=\bar e/(1+b)$ and $\bar e-\bar m=\frac{b}{1+b}\bar e$. Substituting into \cref{eq:foc} and solving for $m_j$ yields the stated margin, which is therefore the unique solution. Profit is $m_jq_j=\frac bN m_j^2$.

Differentiating, $\partial m_j/\partial A_j=\lambda$ as defined in \cref{eq:lambda}, so $\partial q_j/\partial A_j=\frac bN\lambda=\Phi$. Because $b/(1+b)<1$ and $N\ge2$, the numerator of $\lambda$ is positive and at most $1+\gamma<1+b+\gamma$, so $\lambda\in(0,1)$. For $i\ne j$, $\partial q_i/\partial A_j=-\frac bN\cdot\frac{\gamma b}{(1+b)N(1+b+\gamma)}\le0$, with strict inequality for $\gamma>0$.

For the last claim, write $\Phi$ as a rational function of $\gamma$ and $N=M+2$ with $M\ge0$. The numerator of $\partial\Phi/\partial\gamma$ is a polynomial in $(\gamma,M)$ with only non-negative coefficients and a positive constant term, and the denominator $N^2(\gamma N-\gamma+2N)^2(2\gamma N-\gamma+2N)^2$ is positive. (The expansion was carried out with a computer algebra system; the code can be supplied by the author.) \qed

\subsection*{Proof of \cref{lem:belief}}
Direct computation gives
\[
\mu^k-\mu^{\none}_k=\mu\,\frac{(1-\eta P_k)-(1-\eta)P_k}{P_k(1-\eta P_k)}=\frac{\mu(1-P_k)}{P_k(1-\eta P_k)},
\]
and $1-P_k=(1-\mu)(1-\beta_k)$ yields \cref{eq:D}. The denominator is positive, so $D_k=0$ if and only if $\beta_k=1$. As a function of $P\in(0,1)$, the logarithmic derivative of $\frac{1-P}{P(1-\eta P)}$ is $-\frac1{1-P}-\frac1P+\frac{\eta}{1-\eta P}$. Since $\frac{\eta}{1-\eta P}<\frac1{1-P}$ is equivalent to $\eta<1$, the derivative is negative. The pass rate $P_k$ increases in $\beta_k$, so $D_k$ decreases in $\beta_k$. As $\mu\to0$, the numerator of \cref{eq:D} tends to zero and the denominator to $\beta_k(1-\eta\beta_k)>0$. As $\mu\to1$, the numerator tends to zero and the denominator to $1-\eta>0$.

For $\eta\to0$, $D_k\to\frac{\mu(1-\mu)(1-\beta)}{\beta+\mu(1-\beta)}$. Setting its derivative to zero gives $\beta-2\mu\beta-\mu^2(1-\beta)=0$. The left-hand side is strictly decreasing in $\mu$, equals $\beta>0$ at $\mu=0$ and $-1$ at $\mu=1$, so there is a unique interior root, which is $\mu^*=\frac{\sqrt\beta-\beta}{1-\beta}=\frac{\sqrt\beta}{1+\sqrt\beta}$, and it is a maximum. \qed

\subsection*{Proof of \cref{lem:value}}
The demand system \cref{eq:demand} is the gradient of the consumer surplus function $CS(z)=\frac1{2N}\bigl[(1+\gamma)\sum_jz_j^2-\gamma N\bar z^2\bigr]$, which is convex with Hessian $\mathcal H=\frac1N\bigl[(1+\gamma)I-\frac\gamma N\mathbf 1\mathbf 1'\bigr]$, where $I$ is the identity matrix and $\mathbf 1$ a vector of ones. Fix a realisation of seal statuses and prices. Let $z^R$ be the net qualities based on a reader's posteriors and $z^0$ those of a buyer who cannot read the label. The latter buys the bundle $\nabla CS(z^0)$. Evaluated at the correct posteriors, the utility difference is
\[
CS(z^R)-CS(z^0)-\nabla CS(z^0)'(z^R-z^0)=\tfrac12(z^R-z^0)'\mathcal H(z^R-z^0),
\]
because $CS$ is quadratic. Prices cancel in $z^R-z^0=\ell d$, where the vector $d$ collects the deviations $d_j$ of the reader's posterior for e-tailer $j$ from $\mu$. These deviations are independent across retailers with mean zero (posteriors are a martingale), so
\[
W_k=\frac{\ell^2}{2}\,\E[d'\mathcal Hd]=\frac{\ell^2}{2N}\Bigl(1+\gamma-\frac\gamma N\Bigr)\sum_j\Var(d_j)=\frac{b\,\ell^2}{2N}\sum_j\Var(d_j).
\]
An e-tailer displays the seal with probability $\eta P_k$. The posterior thus takes two values that differ by $D_k$, and its variance is $\eta P_k(1-\eta P_k)D_k^2$. Summing over $N$ retailers gives \cref{eq:W}. Without any displaying e-tailer, $d\equiv0$. For $\beta_k=1$, $D_k=0$ by \cref{lem:belief}. \qed

\subsection*{Proof of \cref{prop:reputation}}
(i) Average perceived reliability of an unsealed e-tailer is $\rho_k\mu^{\none}_k+(1-\rho_k)\mu$ and that of a sealed one is $\rho_k\mu^k+(1-\rho_k)\mu$, where $k$ is the label active in the e-tailer's class (set $\rho_k=0$ if there is none). We have
\[
\frac{\partial\mu^k}{\partial\mu}=\frac{\beta_k}{P_k^2}>0,\qquad \frac{\partial\mu^{\none}_k}{\partial\mu}=\frac{(1-\eta)(1-\eta\beta_k)}{(1-\eta P_k)^2}>0,
\]
so $A_j$ is strictly increasing in $\mu_j$. \Cref{lem:price} gives the signs for own and competitors' demand.

(ii) Displaying the seal changes $\bar\mu_j$ by $\rho_k(\mu^k-\mu^{\none}_k)=\rho_kD_k$, and demand is linear in $A_j$ with slope $\Phi$. For an unsealed e-tailer, raising $\mu$ to $\mu'$ changes $\bar\mu_j$ by $\rho_k\bigl(\mu^{\none}_k(\mu')-\mu^{\none}_k(\mu)\bigr)+(1-\rho_k)(\mu'-\mu)\ge(1-\rho_k)(\mu'-\mu)$. The remaining claims follow. \qed

\subsection*{Proof of \cref{thm:one}}
Fix a class $x=(\mu,w,s^{\circ})$ and a strict equilibrium. All buyers observe $x$, and the laxity of test $k$ for the class is $\beta_k=\beta_k(s^{\circ})$.

\emph{Step 1: all reliable retailers of class $x$ make the same choice.} The type does not enter costs or fees, and it affects demand only through observable seal status. Reliable retailers pass every test, so their choice set is $\{\none,1,\dots,K\}$. The distribution of competitors' seals is the same for all of them because types and opportunities are independent. Their expected profits from each option therefore coincide, and strictness selects the same unique option $a^*$.

\emph{Step 2: a label $k'\neq a^*$ is not active.} Suppose it is displayed with positive probability in class $x$. By Step 1, only unreliable retailers display it. Bayes' rule implies that readers of $k'$ assign probability zero to reliability. Buyers who do not read $k'$ treat its holder like an e-tailer without a seal. The average perceived quality of a holder of $k'$ is hence weakly below that of an otherwise identical e-tailer without a seal, whose posterior is positive because reliable retailers without an opportunity have no seal. By \cref{lem:price}, expected profit before fees is weakly lower, and the fee $f_{k'}>0$ makes it strictly lower. The holder would prefer to display no seal, a contradiction.

\emph{Step 3.} If $a^*=\none$, Step 2 shows that no label is active. If $a^*=k$, the only active label is $k$. A label that is not active is by definition not effective. Label $k$ raises demand by $\Phi\ell\rho_kD_k$, which is positive if and only if $\rho_k>0$ and $\beta_k<1$. In both cases at most one new label is effective.

\emph{Step 4: a collinear label is not active.} Let $\beta_k(s^{\circ})=1$ and suppose $a^*=k$. By \cref{lem:belief}, $D_k=0$, so displaying $k$ leaves the beliefs of all buyers unchanged. It does not change expected profit before fees and costs $f_k>0$. A reliable e-tailer would prefer to display no new seal, a contradiction. \qed

\subsection*{Proof of \cref{prop:badnews}}
By \cref{thm:one}, $k'$ is not active, so $W_{k'}=0$ by \cref{lem:value} and only buyers with zero learning cost, a set of measure zero, would learn it. Hence $\rho_{k'}=\rho^0_{k'}$. If $\rho^0_{k'}=0$, displaying $k'$ is not observed by anyone and leaves demand unchanged.

Let $\rho^0_{k'}>0$. For a probability of reliability $\nu\in[0,1]$ that readers attach to $k'$, let $\Pi_{k'}(\nu)$ be the expected profit from displaying $k'$ net of its fee. It is strictly increasing in $\nu$ and the same for both types. Let $\Pi_k$ and $\Pi_{\none}$ be the equilibrium profits from displaying $k$ and from displaying nothing; strictness implies $\Pi_k>\Pi_{\none}$. A reliable e-tailer, and an unreliable one that has passed test $k$, gains from the deviation only if $\Pi_{k'}(\nu)\ge\Pi_k$. An unreliable e-tailer that has passed test $k'$ but not test $k$ gains strictly if $\Pi_{k'}(\nu)>\Pi_{\none}$. The set of beliefs for which the former gain is contained in the set for which the latter gains strictly. D1 therefore assigns the deviation to the latter, so $\nu=0$. Since the posterior without a seal is positive, displaying $k'$ lowers perceived quality among its readers and does not change it among the others. \qed

\subsection*{Proof of \cref{prop:former}}
(i) By \cref{prop:reputation}, the demand effect is $\Phi\ell\rho_kD_k$ with $D_k$ evaluated at laxity $\beta_k(1)$. \Cref{lem:belief} shows that $D_k$ is strictly decreasing in laxity. An e-tailer without a former certification faces laxity $\beta_k(0)$, so its effect at the same reputation and readership is larger whenever $\beta_k(0)<\beta_k(1)$.

(ii) For $\beta_k(1)=1$, \cref{lem:belief,lem:value} give $D_k=W_k=0$. The demand effect $\Phi\ell\rho_kD_k$ is zero for every $\rho_k$. By \cref{thm:one}, a collinear label is not active. If this holds for all $K$ labels, no new label is active, and perceived quality depends on seals only through $s^{\circ}_j$ in $\mu_j$.

(iii) Consider a buyer who reads label $k$ and knows only the rating record $r_j$. Let $\tilde\mu=\Pr(\theta_j=H\mid r_j)$ be the prior of this buyer and $\bar\beta_k=\E[\beta_k(s^{\circ}_j)\mid\theta_j=L,r_j]$ the average laxity. Opportunities are independent of types and of former certifications. A reliable e-tailer therefore displays label $k$ with probability $\eta$, and an unreliable one with probability $\eta\bar\beta_k$. The posteriors have the form used in \cref{lem:belief} with $(\tilde\mu,\bar\beta_k)$ in place of $(\mu,\beta_k)$. Because some unreliable retailers have no former certification and $\beta_k(0)<1$, $\bar\beta_k<1$ and $\bar D_k>0$. All other buyers either do not read label $k$ or observe $s^{\circ}_j=1$, and their beliefs do not change by (ii). The average belief $\bar\mu_j$ rises by $\rho^{-}_k\bar D_k$, and demand by $\Phi\ell\rho^{-}_k\bar D_k$. \qed

\subsection*{Proof of \cref{prop:viability}}
\emph{Derivation of \cref{eq:Psi}.} In an equilibrium with active label $k$, competitors' average perceived reliability has expectation $\mu$ by the martingale property. The expected margin of an e-tailer is linear in its own perceived quality with slope $\lambda$, and equals $\bar m$ when its own perceived reliability is $\mu$. A sealed e-tailer has expected margin $\bar m+\lambda\ell\rho_k(\mu^k-\mu)$, an unsealed one $\bar m-\lambda\ell\rho_k(\mu-\mu^{\none}_k)$. Expected profit is $\frac bN$ times the expected squared margin. The variance that competitors' seals induce is the same in both cases and cancels in the difference.

(i) If label $k$ is active in a strict equilibrium, reliable retailers strictly prefer it to displaying nothing, so $\Psi_k>f_k$. Conversely, let $\Psi_k>f_k$. Let every e-tailer with an opportunity that passes test $k$ display $k$ and all others display nothing. Let beliefs follow Bayes' rule for $k$ and for no seal, and let readers of any other label assign it a posterior of zero, as D1 requires by \cref{prop:badnews}. Buyers learn $k$ if their cost is below $W_k$ and learn no other label. Retailers that pass $k$ strictly prefer it to nothing because $\Psi_k>f_k$, and nothing to any other label by the argument in Step 2 above. Retailers that fail test $k$ strictly prefer nothing to any other label. All choices are strict. For the equilibrium without seals, let nobody display a seal and let beliefs about any unexpected label equal $\mu$. All types gain from a deviation for the same set of beliefs, so D1 does not exclude this belief. Displaying a label then changes nothing and costs a fee.

(ii) Let $m^{+}=\bar m+\lambda\ell\rho_k(\mu^k-\mu)$ and $m^{-}=\bar m-\lambda\ell\rho_k(\mu-\mu^{\none}_k)>0$ denote the expected margins with and without the seal, so that $\Psi_k=\frac bN\bigl[(m^{+})^2-(m^{-})^2\bigr]$. For fixed $\beta_k$, the margin $m^{+}$ increases and $m^{-}$ decreases in $\rho_k$, so $\Psi_k$ increases in $\rho_k$. Readership $\rho_k=\rho^0_k+(1-\rho^0_k)G_k(W_k)$ increases in $\rho^0_k$ and in $G_k$ pointwise, and $W_k$ does not depend on either. For laxity, fix $\rho_k$ first. The posterior $\mu^k=\mu/P_k$ decreases and $\mu^{\none}_k$ increases in $P_k$, so $m^{+}$ falls and $m^{-}$ rises with $\beta_k$. In addition, $\eta P_k(1-\eta P_k)D_k^2=\eta\,\mu(1-\mu)(1-\beta_k)D_k$ is a product of two non-negative decreasing functions of $\beta_k$, so $W_k$ and with it $\rho_k$ weakly decrease. Both effects reduce $\Psi_k$. For $\beta_k=1$, $\mu^k=\mu^{\none}_k=\mu$ and $\Psi_k=0$.

(iii) The claims follow from (i) and \cref{thm:one}. \qed

\subsection*{Proof of \cref{prop:middle}}
From \cref{eq:Psi}, $\Psi_k=\frac bN\lambda\ell\rho_kD_k\,(m^{+}+m^{-})$ with the margins defined in the previous proof. The factor $m^{+}+m^{-}$ is bounded in $\mu$ and $\rho_k\le1$, while $D_k(\mu)\to0$ as $\mu\to0$ and $\mu\to1$ by \cref{lem:belief}. It follows that $\Psi_k(\mu)$ tends to zero at both ends and is below $f_k$ for $\mu$ sufficiently close to zero or one. \qed

\subsection*{Numerical verification}
We checked the formulas numerically: the price equilibrium by searching for profitable deviations in 300 random markets, \cref{eq:W,eq:Psi} by Monte Carlo simulation, the monotonicity claims on random parameter draws, and the beliefs in \cref{prop:former} by simulating former and new tests. The script can be supplied by the author.

\begin{figure}[H]
\centering
\caption{Sections through the surfaces of the model}
\label{fig:sections}
\includegraphics[width=\textwidth]{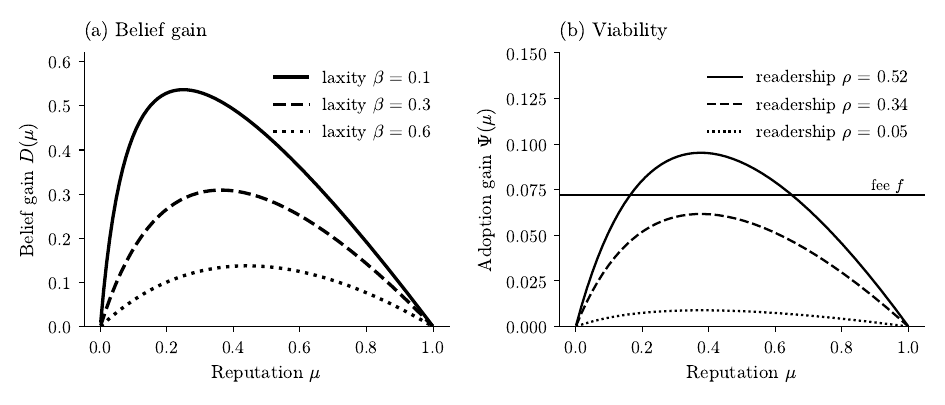}
\fignote{Numerical illustration, not an estimate. Panel (a): belief gain for three values of laxity (\cref{fig:beliefs}). Panel (b): adoption gain for three values of readership and the common fee (\cref{fig:viability}). Parameters as in the main text.}
\end{figure}

\clearpage
\section{Data Documentation}
\label{app:data}

This appendix complements \cref{sec:data}.

\subsection{Raw inputs and software}

\begin{table}[H]
\centering
\begin{threeparttable}
\caption{Raw inputs of the production process}
\label{tab:inputs}
\footnotesize
\begin{tabular}{L{4.2cm}L{6.3cm}L{3.9cm}}
\toprule
Input & Content & Used for \\
\midrule
\texttt{haendler.parquet} & e-tailer identifiers and names & filtering, matching \\
\texttt{e\_commerce}, \texttt{ehi\_bevh}, \texttt{handelsverband} (\texttt{.csv}) & sealed shops and award dates by certifier & awards \\
\texttt{angebot\_\{year\}w\allowbreak\{week\}.parquet} & offers and prices & index space, prices, ranks \\
\texttt{clicks\_\{year\}m\allowbreak\{month\}.parquet} & individual clicks & clicks \\
\texttt{lct\_cluster\_\allowbreak\{year\}m\{month\}.parquet} & clicks grouped into search spells & last-click-throughs \\
\texttt{haendlerbewertung}, \texttt{daily\_hbew} & customer ratings of retailers & reputation \\
\texttt{verfuegbarkeit}, \texttt{versand} & availability and shipping cost & covariates \\
\texttt{produkt}, \texttt{marken}, category files & product characteristics & product selection \\
\bottomrule
\end{tabular}
\begin{tablenotes}[flushleft]\footnotesize
\item \textit{Notes:} The configuration also lists a file of scraper addresses. The documentation does not say whether clicks from these addresses were removed. The delivery information for Austria and Germany has many gaps before 2015, and the availability files start in 2015 according to the documentation.
\end{tablenotes}
\end{threeparttable}
\end{table}
The index space and the variables were computed with the analytical database DuckDB \citet{Raasveldt2019} from Python, with 32 threads and eight parallel processes. The random draws use seed 42. Unit tests cover the week formula, the continuity rule in \cref{eq:offered}, the random selection of products and competitors, and the imputation of missing values. A Java program and an R script compute the lagged ratings of \cref{eq:lagged} and the price rank independently of each other. The column names and the treatment of ties show that the delivered file comes from the R script. A random seven percent subsample of the final file (seed 123) was also created; it is not used here.

\subsection{Index space}

\begin{figure}[H]
\centering
\caption{Index space of the analysis file used: products, retailers and weeks}
\label{fig:indexcube}
\includegraphics[width=0.9\textwidth]{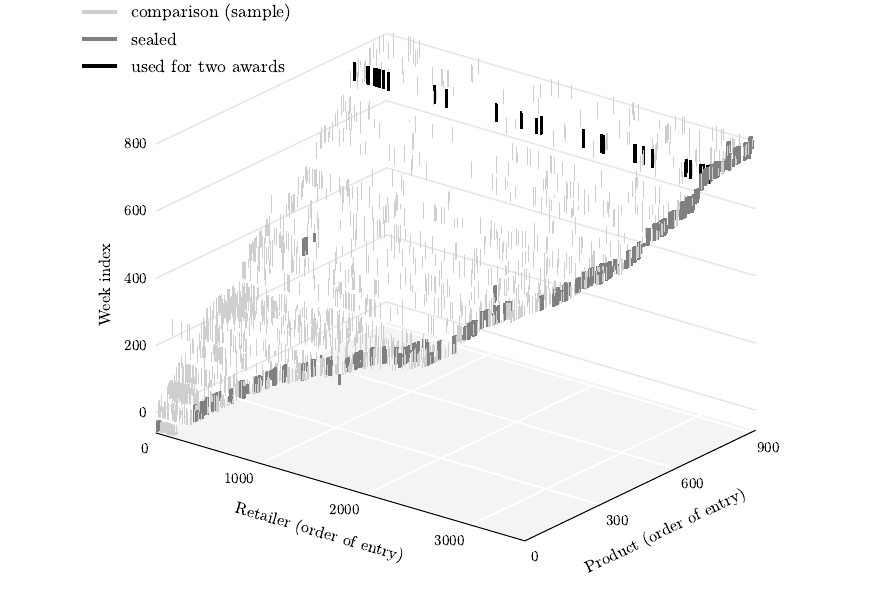}
\fignote{Each vertical line is an e-tailer--product pair in the comparison window of one award; its length is the number of weeks. Products and retailers are sorted by the week in which they first appear and have no identifiers here. All 922 sealed pairs, all pairs that serve as a comparison unit for two awards, and a random sample of 2{,}200 of the other pairs.}
\end{figure}

\begin{figure}[H]
\centering
\caption{Index space, version I: size of the award clusters}
\label{fig:indexhist}
\includegraphics[width=\textwidth]{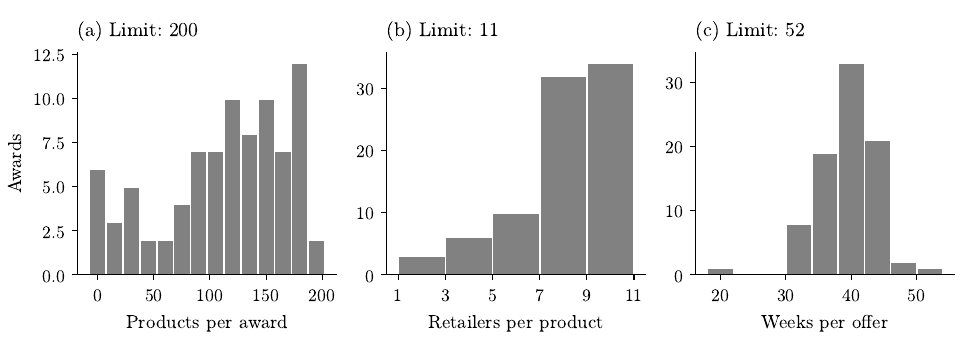}
\fignote{\tDes{} Histograms over 85 awards. The limits are 200 products per award, ten competitors and the sealed e-tailer per product, and 52 weeks. Panels (b) and (c) show averages per award.}
\end{figure}

\begin{figure}[H]
\centering
\caption{Index space, version I: two slices}
\label{fig:indexslices}
\includegraphics[width=\textwidth]{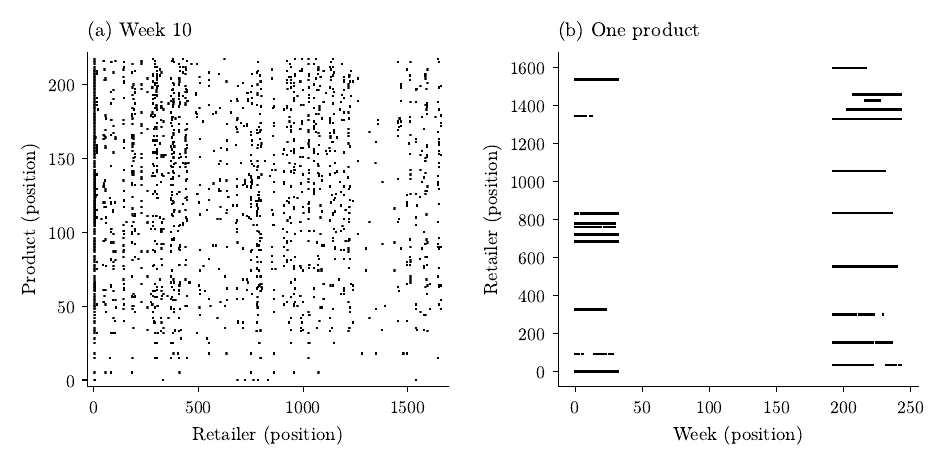}
\fignote{Each mark is an existing tuple $(i,j,t)$; axes show positions in the sorted lists. Panel (a): the dense column at the left is an e-tailer that offers almost all selected products. Panel (b): the two blocks of weeks belong to two award events for which the same product was selected. Gaps are weeks without an offer.}
\end{figure}

\Cref{fig:indexcube} shows the index space of the analysis file. \Cref{fig:indexhist,fig:indexslices} come from the validation project Fr-04 (October 2024) and describe selection rule (I).

\subsection{Selection rules}

Three selection rules were used in the project:
\begin{enumerate}[label=(\Roman*)]
\item \emph{Top clicked, short window}: up to 200 products with the most clicks near the award and 10 competitors per product (3.5 million observations).
\item \emph{Top clicked, long window}: up to 50 products with the most clicks within 26 weeks of the award and 20 competitors per product. No results from this rule are available.
\item \emph{Random}: a random draw of the products offered around the award, with 20 competitors per product. The large version contains up to 400 products per e-tailer (7.7 million observations).
\end{enumerate}
All rules require that a product is offered continuously for four weeks before and after the award, and truncate the window at 26 weeks. The analysis file of this paper uses a random draw of up to ten products per event and up to 100 competitors.

\subsection{Means before and after the award by selection rule}

\begin{table}[H]
\centering
\begin{threeparttable}
\caption{Mean clicks of sealed retailers by selection rule}
\label{tab:ttests}
\footnotesize
\begin{tabular}{lcccccc}
\toprule
 & \multicolumn{2}{c}{Before (weeks $-8$ to $-1$)} & \multicolumn{2}{c}{After (weeks 0 to 8)} & & \\
\cmidrule(lr){2-3}\cmidrule(lr){4-5}
Selection rule & Mean & $N$ & Mean & $N$ & Difference [95\% CI] & $p$ \\
\midrule
(I) Top clicked & 0.4152 & 63{,}091 & 0.4236 & 71{,}567 & \upS{} 0.0084 [0.0031, 0.0137] & 0.002 \\
(III) Random & 0.0840 & 174{,}743 & 0.0817 & 197{,}331 & \dnS{} $-0.0023$ [$-0.0041$, $-0.0005$] & 0.011 \\
\bottomrule
\end{tabular}
\begin{tablenotes}[flushleft]\footnotesize
\item \textit{Notes:} \tDes{} Means of \texttt{clicks\_ijt} with Welch two-sample $t$-tests. \src{thesis appendix, R console output.} The sign of the difference depends on the selection rule.
\end{tablenotes}
\end{threeparttable}
\end{table}

\subsection{Variable dictionary}

{\footnotesize
\begin{longtable}{L{4.6cm}L{1.1cm}L{8.8cm}}
\caption{Variables in the micro data}\label{tab:dictionary}\\
\toprule
Variable (original name) & Level & Description \\
\midrule
\endfirsthead
\caption[]{Variables in the micro data (continued)}\\
\toprule
Variable (original name) & Level & Description \\
\midrule
\endhead
\bottomrule
\endlastfoot
\multicolumn{3}{l}{\textit{Identifiers and time}}\\
\texttt{haendler\_bez} & $j$ & E-tailer identifier \\
\texttt{produkt\_id} & $i$ & Product identifier \\
\texttt{week\_running\_var} & $t$ & Running week index derived from Unix time \\
\texttt{curr\_seal\_change\_group\_id} & $g$ & Award event identifier \\
\texttt{rel\_to\_curr\_seal\_t} & $gt$ & Week relative to the award (0 = award week) \\
\addlinespace
\multicolumn{3}{l}{\textit{Seals}}\\
\texttt{firm\_has\_seal\_j} & $j$ & Sealed e-tailer of the event \\
\texttt{siegel\_hv\_jt}, \texttt{siegel\_ehi\_jt}, \texttt{siegel\_ecom\_jt} & $jt$ & Seal of the current event active; one from the week after the award. A former seal of another certifier is coded as zero \\
\addlinespace
\multicolumn{3}{l}{\textit{Demand and offers}}\\
\texttt{clicks\_ijt} & $ijt$ & Weekly clicks \\
\texttt{lcts\_ijt} & $ijt$ & Weekly last-click-throughs \\
\texttt{preis\_ijt} & $ijt$ & Listed price; zero if not recorded \\
\texttt{avail\_ijt} & $ijt$ & Availability index; the dictionary of the source defines 0 = not available, 1 = limited, 2 = in stock; $-1$ also occurs \\
\texttt{price\_ranking\_ijt\_it} & $ijt$ & Price rank among the sampled offers for the product in the week; offers without a recorded price have rank one \\
\texttt{bestpreis\_it}, \texttt{bestpreis\_de\_it} & $it$ & Lowest price over all retailers; lowest price for delivery to Germany \\
\addlinespace
\multicolumn{3}{l}{\textit{Reputation}}\\
\texttt{ygesamtbewertung\_jt} & $jt$ & Overall grade, trailing one-year average; 1 = best, 5 = worst, 0 = no valid rating \\
\texttt{yshop\_jt}, \texttt{yversand\_jt}, \texttt{ylagerbestand\_jt}, \texttt{ybestellstatus\_jt}, \texttt{ykundenservice\_jt} & $jt$ & Sub-grades for shop, shipping, stock, order status and customer service, same coding \\
\texttt{ym\_*\_jt} & $jt$ & Flag: grade missing in the raw data \\
\texttt{MA13wLagged*}, \texttt{MA52wLagged*} & $jt$ & Mean of the coded grade over all weeks more than 13 or 52 weeks in the past, including zeros for unrated weeks \\
\addlinespace
\multicolumn{3}{l}{\textit{Data quality}}\\
\texttt{is\_missing\_data\_week\_t}, \texttt{is\_missing\_data\_day\_t} & $t$ & The raw data are missing for the week, or for at least one day of it \\
\end{longtable}
}
\tababbrfor{tab:dictionary}

\clearpage
\section{Additional Tables}
\label{app:tables}

\subsection{Robustness of the reputation effect and event-time estimates by seal}

\begin{table}[H]
\centering
\begin{threeparttable}
\caption{Reputation: binary outcome and lagged record}
\label{tab:reputation-robust}
\scriptsize
\setlength{\tabcolsep}{1.5pt}
\begin{tabular}{lccccccc}
\toprule
 & \multicolumn{3}{c}{$\mathbf{1}(\text{LCTS}>0)$} & \multicolumn{2}{c}{LCTS} & \multicolumn{2}{c}{Clicks} \\
\cmidrule(lr){2-4}\cmidrule(lr){5-6}\cmidrule(lr){7-8}
 & (1) & (2) & (3) & (4) & (5) & (6) & (7) \\
\midrule
Rated & $0.0463^{***}$\,\upS & $0.0050^{***}$\,\upS & $0.0026^{***}$\,\upS &  &  &  &  \\
 & $(0.0065)$ & $(0.0011)$ & $(0.0007)$ &  &  &  &  \\
Grade goodness & $0.0012$\,\upN & $0.0013$\,\upN & $0.0008^{*}$\,\upN &  &  &  &  \\
 & $(0.0025)$ & $(0.0010)$ & $(0.0004)$ &  &  &  &  \\
Rated, lagged 13 weeks &  &  &  & $0.0816^{***}$\,\upS & $0.0069^{**}$\,\upS & $0.0583^{***}$\,\upS & $0.0031^{***}$\,\upS \\
 &  &  &  & $(0.0136)$ & $(0.0029)$ & $(0.0089)$ & $(0.0012)$ \\
HV seal & $0.0102$\,\upN & $-0.0075$\,\dnN & $-0.0007$\,\dnN & $0.0098$\,\upN & $-0.0092$\,\dnN & $0.0189^{**}$\,\upS & $-0.0043$\,\dnN \\
 & $(0.0072)$ & $(0.0094)$ & $(0.0072)$ & $(0.0163)$ & $(0.0111)$ & $(0.0086)$ & $(0.0119)$ \\
EHI seal & $0.0083$\,\upN & $0.0048$\,\upN & $0.0000$\,\upN & $0.0041$\,\upN & $-0.0043$\,\dnN & $0.0133$\,\upN & $0.0060$\,\upN \\
 & $(0.0084)$ & $(0.0052)$ & $(0.0042)$ & $(0.0149)$ & $(0.0134)$ & $(0.0105)$ & $(0.0075)$ \\
eCom seal & $0.0321^{***}$\,\upS & $-0.0007$\,\dnN & $0.0018$\,\upN & $0.0413^{***}$\,\upS & $0.0012$\,\upN & $0.0364^{***}$\,\upS & $-0.0130^{**}$\,\dnS \\
 & $(0.0103)$ & $(0.0043)$ & $(0.0040)$ & $(0.0151)$ & $(0.0074)$ & $(0.0124)$ & $(0.0057)$ \\
\midrule
Event $\times$ product $\times$ week FE & Yes & Yes & Yes & Yes & Yes & Yes & Yes \\
Retailer FE & No & Yes & -- & No & Yes & No & Yes \\
Event $\times$ prod.\ $\times$ retailer FE & No & No & Yes & No & No & No & No \\
Observations & 1{,}060{,}708 & 1{,}060{,}708 & 1{,}060{,}708 & 910{,}848 & 910{,}848 & 910{,}848 & 910{,}848 \\
\bottomrule
\end{tabular}
\begin{tablenotes}[flushleft]\footnotesize
\item \textit{Notes:} OLS coefficients; columns (1)--(3) are changes in probability. \effkey Columns (1)--(3) use an indicator for any last-click-through, which does not depend on the scaling of the variable. Columns (4)--(7) measure the visible record 13 weeks earlier to weaken reverse causality from sales to reviews. All columns contain the offer controls of \cref{tab:reputation}. Standard errors clustered by retailer in parentheses. $^{***}p<0.01$, $^{**}p<0.05$, $^{*}p<0.10$.
\end{tablenotes}
\end{threeparttable}
\end{table}

\begin{table}[H]
\centering
\begin{threeparttable}
\caption{Stacked event-time estimates by certifier}
\label{tab:eventtime-seal}
\footnotesize
\begin{tabular}{lcccccc}
\toprule
 & \multicolumn{3}{c}{Last-click-throughs} & \multicolumn{3}{c}{Clicks} \\
\cmidrule(lr){2-4}\cmidrule(lr){5-7}
Weeks from award & HV & EHI & eCom & HV & EHI & eCom \\
\midrule
$-26$ to $-17$ & $-0.0171$\,\dnN & $0.0112$\,\upN & $0.0302$\,\upN & $0.0006$\,\upN & $-0.0007$\,\dnN & $0.0061$\,\upN \\
 & $(0.0289)$ & $(0.0122)$ & $(0.0254)$ & $(0.0080)$ & $(0.0098)$ & $(0.0105)$ \\
$-16$ to $-9$ & $0.0015$\,\upN & $0.0215$\,\upN & $0.0283$\,\upN & $0.0276^{***}$\,\upS & $-0.0019$\,\dnN & $0.0041$\,\upN \\
 & $(0.0310)$ & $(0.0274)$ & $(0.0289)$ & $(0.0078)$ & $(0.0082)$ & $(0.0074)$ \\
$-8$ to $-1$ & \multicolumn{1}{c}{ref.} & \multicolumn{1}{c}{ref.} & \multicolumn{1}{c}{ref.} & \multicolumn{1}{c}{ref.} & \multicolumn{1}{c}{ref.} & \multicolumn{1}{c}{ref.} \\
$1$ to $8$ & $0.0064$\,\upN & $0.0093$\,\upN & $0.0162$\,\upN & $0.0086$\,\upN & $-0.0040$\,\dnN & $-0.0106^{*}$\,\dnN \\
 & $(0.0126)$ & $(0.0168)$ & $(0.0140)$ & $(0.0091)$ & $(0.0066)$ & $(0.0060)$ \\
$9$ to $16$ & $-0.0100$\,\dnN & $0.0197$\,\upN & $0.0178$\,\upN & $0.0074$\,\upN & $0.0045$\,\upN & $0.0049$\,\upN \\
 & $(0.0215)$ & $(0.0150)$ & $(0.0127)$ & $(0.0122)$ & $(0.0074)$ & $(0.0064)$ \\
$17$ to $26$ & $0.0119$\,\upN & $0.0111$\,\upN & $0.0200$\,\upN & $0.0156$\,\upN & $0.0002$\,\upN & $-0.0023$\,\dnN \\
 & $(0.0112)$ & $(0.0132)$ & $(0.0122)$ & $(0.0127)$ & $(0.0075)$ & $(0.0072)$ \\
\midrule
Observations & \multicolumn{3}{c}{1{,}034{,}763} & \multicolumn{3}{c}{1{,}034{,}763} \\
\bottomrule
\end{tabular}
\begin{tablenotes}[flushleft]\footnotesize
\item \textit{Notes:} OLS coefficients per product-week. \effkey Specification as in \cref{tab:stacked} with the post indicator replaced by event-time bins. The significant pre-award coefficient for HV clicks in weeks $-16$ to $-9$ warns against a causal reading of the HV estimates for clicks. Standard errors clustered by retailer in parentheses. $^{***}p<0.01$, $^{**}p<0.05$, $^{*}p<0.10$.
\end{tablenotes}
\end{threeparttable}
\end{table}

\begin{table}[H]
\centering
\begin{threeparttable}
\caption{Price rank of the source and corrected offer controls}
\label{tab:rankcheck}
\scriptsize
\setlength{\tabcolsep}{1.5pt}
\begin{tabular}{lcccccccc}
\toprule
 & \multicolumn{4}{c}{Last-click-throughs} & \multicolumn{4}{c}{Clicks} \\
\cmidrule(lr){2-5}\cmidrule(lr){6-9}
Offer controls & source & corrected & source & corrected & source & corrected & source & corrected \\
\midrule
Rated (visible record) & $0.0099^{***}$\,\upS & $0.0096^{***}$\,\upS & $0.0041^{**}$\,\upS & $0.0040^{**}$\,\upS & $0.0053^{***}$\,\upS & $0.0051^{***}$\,\upS & $0.0019^{**}$\,\upS & $0.0019^{**}$\,\upS \\
 & $(0.0029)$ & $(0.0029)$ & $(0.0020)$ & $(0.0020)$ & $(0.0014)$ & $(0.0014)$ & $(0.0009)$ & $(0.0009)$ \\
Grade goodness & $0.0018$\,\upN & $0.0022$\,\upN & $0.0017$\,\upN & $0.0017$\,\upN & $0.0010$\,\upN & $0.0012$\,\upN & $0.0005$\,\upN & $0.0005$\,\upN \\
 & $(0.0024)$ & $(0.0024)$ & $(0.0013)$ & $(0.0013)$ & $(0.0012)$ & $(0.0012)$ & $(0.0005)$ & $(0.0005)$ \\
HV seal & $-0.0084$\,\dnN & $-0.0089$\,\dnN & $0.0082$\,\upN & $0.0082$\,\upN & $-0.0083$\,\dnN & $-0.0087$\,\dnN & $0.0025$\,\upN & $0.0024$\,\upN \\
 & $(0.0100)$ & $(0.0098)$ & $(0.0096)$ & $(0.0096)$ & $(0.0118)$ & $(0.0116)$ & $(0.0081)$ & $(0.0080)$ \\
EHI seal & $-0.0052$\,\dnN & $-0.0050$\,\dnN & $0.0046$\,\upN & $0.0045$\,\upN & $0.0068$\,\upN & $0.0069$\,\upN & $0.0004$\,\upN & $0.0003$\,\upN \\
 & $(0.0138)$ & $(0.0139)$ & $(0.0087)$ & $(0.0087)$ & $(0.0062)$ & $(0.0063)$ & $(0.0057)$ & $(0.0057)$ \\
eCom seal & $-0.0042$\,\dnN & $-0.0039$\,\dnN & $0.0013$\,\upN & $0.0014$\,\upN & $-0.0100^{*}$\,\dnN & $-0.0098^{*}$\,\dnN & $-0.0064$\,\dnN & $-0.0063$\,\dnN \\
 & $(0.0084)$ & $(0.0084)$ & $(0.0076)$ & $(0.0076)$ & $(0.0057)$ & $(0.0057)$ & $(0.0045)$ & $(0.0044)$ \\
\midrule
Fixed effects & \multicolumn{2}{c}{retailer} & \multicolumn{2}{c}{offer} & \multicolumn{2}{c}{retailer} & \multicolumn{2}{c}{offer} \\
\bottomrule
\end{tabular}
\begin{tablenotes}[flushleft]\footnotesize
\item \textit{Notes:} OLS coefficients per product-week. \effkey ``Source'' uses the price rank and the availability index as delivered, in which offers without a recorded price have rank one. ``Corrected'' uses the three offer controls of \cref{tab:reputation}. All columns contain event $\times$ product $\times$ week effects; ``offer'' stands for event $\times$ product $\times$ retailer. $N=1{,}060{,}708$. Standard errors clustered by retailer in parentheses.
\end{tablenotes}
\end{threeparttable}
\end{table}

\subsection{Source estimates by calendar period}

\begin{table}[H]
\centering
\begin{threeparttable}
\caption{Seal coefficients by calendar period}
\label{tab:periods}
\footnotesize
\begin{tabular}{lccccc}
\toprule
 & (1) & (2) & (3) & (4) & (5) \\
Week index & $\le 50$ & 51--150 & 151--300 & 301--400 & $>400$ \\
\midrule
\multicolumn{6}{l}{\textit{Panel A. Last-click-throughs}} \\
EHI seal & $0.077^{***}$\,\upS & $-0.184$\,\dnN & $0.030^{*}$\,\upN & $-0.013$\,\dnN & $0.005$\,\upN \\
 & $(0.018)$ & $(0.127)$ & $(0.017)$ & $(0.010)$ & $(0.013)$ \\
eCom seal & $-0.192$\,\dnN & $-0.003$\,\dnN & $0.010$\,\upN & $-0.010$\,\dnN & $-0.022^{***}$\,\dnS \\
 & $(0.208)$ & $(0.011)$ & $(0.008)$ & $(0.036)$ & $(0.008)$ \\
HV seal & $-0.003$\,\dnN &  & $0.005$\,\upN & $-0.049^{***}$\,\dnS & $-0.003$\,\dnN \\
 & $(0.038)$ & & $(0.019)$ & $(0.016)$ & $(0.011)$ \\
$R^2$ & 0.280 & 0.133 & 0.124 & 0.126 & 0.146 \\
\addlinespace
\multicolumn{6}{l}{\textit{Panel B. Clicks}} \\
EHI seal & $-0.010$\,\dnN & $-0.016$\,\dnN & $0.005$\,\upN & $0.003$\,\upN & $0.0004$\,\upN \\
 & $(0.012)$ & $(0.019)$ & $(0.017)$ & $(0.015)$ & $(0.007)$ \\
eCom seal & $-0.012$\,\dnN & $-0.003$\,\dnN & $-0.006^{***}$\,\dnS & $0.012$\,\upN & $-0.029^{***}$\,\dnS \\
 & $(0.046)$ & $(0.009)$ & $(0.001)$ & $(0.020)$ & $(0.011)$ \\
HV seal & $0.065^{***}$\,\upS &  & $0.017^{*}$\,\upN & $-0.072^{***}$\,\dnS & $-0.008$\,\dnN \\
 & $(0.013)$ & & $(0.009)$ & $(0.008)$ & $(0.013)$ \\
$R^2$ & 0.295 & 0.248 & 0.230 & 0.266 & 0.223 \\
\midrule
Observations & 81{,}269 & 114{,}708 & 329{,}761 & 149{,}173 & 385{,}797 \\
\bottomrule
\end{tabular}
\begin{tablenotes}[flushleft]\footnotesize
\item \textit{Notes:} \tEst{} OLS coefficients per product-week. \src{\texttt{reputation.R}, function \texttt{estimate\_lifecycle\_model}; Panel A reproduced from the micro data for all five periods.} \effkey The archived script version uses $\log(\text{clicks}+1)$ and adds event effects; the reported Panel B is in levels. Estimates with product and e-tailer fixed effects (Panel B also with week fixed effects). There are no HV awards in period (2). Several cells rest on very few awards, for example on 253 (period 1) and 70 (period 4) HV observations, so the asterisks should not be taken at face value. In no column is more than one seal significantly positive. Clustered standard errors in parentheses. $^{***}p<0.01$, $^{**}p<0.05$, $^{*}p<0.10$.
\end{tablenotes}
\end{threeparttable}
\end{table}

\subsection{HV seal in event time, matched sample}

\begin{table}[H]
\centering
\begin{threeparttable}
\caption{HV seal by weeks since the award}
\label{tab:hvbins}
\footnotesize
\begin{tabular}{lcccc}
\toprule
 & \multicolumn{2}{c}{With price controls} & \multicolumn{2}{c}{Without price controls} \\
\cmidrule(lr){2-3}\cmidrule(lr){4-5}
 & LCTS & Clicks & LCTS & Clicks \\
\midrule
HV $\times$ weeks 1 to 8 & $0.042^{*}$\,\upN & $0.018$\,\upN & $0.039^{*}$\,\upN & $0.017$\,\upN \\
 & $(0.024)$ & $(0.024)$ & $(0.022)$ & $(0.024)$ \\
HV $\times$ weeks 9 to 16 & $0.028$\,\upN & $-0.003$\,\dnN & $0.020$\,\upN & $-0.007$\,\dnN \\
 & $(0.032)$ & $(0.007)$ & $(0.024)$ & $(0.010)$ \\
HV $\times$ weeks 17 to 24 & $-0.039$\,\dnN & $0.032$\,\upN & $-0.038$\,\dnN & $0.031$\,\upN \\
 & $(0.049)$ & $(0.029)$ & $(0.050)$ & $(0.029)$ \\
HV $\times$ weeks 25 to 26 & $0.034$\,\upN & $0.361^{***}$\,\upS & $0.038$\,\upN & $0.362^{***}$\,\upS \\
 & $(0.123)$ & $(0.119)$ & $(0.126)$ & $(0.119)$ \\
\midrule
Observations & 1{,}333 & 1{,}333 & 1{,}333 & 1{,}333 \\
$R^2$ & 0.446 & 0.682 & 0.443 & 0.680 \\
\bottomrule
\end{tabular}
\begin{tablenotes}[flushleft]\footnotesize
\item \textit{Notes:} \tEst{} OLS coefficients per product-week. \src{\texttt{closest\_matches\_and\_prices.R}; first two columns reproduced.} \effkey The sample is that of \cref{tab:seal-within}. Product and e-tailer fixed effects, controls for availability and missing data. The large coefficient for the last two weeks rests on very few observations. Standard errors clustered by product and e-tailer in parentheses. $^{***}p<0.01$, $^{**}p<0.05$, $^{*}p<0.10$.
\end{tablenotes}
\end{threeparttable}
\end{table}

\subsection{Event-time bins and the identification problem}

\begin{table}[H]
\centering
\begin{threeparttable}
\caption{Event-time bins and seal dummies among sealed retailers}
\label{tab:binned}
\footnotesize
\begin{tabular}{lcccc}
\toprule
 & LCTS & $\log(\text{LCTS}+1)$ & Clicks & LCTS \\
 & source & source & source & re-estimated \\
 & (1) & (2) & (3) & (4) \\
\midrule
Weeks 1 to 4 & $0.363$ $(0.029)$\,\unid & $0.341$ $(0.032)$\,\unid & $0.070$ $(0.024)$\,\unid & $0.019$\,\upN $(0.013)$ \\
Weeks 5 to 8 & $0.354$ $(0.030)$\,\unid & $0.341$ $(0.031)$\,\unid & $0.071$ $(0.025)$\,\unid & $0.011$\,\upN $(0.013)$ \\
Weeks 9 to 12 & $0.357$ $(0.029)$\,\unid & $0.350$ $(0.029)$\,\unid & $0.081$ $(0.025)$\,\unid & $0.015$\,\upN $(0.012)$ \\
Weeks 13 to 16 & $0.363$ $(0.028)$\,\unid & $0.354$ $(0.028)$\,\unid & $0.080$ $(0.025)$\,\unid & $0.021$\,\upN $(0.013)$ \\
Weeks 17 to 20 & $0.354$ $(0.030)$\,\unid & $0.351$ $(0.028)$\,\unid & $0.074$ $(0.025)$\,\unid & $0.012$\,\upN $(0.012)$ \\
Weeks 21 to 26 & $0.359$ $(0.029)$\,\unid & $0.357$ $(0.029)$\,\unid & $0.078$ $(0.025)$\,\unid & $0.017$\,\upN $(0.014)$ \\
\addlinespace
EHI seal & $-0.367$ $(0.031)$\,\unid & $-0.344$ $(0.035)$\,\unid & $-0.082$ $(0.024)$\,\unid & $-0.023$\,\dnN $(0.018)$ \\
eCom seal & $-0.364$ $(0.030)$\,\unid & $-0.341$ $(0.035)$\,\unid & $-0.085$ $(0.026)$\,\unid & $-0.019$\,\dnN $(0.014)$ \\
HV seal & $-0.343$ $(0.030)$\,\unid & $-0.335$ $(0.035)$\,\unid & $-0.070$ $(0.026)$\,\unid & normalised to 0 \\
\addlinespace
Sum, weeks 1 to 4: HV & $0.020$ & $0.006$ & $0.000$ & $0.019$ \\
\midrule
Observations & 36{,}257 & 36{,}257 & 36{,}257 & 36{,}257 \\
\bottomrule
\end{tabular}
\begin{tablenotes}[flushleft]\footnotesize
\item \textit{Notes:} \tEst{} OLS coefficients and standard errors; \unid{} marks coefficients whose level is not identified. \effkey Columns (1) to (3) are source estimates; column (4) is a new estimate that resolves the exact collinearity by dropping the HV dummy. The level of the post-award coefficients and of the seal coefficients in columns (1) to (3) is arbitrary, and no asterisks are shown for this reason. The sums and the differences between seals agree closely across parametrisations. Product and e-tailer fixed effects; clustered standard errors in parentheses.
\end{tablenotes}
\end{threeparttable}
\end{table}

\begin{table}[H]
\centering
\begin{threeparttable}
\caption{Sum of award and certifier coefficients}
\label{tab:joint}
\footnotesize
\setlength{\tabcolsep}{3.5pt}
\begin{tabular}{lccc}
\toprule
Weeks from award & EHI & eCom & HV \\
\midrule
\multicolumn{4}{l}{\textit{Panel A. LCTS}} \\
1 to 4 & $-0.005$\,\dnN $[-0.088,\,0.079]$ & $-0.002$\,\dnN $[-0.083,\,0.080]$ & $0.020$\,\upN $[-0.062,\,0.101]$ \\
5 to 8 & $-0.014$\,\dnN $[-0.098,\,0.071]$ & $-0.011$\,\dnN $[-0.093,\,0.071]$ & $0.011$\,\upN $[-0.071,\,0.092]$ \\
9 to 12 & $-0.010$\,\dnN $[-0.093,\,0.073]$ & $-0.007$\,\dnN $[-0.090,\,0.075]$ & $0.014$\,\upN $[-0.067,\,0.096]$ \\
13 to 16 & $-0.004$\,\dnN $[-0.087,\,0.079]$ & $-0.001$\,\dnN $[-0.083,\,0.081]$ & $0.020$\,\upN $[-0.061,\,0.101]$ \\
17 to 20 & $-0.013$\,\dnN $[-0.097,\,0.071]$ & $-0.010$\,\dnN $[-0.093,\,0.072]$ & $0.011$\,\upN $[-0.071,\,0.093]$ \\
21 to 26 & $-0.009$\,\dnN $[-0.092,\,0.075]$ & $-0.006$\,\dnN $[-0.088,\,0.077]$ & $0.016$\,\upN $[-0.065,\,0.097]$ \\
\addlinespace
\multicolumn{4}{l}{\textit{Panel B. $\log(\text{LCTS}+1)$}} \\
1 to 4 & $-0.0031$\,\dnN $[-0.0956,\,0.0894]$ & $-0.0001$\,\dnN $[-0.0928,\,0.0926]$ & $0.0057$\,\upN $[-0.0874,\,0.0988]$ \\
5 to 8 & $-0.0031$\,\dnN $[-0.0938,\,0.0876]$ & $-0.0001$\,\dnN $[-0.0909,\,0.0907]$ & $0.0057$\,\upN $[-0.0856,\,0.0970]$ \\
9 to 12 & $0.0055$\,\upN $[-0.0830,\,0.0940]$ & $0.0085$\,\upN $[-0.0802,\,0.0972]$ & $0.0143$\,\upN $[-0.0748,\,0.1034]$ \\
13 to 16 & $0.0095$\,\upN $[-0.0782,\,0.0972]$ & $0.0125$\,\upN $[-0.0753,\,0.1003]$ & $0.0183$\,\upN $[-0.0700,\,0.1066]$ \\
17 to 20 & $0.0068$\,\upN $[-0.0812,\,0.0948]$ & $0.0098$\,\upN $[-0.0784,\,0.0980]$ & $0.0156$\,\upN $[-0.0730,\,0.1042]$ \\
21 to 26 & $0.0133$\,\upN $[-0.0755,\,0.1021]$ & $0.0163$\,\upN $[-0.0726,\,0.1052]$ & $0.0221$\,\upN $[-0.0673,\,0.1115]$ \\
\bottomrule
\end{tabular}
\begin{tablenotes}[flushleft]\footnotesize
\item \textit{Notes:} Sums of two estimated coefficients. \effkey Sums of the post-award bin coefficient and the seal coefficient with 95 percent confidence intervals. The intervals assume that the two estimates are independent. They are strongly negatively correlated, so the intervals are too wide. No sum is significant.
\end{tablenotes}
\end{threeparttable}
\end{table}

\subsection{Structural breaks in cumulative demand}

\begin{table}[H]
\centering
\begin{threeparttable}
\caption{Structural break tests at the award week}
\label{tab:breaks}
\footnotesize
\begin{tabular}{lcc}
\toprule
 & Cumulative LCTS & Cumulative clicks \\
\midrule
\multicolumn{3}{l}{\textit{Panel A. Piecewise linear regression}} \\
Intercept & $2.807$ $(0.014)$ & $2.327$ $(0.005)$ \\
Time & $0.101$ $(0.001)$ & $0.086$ $(0.000)$ \\
Post & $-0.019$ $(0.021)$\,\dnN & $0.018$ $(0.008)$\,\upS \\
Time $\times$ post & $-0.024$ $(0.001)$\,\dnS & $-0.006$ $(0.001)$\,\dnS \\
\addlinespace
\multicolumn{3}{l}{\textit{Panel B. Chow tests}} \\
Weeks $-26$ to $+26$: $F$ [$p$] & 164.889 [$\le0.001$] & 70.288 [$\le0.001$] \\
Weeks $-12$ to $+12$: $F$ [$p$] & 1.858 [0.195] & 14.044 [0.0001] \\
Weeks $-5$ to $+4$: $F$ [$p$] & 0.490 [0.635] & 5.889 [0.038] \\
\midrule
Observations & 53 & 53 \\
\bottomrule
\end{tabular}
\begin{tablenotes}[flushleft]\footnotesize
\item \textit{Notes:} Least-squares fit to 53 weekly averages; $F$-tests. \effkeyplain Standard errors in parentheses. Cumulative series are serially correlated by construction, so the $F$-statistics overstate significance. The negative interaction means that demand grows more slowly after the award.
\end{tablenotes}
\end{threeparttable}
\end{table}

\subsection{Full-sample specification with treatment-group interactions}

\begin{table}[H]
\centering
\begin{threeparttable}
\caption{Treatment group by event-time bin, full sample}
\label{tab:didbins}
\footnotesize
\begin{tabular}{lccc}
\toprule
Dependent variable: LCTS & (1) & (2) & (3) \\
\midrule
Treatment group $\times$ bin $-6$ & $-0.023$\,\dnN $(0.017)$ & $-0.022$\,\dnN $(0.017)$ & $-0.038^{*}$\,\dnN $(0.022)$ \\
Treatment group $\times$ bin $-5$ & $-0.026$\,\dnN $(0.034)$ & $-0.025$\,\dnN $(0.034)$ & $-0.044$\,\dnN $(0.037)$ \\
Treatment group $\times$ bin $-4$ & $0.015$\,\upN $(0.021)$ & $0.015$\,\upN $(0.021)$ & $-0.003$\,\dnN $(0.026)$ \\
Treatment group $\times$ bin $-3$ & $-0.016$\,\dnN $(0.023)$ & $-0.016$\,\dnN $(0.024)$ & $-0.029$\,\dnN $(0.026)$ \\
Treatment group $\times$ bin $-2$ & $0.003$\,\upN $(0.036)$ & $0.003$\,\upN $(0.036)$ & $-0.010$\,\dnN $(0.038)$ \\
Treatment group $\times$ bin $0$ & $-0.049^{**}$\,\dnS $(0.025)$ & $-0.049^{**}$\,\dnS $(0.025)$ & $-0.062^{**}$\,\dnS $(0.027)$ \\
Treatment group $\times$ bin $1$ & $-0.108^{**}$\,\dnS $(0.045)$ & $-0.109^{**}$\,\dnS $(0.045)$ & $-0.121^{***}$\,\dnS $(0.046)$ \\
Treatment group $\times$ bin $2$ & $-0.105^{**}$\,\dnS $(0.049)$ & $-0.105^{**}$\,\dnS $(0.049)$ & $-0.117^{**}$\,\dnS $(0.050)$ \\
Treatment group $\times$ bin $3$ & $-0.091^{**}$\,\dnS $(0.039)$ & $-0.090^{**}$\,\dnS $(0.039)$ & $-0.101^{**}$\,\dnS $(0.040)$ \\
Treatment group $\times$ bin $4$ & $-0.121^{**}$\,\dnS $(0.048)$ & $-0.121^{**}$\,\dnS $(0.048)$ & $-0.130^{***}$\,\dnS $(0.049)$ \\
Treatment group $\times$ bin $5$ & $-0.067$\,\dnN $(0.047)$ & $-0.067$\,\dnN $(0.047)$ & $-0.076$\,\dnN $(0.048)$ \\
Treatment group $\times$ bin $6$ & $-0.133^{**}$\,\dnS $(0.053)$ & $-0.133^{**}$\,\dnS $(0.053)$ & $-0.140^{***}$\,\dnS $(0.054)$ \\
\addlinespace
HV seal & $0.088^{**}$\,\upS $(0.040)$ & $0.092^{**}$\,\upS $(0.041)$ & $0.088^{**}$\,\upS $(0.040)$ \\
EHI seal & $-0.018$\,\dnN $(0.016)$ & $-0.017$\,\dnN $(0.017)$ & $0.0006$\,\upN $(0.011)$ \\
eCom seal & $-0.011$\,\dnN $(0.010)$ & $-0.010$\,\dnN $(0.009)$ & $-0.004$\,\dnN $(0.009)$ \\
\midrule
Observations & 1{,}046{,}739 & 1{,}046{,}739 & 1{,}046{,}739 \\
$R^2$ & 0.152 & 0.152 & 0.152 \\
\bottomrule
\end{tabular}
\begin{tablenotes}[flushleft]\footnotesize
\item \textit{Notes:} OLS coefficients per product-week. \effkey Estimates with product and e-tailer fixed effects and controls for price, availability, price rank, reputation and missing data (coefficients omitted). Bins are four weeks wide; bin $-1$ is the reference. As in \cref{tab:binned}, post-award bins and seal dummies overlap, so the positive HV coefficient and the negative bin coefficients should be read together: their sums lie between $-0.05$ and $0.04$. HV is again the only seal with a positive coefficient. Standard errors clustered by product in parentheses. $^{***}p<0.01$, $^{**}p<0.05$, $^{*}p<0.10$.
\end{tablenotes}
\end{threeparttable}
\end{table}

\subsection{Rating models in the HV subsample}

\begin{table}[H]
\centering
\begin{threeparttable}
\caption{Alternative functional forms for the rating, HV subsample}
\label{tab:hvforms}
\footnotesize
\begin{tabular}{lccccc}
\toprule
Dependent variable: LCTS & (1) & (2) & (3) & (4) & (5) \\
\midrule
Rating (0 = unrated, 1 = best) & $0.107^{***}$\,\upS & $0.008$\,\upN & $0.109^{***}$\,\upS & spline & binned \\
 & $(0.030)$ & $(0.045)$ & $(0.030)$ & & \\
Rating squared &  & $0.064$\,\upN &  &  & \\
 & & $(0.043)$ & & & \\
HV seal & $0.033^{**}$\,\upS & $0.025^{**}$\,\upS & $-0.007$\,\dnN & $0.024^{**}$\,\upS & $0.010$\,\upN \\
 & $(0.014)$ & $(0.012)$ & $(0.013)$ & $(0.012)$ & $(0.011)$ \\
Sealed e-tailer &  &  & $0.044^{**}$\,\upS &  & \\
 & & & $(0.017)$ & & \\
Rating missing (flag) & $-0.033^{***}$\,\dnS & $-0.035^{***}$\,\dnS & $-0.033^{***}$\,\dnS & $-0.030^{***}$\,\dnS & $-0.119^{***}$\,\dnS \\
 & $(0.012)$ & $(0.011)$ & $(0.012)$ & $(0.011)$ & $(0.025)$ \\
Price rank & $-0.001^{*}$ & $-0.001^{**}$ & $-0.001^{*}$ & $-0.001^{**}$ & $-0.001^{**}$ \\
 & $(0.0005)$ & $(0.0005)$ & $(0.0005)$ & $(0.0005)$ & $(0.0005)$ \\
\midrule
Observations & 129{,}449 & 129{,}449 & 129{,}449 & 129{,}449 & 129{,}449 \\
$R^2$ & 0.097 & 0.098 & 0.098 & 0.098 & 0.093 \\
\bottomrule
\end{tabular}
\begin{tablenotes}[flushleft]\footnotesize
\item \textit{Notes:} OLS coefficients per product-week. \src{\texttt{reputation.R}, block 2; column (1) reproduced.} \effkey Estimates with product fixed effects; selected coefficients. Column (2) also contains interactions with the sealed-e-tailer dummy, column (3) with rating quartiles. The HV coefficient is positive in the specifications that treat the rating as continuous, and close to zero with a sealed-e-tailer dummy (3) or rating bins (5). See \cref{tab:decomposition} for the interpretation of the rating. Standard errors clustered by product in parentheses. $^{***}p<0.01$, $^{**}p<0.05$, $^{*}p<0.10$.
\end{tablenotes}
\end{threeparttable}
\end{table}

\subsection{Predictions and simulations in the source}

\begin{table}[H]
\centering
\begin{threeparttable}
\caption{Predicted demand after a change in the displayed grade}
\label{tab:policy}
\footnotesize
\begin{tabular}{lc}
\toprule
Mean predicted LCTS at the observed grades & 0.063 \\
Mean predicted LCTS after adding 0.2 to the grade & 0.057 \\
Mean change & $-0.006$\,\dnN{} ($-9.5$ percent) \\
Observations & 1{,}060{,}708 \\
\bottomrule
\end{tabular}
\begin{tablenotes}[flushleft]\footnotesize
\item \textit{Notes:} Fitted values of a regression model, evaluated twice; no standard error is reported. \src{\texttt{policy\_simulation\_summary.tex}; the model and the script behind it are not in the archives.} The source describes the change as an \emph{increase} in reputation. On the platform's scale, adding 0.2 makes the grade \emph{worse}. Read this way, the predicted fall in demand has the expected sign. The number should still not be used, because the underlying variable mixes grades with zeros for unrated retailers (\cref{sec:res-reputation}).
\end{tablenotes}
\end{threeparttable}
\end{table}

\begin{table}[H]
\centering
\begin{threeparttable}
\caption{Weekly sums of coefficients by certifier}
\label{tab:weekly}
\footnotesize
\begin{tabular}{rccc@{\hspace{2em}}rccc}
\toprule
Week & EHI & eCom & HV & \hspace{1.5em}Week & EHI & eCom & HV \\
\midrule
1 & $0.043$\,\upN & $0.046$\,\upN & $0.063$\,\upN & 14 & $0.003$\,\upN & $0.006$\,\upN & $0.023$\,\upN \\
2 & $0.008$\,\upN & $0.011$\,\upN & $0.028$\,\upN & 15 & $0.007$\,\upN & $0.010$\,\upN & $0.027$\,\upN \\
3 & $0.035$\,\upN & $0.039$\,\upN & $0.055$\,\upN & 16 & $0.012$\,\upN & $0.015$\,\upN & $0.032$\,\upN \\
4 & $-0.017$\,\dnN & $-0.014$\,\dnN & $0.002$\,\upN & 17 & $0.002$\,\upN & $0.005$\,\upN & $0.022$\,\upN \\
5 & $0.014$\,\upN & $0.017$\,\upN & $0.033$\,\upN & 18 & $0.016$\,\upN & $0.019$\,\upN & $0.036$\,\upN \\
6 & $-0.001$\,\dnN & $0.002$\,\upN & $0.019$\,\upN & 19 & $0.009$\,\upN & $0.012$\,\upN & $0.028$\,\upN \\
7 & $0.005$\,\upN & $0.008$\,\upN & $0.025$\,\upN & 20 & $0.018$\,\upN & $0.021$\,\upN & $0.038$\,\upN \\
8 & $0.021$\,\upN & $0.024$\,\upN & $0.040$\,\upN & 21 & $0.005$\,\upN & $0.009$\,\upN & $0.025$\,\upN \\
9 & $0.002$\,\upN & $0.005$\,\upN & $0.022$\,\upN & 22 & $0.051$\,\upN & $0.054$\,\upN & $0.070$\,\upN \\
10 & $0.007$\,\upN & $0.010$\,\upN & $0.027$\,\upN & 23 & $0.011$\,\upN & $0.014$\,\upN & $0.030$\,\upN \\
11 & $0.019$\,\upN & $0.022$\,\upN & $0.038$\,\upN & 24 & $0.004$\,\upN & $0.007$\,\upN & $0.024$\,\upN \\
12 & $0.023$\,\upN & $0.027$\,\upN & $0.043$\,\upN & 25 & $0.000$\,\upN & $0.003$\,\upN & $0.020$\,\upN \\
13 & $0.050$\,\upN & $0.053$\,\upN & $0.070$\,\upN & 26 & $0.033$\,\upN & $0.036$\,\upN & $0.053$\,\upN \\
\bottomrule
\end{tabular}
\begin{tablenotes}[flushleft]\footnotesize
\item \textit{Notes:} Only the confidence intervals of the source were simulated, by adding Gaussian noise with an assumed $\sigma=0.005$; the point estimates shown here are sums of estimated coefficients. \src{source paper, Table 20 (point estimates also in Tables 19 and 21); simulation script not in the archives.} All arrows are open because no valid test is available. Sum of the coefficient of the event week and the seal coefficient, LCTS, sealed retailers. Confidence intervals of the source are omitted because they are based on an assumed standard error. The differences between the columns are the same in every week by construction.
\end{tablenotes}
\end{threeparttable}
\end{table}

\clearpage
\section{Additional Figures}
\label{app:figures}

\begin{figure}[H]
\centering
\caption{Mean clicks and event-study coefficients with products selected by clicks}
\label{fig:topn}
\includegraphics[width=\textwidth]{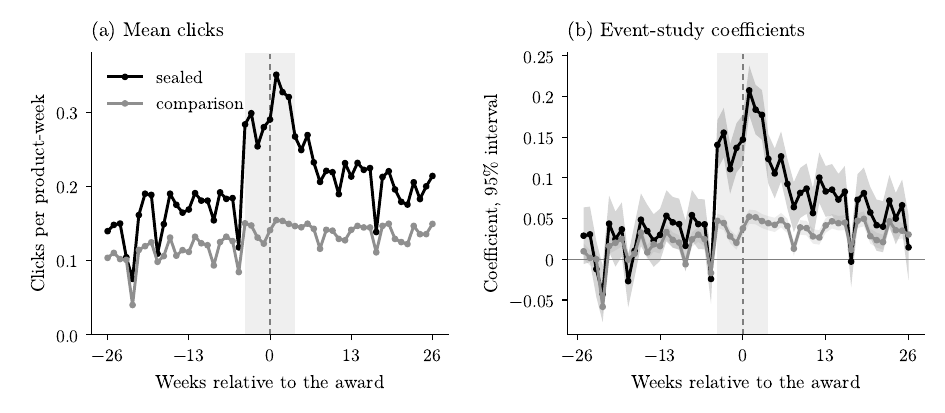}
\fignote{Panel (a): weekly means of \texttt{clicks\_ijt}. Panel (b): OLS coefficients of event-week dummies with 95 percent confidence intervals. Selection rule (I), 200 most clicked products in a short window. The increase four weeks before the award (shaded area) coincides with the selection window and appears in both groups. It reflects the selection of products and is not evidence for a seal effect. The levels differ from those of the same rule in \cref{tab:ttests}, so the two come from different draws.}
\end{figure}

\begin{figure}[H]
\centering
\caption{Cumulative demand per product around the award}
\label{fig:cumulative}
\includegraphics[width=\textwidth]{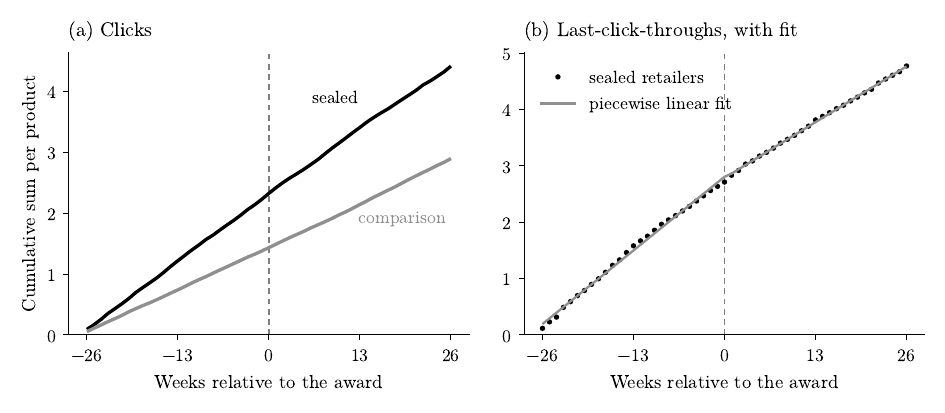}
\fignote{Panel (a): cumulative sum of \texttt{clicks\_ijt} per product. At the end of the window it is 4.42 for sealed and 2.90 for comparison retailers. Comparison clicks are divided by the number of retailers per product and week. Panel (b): cumulative LCTS per product with an \tEst{} piecewise linear regression (\cref{tab:breaks}). The slope falls from 0.101 to 0.077 LCTS per week after the award: \dnS{} $-24$ percent.}
\end{figure}

\begin{figure}[H]
\centering
\caption{Weekly event study: sealed and comparison retailers}
\label{fig:eventweekly}
\includegraphics[width=\textwidth]{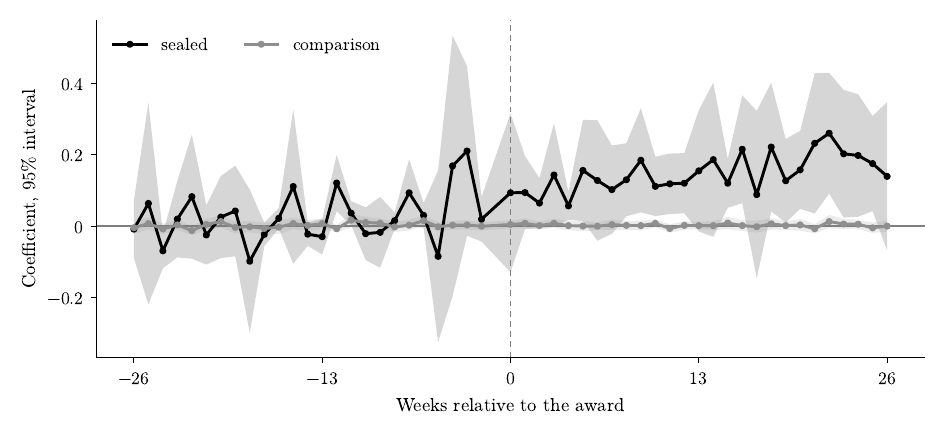}
\fignote{OLS coefficients of event-week dummies for \texttt{lcts\_ijt}, relative to week $-1$. Separate regressions for the two groups with product and e-tailer fixed effects. Only observations with complete controls are used, which leaves 1{,}477 observations of 6 retailers and 53 products in the sealed group. Shaded areas are 95 percent confidence intervals. Comparison retailers show no movement around the award. The coefficients of sealed retailers are already higher in weeks $-4$ and $-3$.}
\end{figure}

\begin{figure}[H]
\centering
\caption{Weekly event study for sealed retailers and placebo for comparison retailers}
\label{fig:weeklyplacebo}
\includegraphics[width=\textwidth]{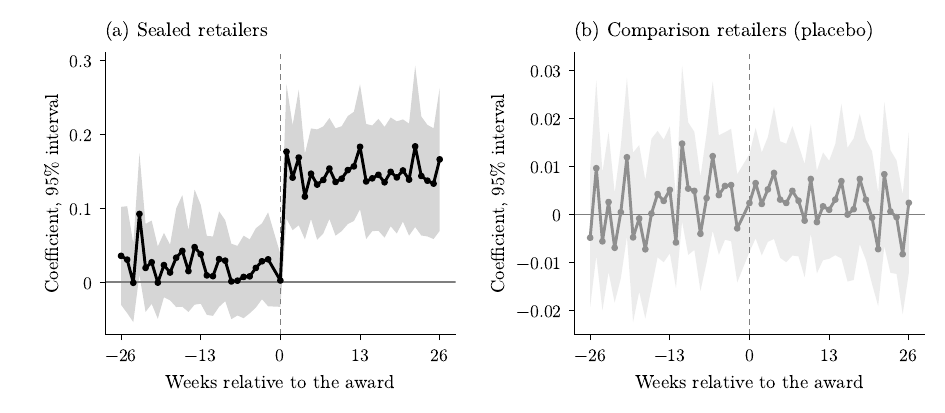}
\fignote{OLS coefficients of event-week dummies for \texttt{lcts\_ijt}, relative to week $-1$, with missing controls set to zero (36{,}257 sealed observations). The scales of the panels differ by a factor of ten. The jump in panel (a) is not a treatment effect: the regression also contains the seal dummies, whose coefficients of about $-0.11$ to $-0.13$ offset it (\cref{sec:strategy}). No arrows are assigned because the level is not identified (\unid).}
\end{figure}

\begin{figure}[H]
\centering
\caption{Binned event study: the collinearity artefact}
\label{fig:binned}
\includegraphics[width=\textwidth]{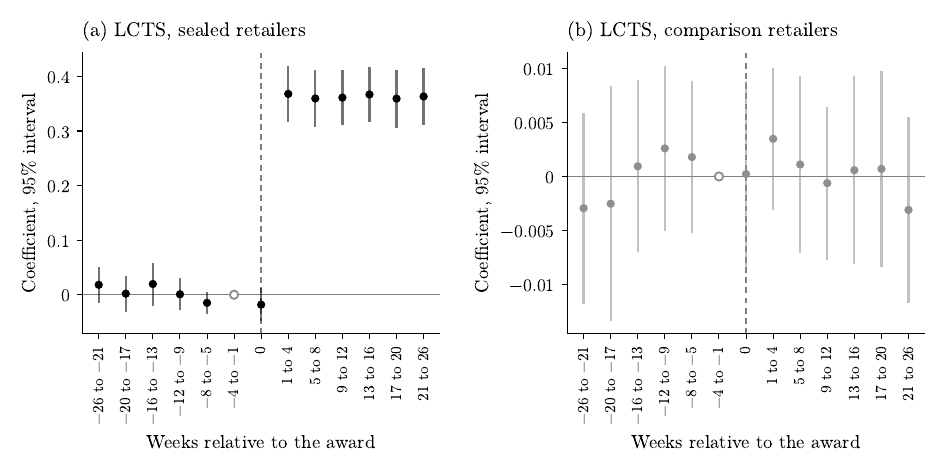}
\fignote{\tEst{} OLS coefficients of four-week bins for \texttt{lcts\_ijt} with 95 percent confidence intervals. The hollow marker is the reference bin. The level of the post-award coefficients in panel (a) is not identified (\unid); see \cref{tab:binned}. In panel (b) there is no seal, and the first post-award coefficient is \upN{} $+0.003$.}
\end{figure}

\begin{figure}[H]
\centering
\caption{Binned event studies for clicks and with a linear time trend}
\label{fig:trend}
\includegraphics[width=\textwidth]{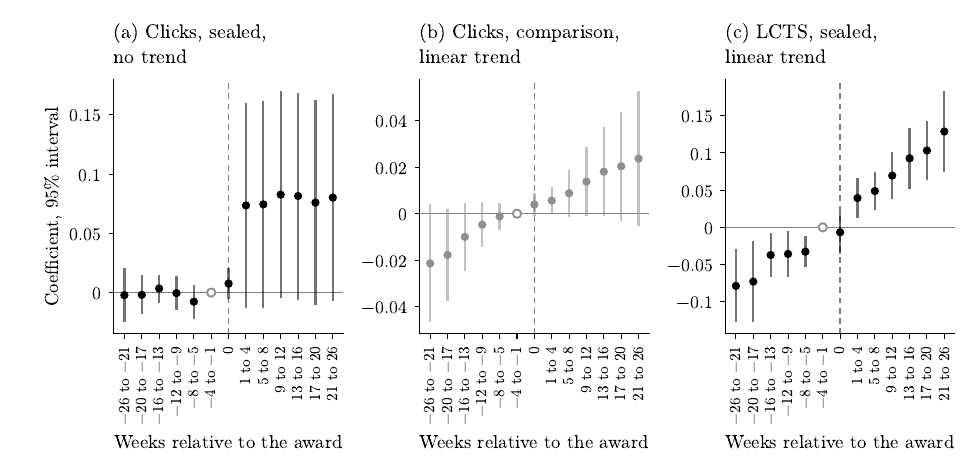}
\fignote{OLS coefficients of four-week bins for \texttt{clicks\_ijt} (a, b) and \texttt{lcts\_ijt} (c) with 95 percent confidence intervals. The hollow marker is the reference bin. Panel (b) shows the comparison group: the source paper presents this figure as an estimate for sealed retailers, but the image is identical to the file whose name ends in \texttt{\_control}. With a linear trend, coefficients rise steadily from the first to the last bin, before and after the award. Calendar time and time since the award are collinear for an e-tailer with one award, so this rise has no interpretation (\unid).}
\end{figure}

\begin{figure}[H]
\centering
\caption{Event-week coefficient plus seal coefficient, by certifier}
\label{fig:combined}
\includegraphics[width=\textwidth]{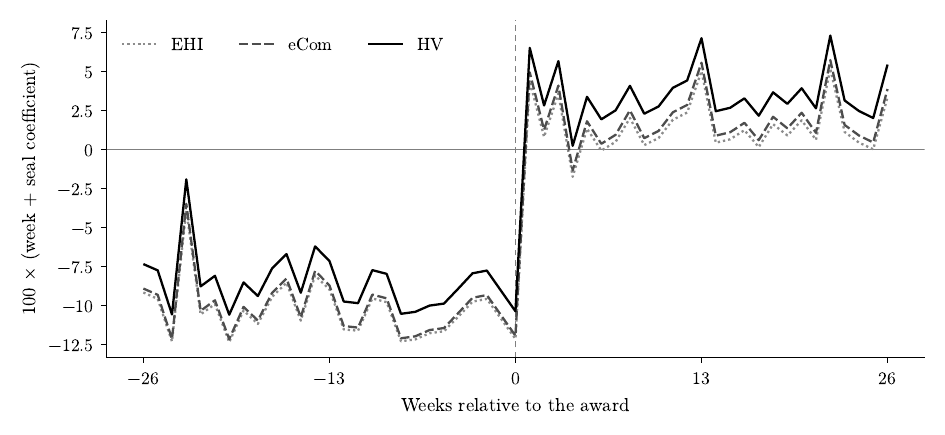}
\fignote{ Sums of two OLS coefficients, event week and seal, for \texttt{lcts\_ijt}; sealed retailers. The vertical axis shows coefficients multiplied by 100, which the original called a percentage change. The seal coefficient is added in all weeks, also before the award when no seal was active. The negative values before the award and the jump at week 1 are therefore artefacts. The identified part is the constant vertical distance between the lines: HV lies about 2 points above EHI and 1.6 points above eCom.}
\end{figure}

\begin{figure}[H]
\centering
\caption{The same estimates with simulated confidence bands}
\label{fig:facets}
\includegraphics[width=\textwidth]{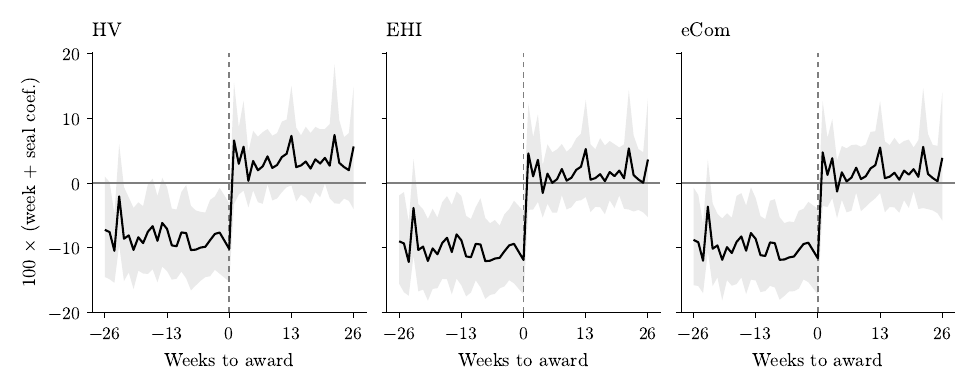}
\fignote{The lines are the estimated sums of \cref{fig:combined}. The bands are simulated: 1{,}000 draws from a multivariate normal distribution with the estimated coefficients and covariance matrix. The width of the bands corresponds to 95 percent intervals, whereas the archived script computes the 10th and 90th percentiles; the figure therefore comes from another version. The caveats of \cref{fig:combined} apply. The bands of the three certifiers overlap almost completely.}
\end{figure}

\begin{figure}[H]
\centering
\caption{Total weekly clicks of all sealed retailers around the award}
\label{fig:total}
\includegraphics[width=\textwidth]{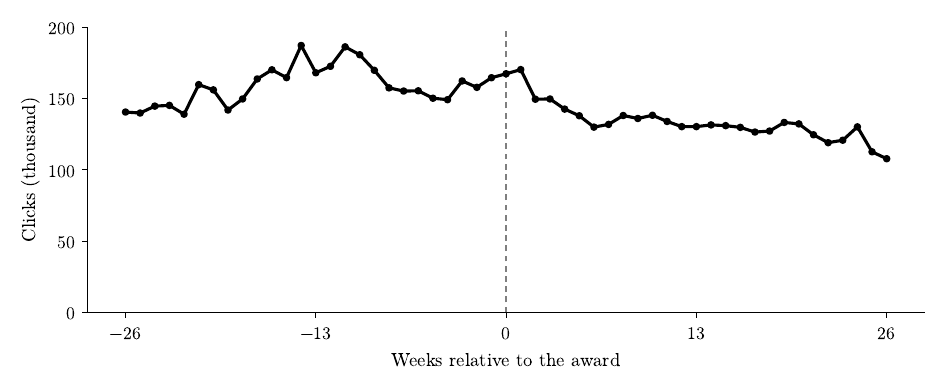}
\fignote{Unadjusted sum of clicks over all sealed retailers and all products, 2006 to 2023; no model is estimated. Clicks peak ten to fifteen weeks before the award, are slightly higher at the award and decline afterwards. The composition of retailers changes over the window.}
\end{figure}

\begin{figure}[H]
\centering
\caption{Time patterns in the 16 HV award groups}
\label{fig:hvevents}
\includegraphics[width=\textwidth]{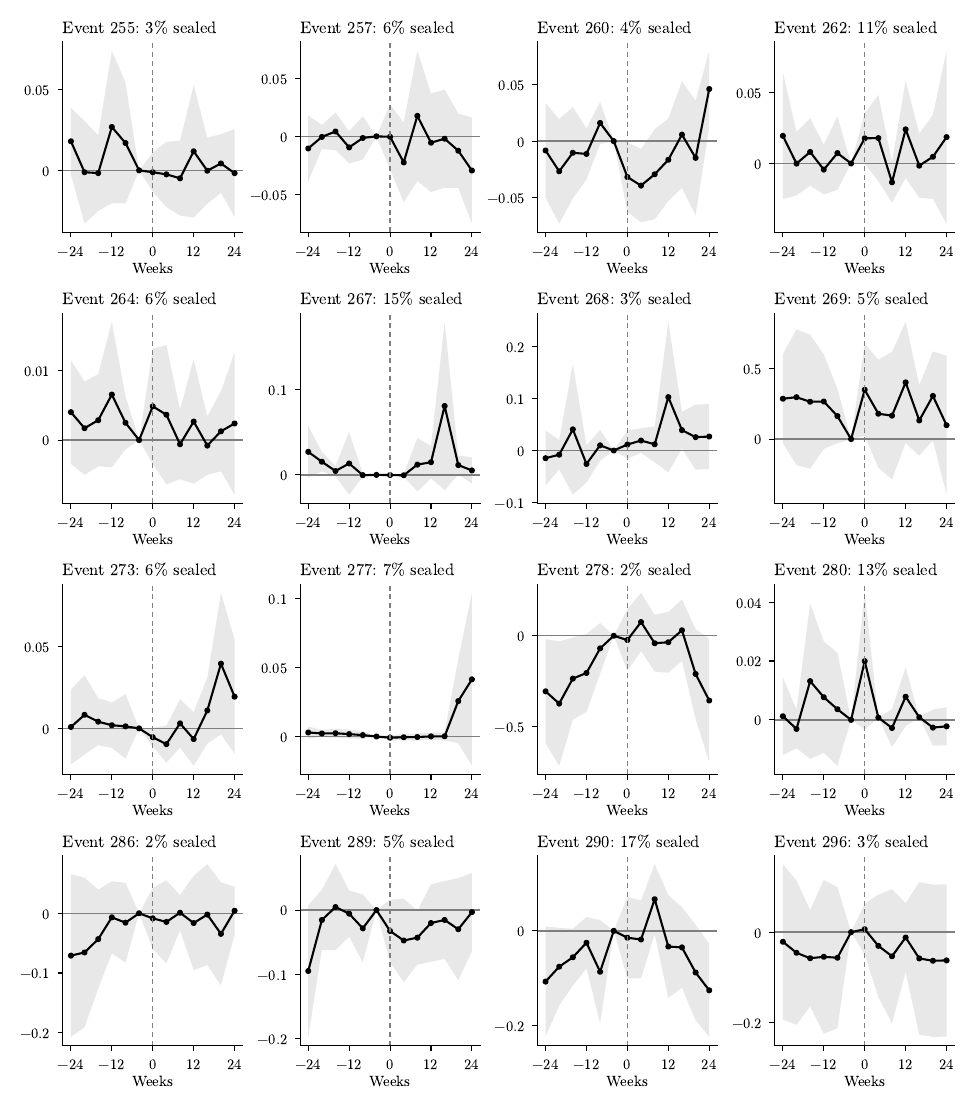}
\fignote{OLS coefficients of four-week bins for \texttt{lcts\_ijt} with 95 percent confidence intervals, one regression per HV award, relative to the bin of weeks $-4$ to $-1$. All HV awards are shown. Vertical scales differ. \emph{These coefficients are not seal effects.} The regressions pool the sealed e-tailer with all its competitors and contain no interaction with the seal; the panel titles give the share of observations of the sealed e-tailer. The panels show how demand in the whole product group moved around the award. \Cref{fig:eventarrows} shows the estimate for each award relative to competitors.}
\end{figure}

\clearpage
\section{E-tailer-Level Distributional Estimates by Window and Sample}
\label{app:windows}

The tables in this section reproduce the e-tailer-level estimates of the source for all windows and percentile samples. They illustrate how sensitive the results are. Estimates for the top percentiles rest on a few very large retailers.

{\scriptsize
\setlength{\tabcolsep}{5pt}
\begin{longtable}{llccr}
\caption{Retailer-level post-award estimates: unweighted, linear event-time trend}\label{tab:win1}\\
\toprule
Window & Sample & Post dummy (SE) & Event-week trend (SE) & $N$ \\
\midrule
\endfirsthead
\caption[]{Retailer-level post-award estimates (continued)}\\
\toprule
Window & Sample & Post dummy (SE) & Event-week trend (SE) & $N$ \\
\midrule
\endhead
\midrule\multicolumn{5}{r}{\textit{cont'd on next page}}\\
\endfoot
\bottomrule
\endlastfoot
$\pm1$ & Full Sample & $665.544^{**}$\,\upS $(297.517)$ & $-353.416^{*}$\,\dnN $(186.556)$ & 230 \\
 & 99\% without Top 0.5\% and Bottom 0.5\% & $603.791^{**}$\,\upS $(296.586)$ & $-289.647$\,\dnN $(179.020)$ & 226 \\
 & 98\% without Top 1\% and Bottom 1\% & $605.515^{**}$\,\upS $(299.095)$ & $-291.342$\,\dnN $(181.449)$ & 224 \\
 & Top 10\% without Top 1\% & $2505.382^{****}$\,\upS $(198.896)$ & $-501.276$\,\dnN $(1056.562)$ & 20 \\
 & Top 10\% & $2906.197^{****}$\,\upS $(311.730)$ & $-1174.493$\,\dnN $(1178.821)$ & 23 \\
 & Bottom 10\% & $10.000^{****}$\,\upS $(0.377)$ & $-7.600^{***}$\,\dnS $(1.931)$ & 23 \\
\addlinespace
$\pm2$ & Full Sample & $437.484^{**}$\,\upS $(216.850)$ & $-156.450^{*}$\,\dnN $(85.528)$ & 376 \\
 & 99\% without Top 0.5\% and Bottom 0.5\% & $338.252^{***}$\,\upS $(116.760)$ & $-107.400^{**}$\,\dnS $(40.917)$ & 372 \\
 & 98\% without Top 1\% and Bottom 1\% & $236.798^{**}$\,\upS $(109.387)$ & $-95.765^{**}$\,\dnS $(41.762)$ & 368 \\
 & Top 5\% without Top 1\% & $616.538$\,\upN $(2370.783)$ & $-16.876$\,\dnN $(159.564)$ & 15 \\
 & Top 10\% without Top 1\% & $2734.926^{**}$\,\upS $(811.028)$ & $-952.770^{**}$\,\dnS $(264.514)$ & 34 \\
 & Top 10\% & $4562.232^{**}$\,\upS $(1615.829)$ & $-1501.784^{**}$\,\dnS $(596.729)$ & 38 \\
 & Bottom 10\% & $2.231$\,\upN $(2.025)$ & $-1.662^{**}$\,\dnS $(0.700)$ & 39 \\
\addlinespace
$\pm3$ & Full Sample & $277.633^{**}$\,\upS $(134.682)$ & $-68.184$\,\dnN $(61.744)$ & 525 \\
 & 99\% without Top 0.5\% and Bottom 0.5\% & $200.876^{**}$\,\upS $(93.019)$ & $-28.277$\,\dnN $(48.661)$ & 519 \\
 & 98\% without Top 1\% and Bottom 1\% & $138.339$\,\upN $(91.042)$ & $-16.324$\,\dnN $(53.137)$ & 513 \\
 & Top 5\% without Top 1\% & $1600.165$\,\upN $(2417.379)$ & $-243.106$\,\dnN $(401.861)$ & 21 \\
 & Top 10\% without Top 1\% & $1614.900^{*}$\,\upN $(830.630)$ & $-192.177$\,\dnN $(639.865)$ & 47 \\
 & Top 10\% & $2874.937^{****}$\,\upS $(410.731)$ & $-672.068$\,\dnN $(601.681)$ & 53 \\
 & Bottom 10\% & $-1.764$\,\dnN $(3.181)$ & $-0.198$\,\dnN $(0.697)$ & 54 \\
\addlinespace
$\pm4$ & Full Sample & $251.602^{**}$\,\upS $(109.783)$ & $-55.889$\,\dnN $(47.695)$ & 679 \\
 & 99\% without Top 0.5\% and Bottom 0.5\% & $210.563^{**}$\,\upS $(98.498)$ & $-29.574$\,\dnN $(44.175)$ & 672 \\
 & 98\% without Top 1\% and Bottom 1\% & $170.937$\,\upN $(111.331)$ & $-31.976$\,\dnN $(48.541)$ & 666 \\
 & Top 5\% without Top 1\% & $2029.855$\,\upN $(1579.849)$ & $-419.690$\,\dnN $(213.493)$ & 27 \\
 & Top 10\% without Top 1\% & $1802.131$\,\upN $(2043.997)$ & $-313.270$\,\dnN $(252.632)$ & 61 \\
 & Top 10\% & $2463.501^{*}$\,\upN $(1012.695)$ & $-520.757^{*}$\,\dnN $(236.211)$ & 68 \\
 & Bottom 10\% & $-3.451$\,\dnN $(2.945)$ & $0.603$\,\upN $(0.692)$ & 76 \\
\addlinespace
$\pm5$ & Full Sample & $230.490^{****}$\,\upS $(60.469)$ & $-47.570^{*}$\,\dnN $(25.089)$ & 830 \\
 & 99\% without Top 0.5\% and Bottom 0.5\% & $214.290^{***}$\,\upS $(66.541)$ & $-29.615$\,\dnN $(25.792)$ & 821 \\
 & 98\% without Top 1\% and Bottom 1\% & $185.378^{**}$\,\upS $(76.520)$ & $-33.275$\,\dnN $(26.346)$ & 814 \\
 & Top 5\% without Top 1\% & $572.574$\,\upN $(2383.599)$ & $38.680$\,\upN $(145.889)$ & 33 \\
 & Top 10\% without Top 1\% & $1903.439$\,\upN $(2306.422)$ & $-298.161^{**}$\,\dnS $(115.520)$ & 74 \\
 & Top 10\% & $2204.993$\,\upN $(1490.378)$ & $-415.660^{***}$\,\dnS $(86.221)$ & 83 \\
 & Bottom 10\% & $-3.736$\,\dnN $(3.269)$ & $0.620$\,\upN $(0.418)$ & 83 \\
\addlinespace
$\pm8$ & Full Sample & $117.804^{****}$\,\upS $(33.646)$ & $-24.064$\,\dnN $(25.673)$ & 1{,}284 \\
 & 99\% without Top 0.5\% and Bottom 0.5\% & $143.303^{***}$\,\upS $(46.777)$ & $-16.098$\,\dnN $(22.920)$ & 1{,}277 \\
 & 98\% without Top 1\% and Bottom 1\% & $72.298$\,\upN $(72.503)$ & $-11.257$\,\dnN $(25.772)$ & 1{,}263 \\
 & Top 5\% without Top 1\% & $-897.137$\,\dnN $(1727.714)$ & $188.993$\,\upN $(482.051)$ & 52 \\
 & Top 10\% without Top 1\% & $619.760$\,\upN $(2132.845)$ & $-41.770$\,\dnN $(184.338)$ & 116 \\
 & Top 10\% & $906.699$\,\upN $(1684.780)$ & $-148.698$\,\dnN $(157.467)$ & 129 \\
 & Bottom 10\% & $-0.865$\,\dnN $(2.473)$ & $0.064$\,\upN $(0.200)$ & 130 \\
\addlinespace
$\pm10$ & Full Sample & $135.043^{*}$\,\upN $(79.514)$ & $-27.408$\,\dnN $(24.990)$ & 1{,}586 \\
 & 99\% without Top 0.5\% and Bottom 0.5\% & $141.989$\,\upN $(103.523)$ & $-17.875$\,\dnN $(12.898)$ & 1{,}578 \\
 & 98\% without Top 1\% and Bottom 1\% & $48.787$\,\upN $(117.328)$ & $-7.913$\,\dnN $(12.900)$ & 1{,}560 \\
 & Top 5\% without Top 1\% & $3.451$\,\upN $(2737.307)$ & $12.235$\,\upN $(220.525)$ & 64 \\
 & Top 10\% without Top 1\% & $1053.261$\,\upN $(3576.106)$ & $-111.888$\,\dnN $(147.865)$ & 143 \\
 & Top 10\% & $1694.174$\,\upN $(2342.091)$ & $-273.017$\,\dnN $(153.502)$ & 159 \\
 & Bottom 10\% & $-0.607$\,\dnN $(2.218)$ & $0.038$\,\upN $(0.174)$ & 162 \\
\addlinespace
$\pm12$ & Full Sample & $116.255$\,\upN $(79.900)$ & $-25.293$\,\dnN $(25.350)$ & 1{,}882 \\
 & 99\% without Top 0.5\% and Bottom 0.5\% & $142.368$\,\upN $(116.999)$ & $-17.451$\,\dnN $(11.471)$ & 1{,}872 \\
 & 98\% without Top 1\% and Bottom 1\% & $56.541$\,\upN $(100.991)$ & $-8.976$\,\dnN $(11.253)$ & 1{,}852 \\
 & Top 5\% without Top 1\% & $272.854$\,\upN $(3156.129)$ & $-23.632$\,\dnN $(253.262)$ & 76 \\
 & Top 10\% without Top 1\% & $1047.497$\,\upN $(3334.693)$ & $-104.469$\,\dnN $(132.341)$ & 170 \\
 & Top 10\% & $1530.855$\,\upN $(2458.296)$ & $-248.108$\,\dnN $(176.816)$ & 189 \\
 & Bottom 10\% & $-0.705$\,\dnN $(2.372)$ & $0.059$\,\upN $(0.164)$ & 189 \\
\end{longtable}
\vspace{-1.2em}\noindent\footnotesize\textit{Notes:} OLS coefficients in clicks per retailer and week. \effkeyplain The outcome is a retailer's total weekly clicks; retailer fixed effects throughout; HC1 standard errors. Percentile samples are defined on the click distribution. The rows the source labels ``6 weeks'' are shown as $\pm5$ because their sample size matches the $\pm5$-week window. Stars: $^{****}p<0.001$, $^{***}p<0.01$, $^{**}p<0.05$, $^{*}p<0.10$.\par}

\tababbrfor{tab:win1}

{\scriptsize
\setlength{\tabcolsep}{5pt}
\begin{longtable}{llccr}
\caption{Retailer-level post-award estimates: Gaussian weights by sample percentile}\label{tab:win5}\\
\toprule
Window & Sample & Post dummy (SE) & Event-week trend (SE) & $N$ \\
\midrule
\endfirsthead
\caption[]{Retailer-level post-award estimates (continued)}\\
\toprule
Window & Sample & Post dummy (SE) & Event-week trend (SE) & $N$ \\
\midrule
\endhead
\midrule\multicolumn{5}{r}{\textit{continued on next page}}\\
\endfoot
\bottomrule
\endlastfoot
$\pm2$ & Full Sample & $445.021^{**}$\,\upS $(219.238)$ & $-159.820^{*}$\,\dnN $(86.871)$ & 376 \\
 & 99\% without Top 0.5\% and Bottom 0.5\% & $344.575^{***}$\,\upS $(118.692)$ & $-109.386^{**}$\,\dnS $(41.527)$ & 372 \\
 & 98\% without Top 1\% and Bottom 1\% & $246.583^{**}$\,\upS $(113.018)$ & $-99.338^{**}$\,\dnS $(42.906)$ & 368 \\
 & Top 5\% without Top 1\% & $649.559$\,\upN $(2587.097)$ & $-28.725$\,\dnN $(174.960)$ & 15 \\
 & Top 10\% without Top 1\% & $2753.180^{**}$\,\upS $(852.886)$ & $-956.009^{**}$\,\dnS $(267.560)$ & 34 \\
 & Top 10\% & $4556.573^{**}$\,\upS $(1645.926)$ & $-1503.058^{*}$\,\dnN $(614.290)$ & 38 \\
 & Top 30\% & $1606.469^{**}$\,\upS $(606.631)$ & $-607.549^{**}$\,\dnS $(255.358)$ & 113 \\
 & Top 40\% & $1320.374^{**}$\,\upS $(498.980)$ & $-466.775^{**}$\,\dnS $(204.961)$ & 151 \\
 & Mid 10\% & $9.129$\,\upN $(30.648)$ & $1.678$\,\upN $(11.469)$ & 38 \\
 & Mid 50\% & $-4.137$\,\dnN $(37.358)$ & $17.020^{**}$\,\upS $(7.564)$ & 190 \\
 & Bottom 40\% & $-2.114$\,\dnN $(12.238)$ & $-1.657$\,\dnN $(3.526)$ & 151 \\
 & Bottom 30\% & $-5.702$\,\dnN $(4.020)$ & $1.747$\,\upN $(1.638)$ & 113 \\
 & Bottom 20\% & $-0.672$\,\dnN $(6.155)$ & $0.172$\,\upN $(1.931)$ & 77 \\
 & Bottom 10\% & $2.323$\,\upN $(2.045)$ & $-1.701^{**}$\,\dnS $(0.709)$ & 39 \\
\addlinespace
$\pm4$ & Full Sample & $259.343^{**}$\,\upS $(107.796)$ & $-58.676$\,\dnN $(44.870)$ & 679 \\
 & 99\% without Top 0.5\% and Bottom 0.5\% & $214.571^{**}$\,\upS $(92.666)$ & $-30.993$\,\dnN $(39.634)$ & 672 \\
 & 98\% without Top 1\% and Bottom 1\% & $173.497$\,\upN $(104.443)$ & $-33.386$\,\dnN $(43.724)$ & 666 \\
 & Top 5\% without Top 1\% & $2071.361$\,\upN $(1700.541)$ & $-432.082$\,\dnN $(223.525)$ & 27 \\
 & Top 10\% without Top 1\% & $1835.304$\,\upN $(1964.177)$ & $-325.198$\,\dnN $(277.920)$ & 61 \\
 & Top 10\% & $2551.161^{**}$\,\upS $(925.999)$ & $-546.254^{*}$\,\dnN $(259.133)$ & 68 \\
 & Top 30\% & $898.912^{***}$\,\upS $(305.136)$ & $-201.056$\,\dnN $(142.594)$ & 204 \\
 & Top 40\% & $786.130^{***}$\,\upS $(241.951)$ & $-169.177$\,\dnN $(109.645)$ & 272 \\
 & Mid 10\% & $29.024^{****}$\,\upS $(6.696)$ & $-6.974^{**}$\,\dnS $(2.536)$ & 67 \\
 & Mid 50\% & $49.031$\,\upN $(31.398)$ & $-9.351$\,\dnN $(6.703)$ & 339 \\
 & Bottom 40\% & $-6.080$\,\dnN $(8.933)$ & $-0.645$\,\dnN $(2.205)$ & 272 \\
 & Bottom 30\% & $-3.832$\,\dnN $(5.683)$ & $0.717$\,\upN $(1.497)$ & 204 \\
 & Bottom 20\% & $-0.379$\,\dnN $(5.370)$ & $-0.111$\,\dnN $(1.091)$ & 137 \\
 & Bottom 10\% & $-3.017$\,\dnN $(2.818)$ & $0.421$\,\upN $(0.662)$ & 76 \\
\addlinespace
$\pm5$ & Full Sample & $237.163^{****}$\,\upS $(63.173)$ & $-49.873^{**}$\,\dnS $(24.734)$ & 830 \\
 & 99\% without Top 0.5\% and Bottom 0.5\% & $214.504^{***}$\,\upS $(65.358)$ & $-29.814$\,\dnN $(23.781)$ & 821 \\
 & 98\% without Top 1\% and Bottom 1\% & $181.968^{**}$\,\upS $(75.944)$ & $-33.447$\,\dnN $(24.618)$ & 814 \\
 & Top 5\% without Top 1\% & $730.251$\,\upN $(2360.794)$ & $-13.919$\,\dnN $(119.594)$ & 33 \\
 & Top 10\% without Top 1\% & $1898.218$\,\upN $(2299.605)$ & $-305.968^{*}$\,\dnN $(133.685)$ & 74 \\
 & Top 10\% & $2308.470$\,\upN $(1371.547)$ & $-445.061^{***}$\,\dnS $(116.915)$ & 83 \\
 & Top 30\% & $827.178^{****}$\,\upS $(148.376)$ & $-171.493^{**}$\,\dnS $(71.486)$ & 249 \\
 & Top 40\% & $705.154^{****}$\,\upS $(108.333)$ & $-141.872^{**}$\,\dnS $(58.334)$ & 333 \\
 & Mid 10\% & $33.051^{**}$\,\upS $(12.316)$ & $-6.442^{*}$\,\dnN $(3.413)$ & 83 \\
 & Mid 50\% & $20.592$\,\upN $(21.967)$ & $-1.804$\,\dnN $(3.647)$ & 415 \\
 & Bottom 40\% & $-9.458$\,\dnN $(6.420)$ & $0.649$\,\upN $(0.769)$ & 332 \\
 & Bottom 30\% & $-5.767$\,\dnN $(3.914)$ & $1.360^{**}$\,\upS $(0.617)$ & 249 \\
 & Bottom 20\% & $-2.150$\,\dnN $(4.703)$ & $0.411$\,\upN $(0.617)$ & 166 \\
 & Bottom 10\% & $-3.558$\,\dnN $(3.176)$ & $0.529$\,\upN $(0.408)$ & 83 \\
\addlinespace
$\pm12$ & Full Sample & $153.646^{*}$\,\upN $(86.621)$ & $-30.423$\,\dnN $(21.096)$ & 1{,}882 \\
 & 99\% without Top 0.5\% and Bottom 0.5\% & $172.129$\,\upN $(117.782)$ & $-21.797$\,\dnN $(13.544)$ & 1{,}872 \\
 & 98\% without Top 1\% and Bottom 1\% & $88.971$\,\upN $(127.909)$ & $-13.400$\,\dnN $(15.420)$ & 1{,}852 \\
 & Top 5\% without Top 1\% & $-143.227$\,\dnN $(3784.100)$ & $41.085$\,\upN $(291.592)$ & 76 \\
 & Top 10\% without Top 1\% & $968.721$\,\upN $(4400.437)$ & $-101.015$\,\dnN $(123.418)$ & 170 \\
 & Top 10\% & $1462.179$\,\upN $(3027.669)$ & $-249.688^{**}$\,\dnS $(81.081)$ & 189 \\
 & Top 30\% & $502.609$\,\upN $(363.933)$ & $-88.020^{*}$\,\dnN $(47.093)$ & 565 \\
 & Top 40\% & $412.476^{*}$\,\upN $(205.832)$ & $-69.054^{*}$\,\dnN $(38.262)$ & 753 \\
 & Mid 10\% & $15.125^{*}$\,\upN $(7.820)$ & $-2.709^{**}$\,\dnS $(1.181)$ & 189 \\
 & Mid 50\% & $21.157$\,\upN $(34.684)$ & $-2.418$\,\dnN $(2.707)$ & 941 \\
 & Bottom 40\% & $-9.007$\,\dnN $(10.658)$ & $0.558$\,\upN $(0.361)$ & 754 \\
 & Bottom 30\% & $-2.786$\,\dnN $(4.458)$ & $0.375$\,\upN $(0.284)$ & 571 \\
 & Bottom 20\% & $0.667$\,\upN $(5.085)$ & $-0.052$\,\dnN $(0.366)$ & 381 \\
 & Bottom 10\% & $-0.755$\,\dnN $(4.079)$ & $0.029$\,\upN $(0.286)$ & 189 \\
\end{longtable}
\vspace{-1.2em}\noindent\footnotesize\textit{Notes:} OLS coefficients in clicks per retailer and week. \effkeyplain The outcome is a retailer's total weekly clicks; retailer fixed effects throughout; HC1 standard errors. Percentile samples are defined on the click distribution. The rows the source labels ``6 weeks'' are shown as $\pm5$ because their sample size matches the $\pm5$-week window. Weights $w_t=\exp(-t^2/(2\cdot5^2))$. Stars: $^{****}p<0.001$, $^{***}p<0.01$, $^{**}p<0.05$, $^{*}p<0.10$.\par}

\tababbrfor{tab:win5}

{\scriptsize
\setlength{\tabcolsep}{5pt}
\begin{longtable}{llccr}
\caption{Retailer-level post-award estimates: linear trend and calendar-week fixed effects}\label{tab:win6}\\
\toprule
Window & Sample & Post dummy (SE) & Event-week trend (SE) & $N$ \\
\midrule
\endfirsthead
\caption[]{Retailer-level post-award estimates (continued)}\\
\toprule
Window & Sample & Post dummy (SE) & Event-week trend (SE) & $N$ \\
\midrule
\endhead
\midrule\multicolumn{5}{r}{\textit{cont'd on next page}}\\
\endfoot
\bottomrule
\endlastfoot
$\pm4$ & Full Sample & $-83.623$\,\dnN $(101.408)$ & $-20.283$\,\dnN $(16.033)$ & 679 \\
 & 99\% without Top 0.5\% and Bottom 0.5\% & $-335.817^{****}$\,\dnS $(93.185)$ & $18.704$\,\upN $(14.643)$ & 672 \\
 & 98\% without Top 1\% and Bottom 1\% & $-295.963^{****}$\,\dnS $(68.826)$ & $12.355$\,\upN $(10.765)$ & 666 \\
\addlinespace
$\pm5$ & Full Sample & $109.709$\,\upN $(86.357)$ & $-29.350^{**}$\,\dnS $(11.714)$ & 830 \\
 & 99\% without Top 0.5\% and Bottom 0.5\% & $15.154$\,\upN $(81.459)$ & $-17.378$\,\dnN $(11.039)$ & 821 \\
 & 98\% without Top 1\% and Bottom 1\% & $40.464$\,\upN $(58.163)$ & $-20.785^{**}$\,\dnS $(7.956)$ & 814 \\
\addlinespace
$\pm8$ & Full Sample & $88.933^{***}$\,\upS $(27.452)$ & $-32.232^{****}$\,\dnS $(2.985)$ & 1{,}284 \\
 & 99\% without Top 0.5\% and Bottom 0.5\% & $88.135^{***}$\,\upS $(27.548)$ & $-32.158^{****}$\,\dnS $(3.355)$ & 1{,}277 \\
 & 98\% without Top 1\% and Bottom 1\% & $34.182$\,\upN $(32.982)$ & $-27.203^{****}$\,\dnS $(4.159)$ & 1{,}263 \\
 & Mid 50\% & $20.491^{***}$\,\upS $(7.573)$ & $-7.919^{****}$\,\dnS $(0.742)$ & 642 \\
\addlinespace
$\pm10$ & Full Sample & $155.531^{***}$\,\upS $(53.117)$ & $-36.625^{****}$\,\dnS $(3.572)$ & 1{,}586 \\
 & 99\% without Top 0.5\% and Bottom 0.5\% & $50.899^{***}$\,\upS $(18.409)$ & $-29.052^{****}$\,\dnS $(1.258)$ & 1{,}578 \\
 & 98\% without Top 1\% and Bottom 1\% & $20.036$\,\upN $(20.905)$ & $-27.146^{****}$\,\dnS $(1.518)$ & 1{,}560 \\
 & Top 40\% & $662.861^{**}$\,\upS $(248.297)$ & $-63.819^{****}$\,\dnS $(16.575)$ & 637 \\
 & Mid 50\% & $21.654^{**}$\,\upS $(8.535)$ & $-5.775^{****}$\,\dnS $(0.732)$ & 793 \\
\addlinespace
$\pm12$ & Full Sample & $135.930^{**}$\,\upS $(63.699)$ & $-27.896^{****}$\,\dnS $(3.425)$ & 1{,}882 \\
 & 99\% without Top 0.5\% and Bottom 0.5\% & $42.669^{*}$\,\upN $(24.942)$ & $-22.155^{****}$\,\dnS $(1.611)$ & 1{,}872 \\
 & 98\% without Top 1\% and Bottom 1\% & $-7.010$\,\dnN $(21.659)$ & $-19.209^{****}$\,\dnS $(1.802)$ & 1{,}852 \\
 & Top 30\% & $-12.919$\,\dnN $(150.178)$ & $25.350^{****}$\,\upS $(5.226)$ & 565 \\
 & Top 40\% & $387.683^{**}$\,\upS $(153.704)$ & $-37.268^{****}$\,\dnS $(8.320)$ & 753 \\
 & Mid 50\% & $14.393$\,\upN $(10.710)$ & $-5.621^{****}$\,\dnS $(0.973)$ & 941 \\
\addlinespace
$\pm16$ & Full Sample & $63.759$\,\upN $(49.788)$ & $-15.953^{****}$\,\dnS $(2.436)$ & 2{,}484 \\
 & 99\% without Top 0.5\% and Bottom 0.5\% & $132.620^{*}$\,\upN $(71.996)$ & $-19.106^{****}$\,\dnS $(3.514)$ & 2{,}471 \\
 & 98\% without Top 1\% and Bottom 1\% & $55.340$\,\upN $(68.132)$ & $-16.130^{****}$\,\dnS $(3.621)$ & 2{,}445 \\
 & Top 30\% & $-213.778^{****}$\,\dnS $(29.210)$ & $27.146^{****}$\,\upS $(1.419)$ & 745 \\
 & Top 40\% & $31.763$\,\upN $(57.287)$ & $5.016^{**}$\,\upS $(2.399)$ & 994 \\
 & Mid 50\% & $2.171$\,\upN $(25.327)$ & $-4.080$\,\dnN $(3.781)$ & 1{,}247 \\
\addlinespace
$\pm26$ & Full Sample & $-88.675$\,\dnN $(171.894)$ & $8.214$\,\upN $(6.694)$ & 3{,}994 \\
 & 99\% without Top 0.5\% and Bottom 0.5\% & $43.235$\,\upN $(123.736)$ & $6.136$\,\upN $(6.399)$ & 3{,}974 \\
 & 98\% without Top 1\% and Bottom 1\% & $20.222$\,\upN $(122.787)$ & $6.236$\,\upN $(6.923)$ & 3{,}926 \\
 & Top 5\% without Top 1\% & $1697.647^{****}$\,\upS $(20.843)$ & $-40.344^{****}$\,\dnS $(0.430)$ & 160 \\
 & Top 10\% without Top 1\% & $-79.677^{****}$\,\dnS $(0.187)$ & $2.337^{****}$\,\upS $(0.006)$ & 360 \\
 & Top 10\% & $-79.677^{****}$\,\dnS $(0.096)$ & $2.337^{****}$\,\upS $(0.003)$ & 400 \\
 & Top 30\% & $-968.646^{**}$\,\dnS $(354.477)$ & $39.294^{****}$\,\upS $(10.123)$ & 1{,}198 \\
 & Top 40\% & $-418.669^{*}$\,\dnN $(231.302)$ & $37.415^{****}$\,\upS $(6.362)$ & 1{,}598 \\
 & Mid 50\% & $-11.832$\,\dnN $(39.802)$ & $-0.528$\,\dnN $(1.052)$ & 1{,}999 \\
 & Bottom 40\% & $-7.460$\,\dnN $(5.969)$ & $0.543^{***}$\,\upS $(0.184)$ & 1{,}604 \\
 & Bottom 30\% & $-6.264^{****}$\,\dnS $(1.475)$ & $0.067$\,\upN $(0.042)$ & 1{,}198 \\
 & Bottom 20\% & $-2.759$\,\dnN $(1.964)$ & $-0.104^{*}$\,\dnN $(0.059)$ & 800 \\
 & Bottom 10\% & $-1.211$\,\dnN $(0.733)$ & $0.043$\,\upN $(0.026)$ & 407 \\
\end{longtable}
\vspace{-1.2em}\noindent\footnotesize\textit{Notes:} OLS coefficients in clicks per retailer and week.\effkeyplain The outcome is a retailer's total weekly clicks; retailer fixed effects throughout; HC1 standard errors. Percentile samples are defined on the click distribution. The rows the source labels ``6 weeks'' are shown as $\pm5$ because their sample size matches the $\pm5$-week window. 2 source rows with degenerate standard errors (reported as zero, below 0.005, or above $10^4$) are omitted because the coefficient is not identified in these cells. Stars: $^{****}p<0.001$, $^{***}p<0.01$, $^{**}p<0.05$, $^{*}p<0.10$.\par}

\tababbrfor{tab:win6}

{\scriptsize
\setlength{\tabcolsep}{5pt}
\begin{longtable}{llcr}
\caption{Retailer-level post-award estimates: calendar-week fixed effects}\label{tab:win7}\\
\toprule
Window & Sample & Post dummy (SE) & $N$ \\
\midrule
\endfirsthead
\caption[]{Retailer-level post-award estimates (cont'd)}\\
\toprule
Window & Sample & Post dummy (SE) & $N$ \\
\midrule
\endhead
\midrule\multicolumn{4}{r}{\textit{cont'd on next page}}\\
\endfoot
\bottomrule
\endlastfoot
$\pm1$ & Full Sample & $3218.543^{****}$\,\upS $(849.898)$ & 230 \\
 & 99\% without Top 0.5\% and Bottom 0.5\% & $3218.543^{****}$\,\upS $(818.282)$ & 226 \\
 & 98\% without Top 1\% and Bottom 1\% & $3218.543^{****}$\,\upS $(818.583)$ & 224 \\
\addlinespace
$\pm2$ & Full Sample & $796.597^{***}$\,\upS $(293.617)$ & 376 \\
 & 99\% without Top 0.5\% and Bottom 0.5\% & $99.317$\,\upN $(119.316)$ & 372 \\
 & 98\% without Top 1\% and Bottom 1\% & $-135.938$\,\dnN $(298.462)$ & 368 \\
 & Top 30\% & $-123.350$\,\dnN $(457.686)$ & 113 \\
 & Top 40\% & $513.356^{*}$\,\upN $(280.279)$ & 151 \\
 & Mid 50\% & $68.331^{****}$\,\upS $(3.173)$ & 190 \\
 & Bottom 40\% & $-3.678^{****}$\,\dnS $(0.672)$ & 151 \\
 & Bottom 30\% & $-3.678^{*}$\,\dnN $(1.970)$ & 113 \\
\addlinespace
$\pm3$ & Full Sample & $162.076$\,\upN $(242.103)$ & 525 \\
 & 99\% without Top 0.5\% and Bottom 0.5\% & $-175.355$\,\dnN $(145.151)$ & 519 \\
 & 98\% without Top 1\% and Bottom 1\% & $-253.998^{****}$\,\dnS $(72.351)$ & 513 \\
 & Top 30\% & $-837.723$\,\dnN $(720.458)$ & 158 \\
 & Top 40\% & $758.124^{****}$\,\upS $(197.794)$ & 211 \\
 & Mid 50\% & $5.497$\,\upN $(5.965)$ & 264 \\
 & Bottom 40\% & $-5.335^{****}$\,\dnS $(1.042)$ & 210 \\
 & Bottom 30\% & $-3.809^{*}$\,\dnN $(2.010)$ & 158 \\
\addlinespace
$\pm4$ & Full Sample & $-116.479^{**}$\,\dnS $(57.817)$ & 679 \\
 & 99\% without Top 0.5\% and Bottom 0.5\% & $-305.305^{****}$\,\dnS $(52.555)$ & 672 \\
 & 98\% without Top 1\% and Bottom 1\% & $-275.368^{****}$\,\dnS $(38.240)$ & 666 \\
 & Top 30\% & $-610.651$\,\dnN $(521.179)$ & 204 \\
 & Top 40\% & $419.361^{***}$\,\upS $(130.018)$ & 272 \\
 & Mid 50\% & $33.874^{***}$\,\upS $(11.032)$ & 339 \\
 & Bottom 40\% & $4.357^{**}$\,\upS $(1.836)$ & 272 \\
 & Bottom 30\% & $3.036$\,\upN $(2.198)$ & 204 \\
 & Bottom 20\% & $-9.375^{*}$\,\dnN $(4.938)$ & 137 \\
\addlinespace
$\pm5$ & Full Sample & $41.417$\,\upN $(49.218)$ & 830 \\
 & 99\% without Top 0.5\% and Bottom 0.5\% & $-25.143$\,\dnN $(45.548)$ & 821 \\
 & 98\% without Top 1\% and Bottom 1\% & $-8.224$\,\dnN $(35.195)$ & 814 \\
 & Top 30\% & $-810.290^{**}$\,\dnS $(384.684)$ & 249 \\
 & Top 40\% & $340.304^{***}$\,\upS $(95.798)$ & 333 \\
 & Mid 50\% & $-23.039^{**}$\,\dnS $(9.494)$ & 415 \\
 & Bottom 40\% & $1.309$\,\upN $(1.781)$ & 332 \\
 & Bottom 30\% & $0.653$\,\upN $(1.716)$ & 249 \\
 & Bottom 20\% & $-3.858$\,\dnN $(4.749)$ & 166 \\
\addlinespace
$\pm8$ & Full Sample & $-4.075$\,\dnN $(28.915)$ & 1{,}284 \\
 & 99\% without Top 0.5\% and Bottom 0.5\% & $-5.382$\,\dnN $(30.499)$ & 1{,}277 \\
 & 98\% without Top 1\% and Bottom 1\% & $-45.732$\,\dnN $(33.389)$ & 1{,}263 \\
 & Top 30\% & $1483.854^{***}$\,\upS $(453.464)$ & 385 \\
 & Top 40\% & $1057.573^{****}$\,\upS $(271.733)$ & 516 \\
 & Mid 10\% & $57.920^{****}$\,\upS $(0.320)$ & 129 \\
 & Mid 50\% & $10.379$\,\upN $(6.903)$ & 642 \\
 & Bottom 40\% & $-5.946^{**}$\,\dnS $(2.757)$ & 514 \\
 & Bottom 30\% & $-7.404^{****}$\,\dnS $(1.487)$ & 385 \\
 & Bottom 20\% & $-2.841^{***}$\,\dnS $(0.827)$ & 257 \\
 & Bottom 10\% & $-19.080^{****}$\,\dnS $(1.184)$ & 130 \\
\addlinespace
$\pm12$ & Full Sample & $39.291$\,\upN $(72.160)$ & 1{,}882 \\
 & 99\% without Top 0.5\% and Bottom 0.5\% & $-34.850$\,\dnN $(41.479)$ & 1{,}872 \\
 & 98\% without Top 1\% and Bottom 1\% & $-74.772^{*}$\,\dnN $(37.915)$ & 1{,}852 \\
 & Top 30\% & $24.921$\,\upN $(133.033)$ & 565 \\
 & Top 40\% & $213.563^{*}$\,\upN $(124.108)$ & 753 \\
 & Mid 10\% & $41.271^{****}$\,\upS $(0.860)$ & 189 \\
 & Mid 50\% & $9.659$\,\upN $(10.264)$ & 941 \\
 & Bottom 40\% & $-9.122$\,\dnN $(7.488)$ & 754 \\
 & Bottom 30\% & $-6.431^{****}$\,\dnS $(1.374)$ & 571 \\
 & Bottom 20\% & $-1.189$\,\dnN $(1.731)$ & 381 \\
 & Bottom 10\% & $-1.682^{****}$\,\dnS $(0.290)$ & 189 \\
\addlinespace
$\pm16$ & Full Sample & $10.409$\,\upN $(57.771)$ & 2{,}484 \\
 & 99\% without Top 0.5\% and Bottom 0.5\% & $68.335$\,\upN $(87.010)$ & 2{,}471 \\
 & 98\% without Top 1\% and Bottom 1\% & $0.852$\,\upN $(84.667)$ & 2{,}445 \\
 & Top 10\% without Top 1\% & $-236.730^{****}$\,\dnS $(5.256)$ & 224 \\
 & Top 10\% & $-236.730^{****}$\,\dnS $(2.001)$ & 249 \\
 & Top 30\% & $-38.581^{**}$\,\dnS $(17.622)$ & 745 \\
 & Top 40\% & $63.574^{*}$\,\upN $(32.269)$ & 994 \\
 & Mid 10\% & $50.792^{****}$\,\upS $(3.871)$ & 248 \\
 & Mid 50\% & $-0.756$\,\dnN $(25.741)$ & 1{,}247 \\
 & Bottom 40\% & $-13.066$\,\dnN $(11.833)$ & 995 \\
 & Bottom 30\% & $-8.328^{****}$\,\dnS $(1.822)$ & 747 \\
 & Bottom 20\% & $-1.499$\,\dnN $(1.808)$ & 498 \\
 & Bottom 10\% & $-0.399$\,\dnN $(0.594)$ & 252 \\
\addlinespace
$\pm20$ & Full Sample & $0.838$\,\upN $(39.328)$ & 3{,}086 \\
 & 99\% without Top 0.5\% and Bottom 0.5\% & $60.541$\,\upN $(37.127)$ & 3{,}070 \\
 & 98\% without Top 1\% and Bottom 1\% & $65.021$\,\upN $(45.472)$ & 3{,}038 \\
 & Top 5\% without Top 1\% & $852.000^{***}$\,\upS $(131.815)$ & 124 \\
 & Top 10\% without Top 1\% & $-203.035^{****}$\,\dnS $(12.355)$ & 278 \\
 & Top 10\% & $-203.035^{****}$\,\dnS $(5.598)$ & 309 \\
 & Top 30\% & $-203.460^{****}$\,\dnS $(43.363)$ & 926 \\
 & Top 40\% & $-22.410$\,\dnN $(68.054)$ & 1{,}235 \\
 & Mid 10\% & $55.136^{****}$\,\upS $(2.987)$ & 311 \\
 & Mid 50\% & $1.668$\,\upN $(22.818)$ & 1{,}543 \\
 & Bottom 40\% & $-10.830$\,\dnN $(7.414)$ & 1{,}235 \\
 & Bottom 30\% & $-5.632^{***}$\,\dnS $(1.733)$ & 926 \\
 & Bottom 20\% & $-1.752$\,\dnN $(2.146)$ & 628 \\
 & Bottom 10\% & $0.749^{**}$\,\upS $(0.301)$ & 321 \\
\addlinespace
$\pm26$ & Full Sample & $84.931$\,\upN $(66.504)$ & 3{,}994 \\
 & 99\% without Top 0.5\% and Bottom 0.5\% & $173.388^{***}$\,\upS $(60.744)$ & 3{,}974 \\
 & 98\% without Top 1\% and Bottom 1\% & $152.645^{**}$\,\upS $(65.461)$ & 3{,}926 \\
 & Top 5\% without Top 1\% & $150.353^{****}$\,\upS $(2.461)$ & 160 \\
 & Top 10\% without Top 1\% & $-13.332^{****}$\,\dnS $(0.065)$ & 360 \\
 & Top 10\% & $-13.332^{****}$\,\dnS $(0.034)$ & 400 \\
 & Top 30\% & $-442.796^{*}$\,\dnN $(215.560)$ & 1{,}198 \\
 & Top 40\% & $30.036$\,\upN $(262.351)$ & 1{,}598 \\
 & Mid 10\% & $33.643^{****}$\,\upS $(3.735)$ & 400 \\
 & Mid 50\% & $-21.062$\,\dnN $(18.024)$ & 1{,}999 \\
 & Bottom 40\% & $-2.717$\,\dnN $(5.401)$ & 1{,}604 \\
 & Bottom 30\% & $-6.193^{****}$\,\dnS $(1.396)$ & 1{,}198 \\
 & Bottom 20\% & $-2.938$\,\dnN $(1.814)$ & 800 \\
 & Bottom 10\% & $-1.151^{*}$\,\dnN $(0.669)$ & 407 \\
\end{longtable}
\vspace{-1.2em}\noindent\footnotesize\textit{Notes:} OLS coefficients in clicks per retailer and week. \effkeyplain The outcome is a retailer's total weekly clicks; retailer fixed effects throughout; HC1 standard errors. Percentile samples are defined on the click distribution. The rows the source labels ``6 weeks'' are shown as $\pm5$ because their sample size matches the $\pm5$-week window. 14 source rows with degenerate standard errors (reported as zero, below 0.005, or above $10^4$) are omitted because the coefficient is not identified in these cells. Stars: $^{****}p<0.001$, $^{***}p<0.01$, $^{**}p<0.05$, $^{*}p<0.10$.\par}

\tababbrfor{tab:win7}

\end{document}